\documentclass[reprint,superscriptaddress,amsmath,amssymb,aps,floatfix,longbibliography]{revtex4-2}
\usepackage[T1]{fontenc}
\usepackage[utf8]{inputenc}
\usepackage{array}[=2016-10-06]
\usepackage{amsfonts,bm,graphicx,booktabs,tabularx}
\usepackage{xcolor}
\usepackage{xurl}
\usepackage{soul}
\usepackage{hyperref}
\hypersetup{colorlinks=true,linkcolor=blue!45!black,citecolor=blue!45!black,urlcolor=blue!45!black,pdfauthor={Tianyu Zhang, Roy Liu, Tong Su, Yongqiang Cheng, Zhantao Chen},pdftitle={Ab initio learning of electronic ground states and responses}}
\setcitestyle{super}

\ExplSyntaxOn
\seq_new:N \l__ines_author_parts_seq
\cs_new:Npn \__ines_first_author:w \bibinfo #1#2#3 \q_stop
  { #2 \nobreakspace \emph{et~al.}, \space }
\cs_new_protected:Npn \__ines_bibfield:nn #1#2
  {
    \str_if_eq:nnTF {#1}{author}
      {
        \seq_set_split:Nnn \l__ines_author_parts_seq {\bibinfo} {#2}
        \int_compare:nNnTF {\seq_count:N \l__ines_author_parts_seq} > {7}
          {\__ines_first_author:w #2 \q_stop} {#2}
      }
      {#2}
  }
\AddToHook{env/thebibliography/begin}{\cs_set_eq:NN \bibfield \__ines_bibfield:nn}
\ExplSyntaxOff
\newcolumntype{Y}{>{\raggedright\arraybackslash}X}
\newif\ifdraftnotes
\draftnotestrue

\newcommand{\mainfig}[2]{%
  \begin{figure*}[!htp]
  \centering
  \IfFileExists{figures/Figure#1.pdf}{\includegraphics[width=\textwidth,height=#2\textheight,keepaspectratio]{figures/Figure#1.pdf}}{\fbox{\parbox[c][0.25\textheight][c]{0.9\textwidth}{\centering Figure #1 in preparation}}}
  \input{captions/figure#1}\label{fig:#1}
  \end{figure*}}

\usepackage{float}

\begin{document}
\title{\textit{Ab initio} learning of electronic ground states and responses}
\affiliation{Group for AI in Materials Modeling and Analysis, The University of Texas at Austin, Austin, TX, USA.}
\affiliation{Texas Materials Institute, The University of Texas at Austin, Austin, TX, USA.}
\affiliation{Walker Department of Mechanical Engineering, The University of Texas at Austin, Austin, TX, USA.}
\affiliation{Department of Computer Science, The University of Texas at Austin, Austin, TX, USA.}
\affiliation{Neutron Scattering Division, Oak Ridge National Laboratory, Oak Ridge, TN, USA.}

\author{Tianyu Zhang}
\affiliation{Group for AI in Materials Modeling and Analysis, The University of Texas at Austin, Austin, TX, USA.}
\affiliation{Texas Materials Institute, The University of Texas at Austin, Austin, TX, USA.}

\author{Roy Liu}
\affiliation{Group for AI in Materials Modeling and Analysis, The University of Texas at Austin, Austin, TX, USA.}
\affiliation{Department of Computer Science, The University of Texas at Austin, Austin, TX, USA.}

\author{Tong Su}
\affiliation{Group for AI in Materials Modeling and Analysis, The University of Texas at Austin, Austin, TX, USA.}
\affiliation{Texas Materials Institute, The University of Texas at Austin, Austin, TX, USA.}

\author{Yongqiang Cheng}
\affiliation{Neutron Scattering Division, Oak Ridge National Laboratory, Oak Ridge, TN, USA.}

\author{Zhantao Chen}
\email[Corresponding author: ]{zhantao@austin.utexas.edu}
\affiliation{Group for AI in Materials Modeling and Analysis, The University of Texas at Austin, Austin, TX, USA.}
\affiliation{Texas Materials Institute, The University of Texas at Austin, Austin, TX, USA.}
\affiliation{Walker Department of Mechanical Engineering, The University of Texas at Austin, Austin, TX, USA.}
\begin{abstract}
Electronic structure underlies many materials properties and provides a fundamental basis for understanding and discovering materials. \textit{Ab initio} methods such as density functional theory (DFT) and density functional perturbation theory (DFPT) provide predictive access to electronic ground states and their responses, but their computational cost limits the exploration of vast configurational and compositional spaces, a challenge further amplified by generative models. 
Here, we introduce Implicit Neural Electronic Structure (INES), a framework for the \textit{ab initio} learning of electronic ground states and first-order responses directly from the governing variational and perturbative equations, without requiring DFT- or DFPT-generated electronic-state labels.
We show that INES captures ground-state and response physics across crystal structures and chemical compositions, generalizes to substantially larger systems, and enables systematic refinement toward first-principles accuracy. Across diverse materials, refinement yields a median relative polarizability error of approximately 0.2\% with respect to DFPT. These capabilities establish a route toward scalable and transferable electronic-state models that combine rapid materials evaluation with controllable first-principles accuracy.
\end{abstract}
\maketitle
\section{Introduction}

Computational modeling has emerged as a cornerstone of modern materials research, enabling both the interpretation of experimental observations and the discovery of new materials~\cite{jain2016energy,merchant2023scaling}. First-principles methods such as density functional theory (DFT) and density functional perturbation theory (DFPT) underpin much of this capability~\cite{kohn1965ks,baroni2001dfpt}. They provide predictive access to ground-state electronic structure and a broad range of physical properties, including energetics, lattice dynamics, and dielectric and optical responses~\cite{petretto2018dielectric,petousis2017screen}. Their predictive power, however, comes at a substantial computational cost. For each atomic configuration, DFT requires a self-consistent solution of the Kohn--Sham equations for the electronic ground state, while evaluating response properties generally requires additional perturbative calculations around that solution~\cite{kresse1996iterative,gonze1997dfpt,baroni1987linear}.

The computational challenge arises from both the number of atomic configurations that must be evaluated and the size of individual systems. Reaction-path searches, \textit{ab initio} molecular dynamics, and high-throughput screening all require repeated evaluation across many atomic configurations~\cite{henkelman2000neb,car1985aimd,jain2013mp}. 
Meanwhile, modeling defects, disordered materials, interfaces, and moir\'{e} superstructures~\cite{woods2021superlattices} can require simulation cells far beyond the scale routinely accessible to first-principles methods~\cite{freysoldt2014defects,deringer2021disorder,lou2026moire}. 
Recent advances in generative models have further amplified this challenge by enabling the rapid generation of large numbers of candidate materials at low computational cost~\cite{chen2026accelerating,zeni2025mattergen}. As our ability to generate candidate structures increasingly outpaces our ability to evaluate them with first-principles methods, fast and physically faithful evaluation is emerging as a central bottleneck in computational materials discovery~\cite{riebesell2025matbench}.

Machine learning has substantially reduced the computational cost of many of these tasks. Machine-learned interatomic potentials~\cite{batatia2025foundation}, electronic Hamiltonian models~\cite{kuang2026machine,wang2024universaldeeph}, and direct property predictors enable rapid evaluation of materials at a fraction of the cost of conventional first-principles calculations. Depending on their formulation and training data, these models can generalize from small training systems to substantially larger structures or predict properties of previously unseen materials for high-throughput screening~\cite{chen2022m3gnet,lou2024anisonet}.
However, two fundamental limitations remain in prevailing supervised approaches. First, constructing these models generally requires large collections of reference data obtained from DFT or DFPT calculations~\cite{barrosluque2026omat24,petretto2018dielectric}, each requiring the solution of a first-principles problem. The cost of producing these reference data can therefore dominate model development~\cite{chanussot2021oc20,zhang2024selfconsistency}.
Second, and more fundamentally, learning different physical quantities often requires distinct sets of reference data. Interatomic potentials are typically trained on energies and forces~\cite{unke2021mlff}; electronic-structure models may require Hamiltonians, potentials, densities or density matrices~\cite{li2022deeph,gong2023deephe3,zhong2023hamgnn,lewis2021densities,febrer2025graph2mat}. Predicting dielectric, vibrational and optical properties can require additional response calculations~\cite{falletta2025allegropol,takigawa2025born}. As the scientific question changes, so can the required reference calculations and often the learned model itself~\cite{li2024deephdfpt}. A more general strategy is to learn the underlying electronic state from which many observables can be derived~\cite{li2024nndft,song2026neuralscf}. Recent work has made important progress in this direction. Variational density-matrix models have shown that ground states can be learned directly by minimizing the first-principles energy without precomputed electronic-state labels~\cite{dong2025variational}, while supervised Kohn--Sham potential models have demonstrated broad chemical transferability and access to displacement-based response properties~\cite{yuan2026deep}.

These advances point toward the possibility of a transferable electronic-structure model that captures both ground states and their responses across materials, provides access to diverse physical properties through a common representation, generalizes to larger systems and requires no precomputed DFT or DFPT solutions as training labels. Such a capability is particularly important because many experimentally relevant observables depend not only on the electronic ground state, but also on its responses to electric fields, atomic displacements, and other perturbations~\cite{gonze1997born,lazzeri2003raman}. Existing machine-learning approaches to these responses, however, still predominantly rely on precomputed response quantities~\cite{lewis2023salter,rossi2025electrostatic,joll2024pnnp,martin2026macefield} or field-dependent reference calculations~\cite{falletta2025allegropol,zhang2023fireann,feng2025densityresponse,zhou2026deephpolar}.
An outstanding challenge is therefore to develop a transferable model that learns both electronic ground states and their responses directly from the governing first-principles equations, without requiring their solutions as training labels.

Here, we introduce Implicit Neural Electronic Structure (INES), a framework for the \textit{ab initio} learning of electronic ground states and responses. 
INES learns structure-dependent ground-state density matrices through Kohn--Sham energy minimization and their first-order responses to electric fields by minimizing the residuals of the corresponding linearized Kohn--Sham equations, without using precomputed DFT or DFPT electronic states as training targets.
Because INES learns the underlying electronic states rather than individual observables, the same representation can support a broad range of ground-state and response properties.
We first establish that INES can recover ground-state electronic structure together with its structural derivatives, including forces, phonons and density responses to atomic displacements, and then extend the same framework to electric-field response. 
The learned states support diverse observables spanning electronic structure, polarizability, and dielectric and vibrational responses, while demonstrating transferability across crystal structures and chemical compositions. We further show that the framework can be applied to substantially larger and structurally complex systems such as interfaces and moir\'{e} superstructures that are increasingly challenging for conventional first-principles workflows. 
Importantly, the same first-principles equations that guide training also allow the predicted electronic states to be assessed and systematically refined without retraining. A single trained INES model thus provides a systematic way to balance accuracy and computational cost, from rapid materials screening to high-accuracy electronic-structure calculations.

\section{Results}
\mainfig{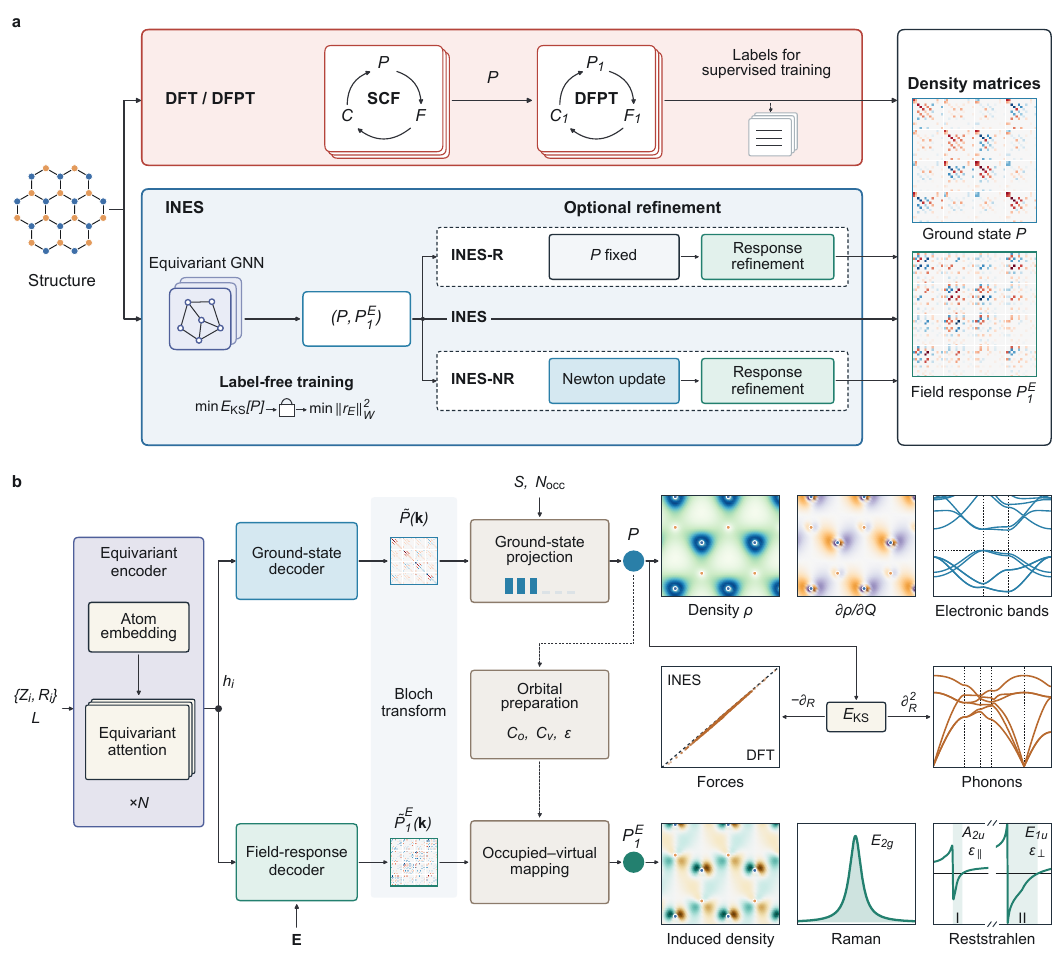}{0.68}
\subsection{Learning electronic ground states and field responses from governing equations}
\label{sec:method}

For a given atomic structure $\mathbf R$, INES predicts how the electrons are distributed at zero field and how they redistribute under a weak electric field $\mathbf{E}$ (Fig.~\ref{fig:1}a). These predictions take the form of the ground-state density matrix $P(\mathbf R)$ and its first derivative $P_1^{E_a}(\mathbf R)$ at zero field with respect to each Cartesian component $E_a$ of a uniform field,
\[
P(\mathbf R,\mathbf E)=P(\mathbf R)+\sum_aE_aP_1^{E_a}(\mathbf R)+O(|\mathbf E|^2).
\]
From these matrices, we can evaluate physical properties such as the total energy and electronic polarizability, as well as their derivatives with respect to atomic positions. For example, the negative energy gradient gives the forces, while derivatives of the polarizability along vibrational modes give Raman tensors (Fig.~\ref{fig:1}b).

INES parameterizes both $P(\mathbf R)$ and $P_1^{E_a}(\mathbf R)$ using an equivariant neural network (Fig.~\ref{fig:1}b). A shared encoder represents the atomic structure, and two decoders predict the corresponding real-space matrix blocks in an atomic-orbital basis.
We have used EquiformerV2 \cite{liao2024equiformerv2} and Graph2Mat \cite{febrer2025graph2mat} to construct the neural network for this work, although the framework can in principle accommodate other equivariant architectures.
To enforce the physical constraints on the predicted matrices, INES applies two projections after a Bloch sum. The ground-state projection is designed to enforce the electron count and the idempotency of the occupied projector in the overlap metric, while the field projection preserves both constraints to first order by allowing only occupied--virtual mixing (Methods).

To train the network without precomputed electronic-state labels, we exploit the variational and perturbative principles underlying DFT and DFPT. The ground state minimizes the Kohn--Sham energy over admissible density matrices. Its response to a weak electric field satisfies the linearized Kohn--Sham equations. 
Expressing the first-order mixing of occupied and virtual orbitals in terms of amplitudes $Z_{a}$ yields the linear response equation $HZ_{a}+g_{a}=0$, where $H$ is the electronic Hessian and $g_{a}$ describes the coupling to the applied field. The derivation of this equation and its connection to the first-order density matrix are given in Methods (\hyperref[sec:m_problem]{Electronic-structure formulation}) and Supplementary Note \ref{si:theory}.
Because $H$ includes the self-consistent change in the effective potential induced by the electronic redistribution, minimizing the residual trains INES to account for electronic screening.

Both the energy of a trial ground state and the residual of a trial response can be evaluated without knowing the corresponding solutions.
We first minimize the energy over ground-state parameters $\theta$. We then hold the learned ground state $P_{\theta^*}$ fixed and train the response decoder, with parameters $\phi$, by minimizing the weighted residual (Fig.~\ref{fig:1}a). The two objectives are
\begin{equation}
\begin{aligned}
\mathcal L_{\mathrm{GS}}(\theta)&=\bigl\langle E_{\mathrm{KS}}[P_\theta]\bigr\rangle,\\
\mathcal L_{E}(\phi;\theta^*)&=\Biggl\langle\frac{1}{3}\sum_a
\frac{\lVert w\circ(HZ_\phi^a+g_a)\rVert_2^2}{\lVert w\circ g_a\rVert_2^2}\Biggr\rangle,
\end{aligned}
\label{eq:objectives}
\end{equation}
where $Z_\phi^a$ denotes the predicted amplitudes, $w$ weights the occupied--virtual pairs, $\circ$ denotes element-wise multiplication, and the brackets denote an average over training structures. We evaluate both $H$ and $g_a$ at $P_{\theta^*}$ (Methods). We call this training label-free because it requires neither converged DFT ground states nor DFPT responses as targets.

The same equations used for training also allow us to assess and refine the predicted electronic states for new structures without retraining. The key observation is that refining the ground state and solving for its linear response involve the same electronic Hessian $H$ at a given density matrix $P$, with the ground-state residual and the applied electric field serving as the respective driving terms (see Methods, Eqs.~\eqref{eq:m_hessian} and \eqref{eq:m_newton}). We therefore can consider three refinement strategies within this formulation. INES-R refines the field response at fixed $P$ by solving the response equation in a low-dimensional subspace spanned by the learned and independent-particle responses and their preconditioned residuals. INES-N refines the ground state through a single Newton step toward Kohn--Sham stationarity. INES-NR combines the two procedures by rebuilding and refining the field response at the updated ground state. Hereafter, we report direct INES predictions unless a refinement is specified.

\mainfig{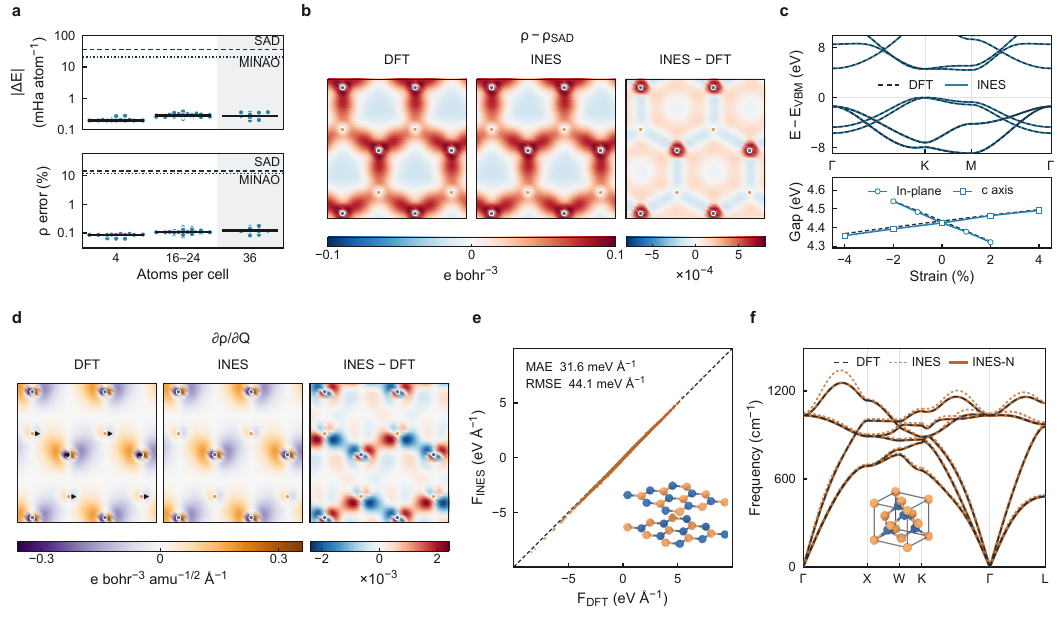}{0.68}
\subsection{Electronic ground states and their structural dependence}
\label{sec:ground}

We first ask how accurately electronic ground states can be learned by minimizing the Kohn--Sham energy across atomic configurations. We consider hexagonal boron nitride (hBN) as a representative system, because its anisotropic dielectric response, Raman- and infrared-active phonons~\cite{geick1966hbn} and stacking-dependent interfacial properties~\cite{yasuda2021stacking} provide a common setting for examining electronic structure, lattice dynamics and electric-field response. Across 52 held-out configurations containing 4--36 atoms, the median prediction errors relative to DFT range from 0.20 to 0.29~mHa per atom in energy and from 0.087\% to 0.12\% in density across the cell-size groups (Fig.~\ref{fig:2}a). Comparable accuracy is retained in 36-atom supercells, which exceed the largest training cell of 32 atoms. For the 11 deformed configurations, conventional atomic initial guesses yield median errors approximately two orders of magnitude larger than those of INES.

To assess whether INES captures the subtle charge redistribution associated with chemical bonding, we examine the deformation density~\cite{coppens1977experimental} $\rho-\rho_{\mathrm{SAD}}$, obtained by subtracting the superposition of atomic densities (SAD) from the total electron density.
For equilibrium hBN, INES reproduces the DFT deformation density with a relative error of 0.58\% (Fig.~\ref{fig:2}b). The same learned state also provides access to the electronic spectrum through the Kohn--Sham Hamiltonian. Although eigenvalues are not used as training targets, INES reproduces the DFT band gap along the high-symmetry path to within 10~meV (Fig.~\ref{fig:2}c). It also captures the opposite effects of in-plane and out-of-plane strain on the band gap, with errors of 1.4--10.7~meV for strains of up to 2\% and 4\%, respectively.

The dependence of the learned electronic state on atomic positions provides access to structural derivatives that do not directly enter the training objectives. Along the high-frequency $E_{2g}$ phonon coordinate $Q$ of hBN, INES reproduces the density derivative $\partial\rho/\partial Q$ with a relative error of 0.79\% (Fig.~\ref{fig:2}d). Differentiating the Kohn--Sham energy through the predicted density matrix yields forces with a mean absolute component error of 31.6~meV~\AA$^{-1}$ across 39 configurations of the 36-atom supercell (Fig.~\ref{fig:2}e).

Phonon dispersions provide a more stringent test of the learned energy surface through its second derivatives with respect to atomic displacements. We examine cubic BN~\cite{kern1999bn} using a separately trained INES model, as the low-frequency interlayer modes of hBN are sensitive to dispersion interactions poorly described by the reference functional (Supplementary Note~\ref{si:gs}). For the phonon dispersion in Fig.~\ref{fig:2}f, calculated without non-analytical corrections, direct INES frequencies exceed the DFT values by a median of 1.6\% for reference frequencies above 200~cm$^{-1}$. Across the full dispersion path, a single Newton update of the electronic ground state (INES-N) reduces the root-mean-square frequency deviation from 18.9 to 0.055~cm$^{-1}$. Refining the electronic state thus recovers the curvature of the reference energy surface with high accuracy. In polar crystals, the long-range contribution to the phonon dispersion additionally depends on the electronic dielectric tensor and Born effective charges~\cite{gonze1997born}. INES obtains both from the learned electric-field response (Supplementary Fig.~\ref{fig:s_cbn_nac}), which we will discuss next.

\mainfig{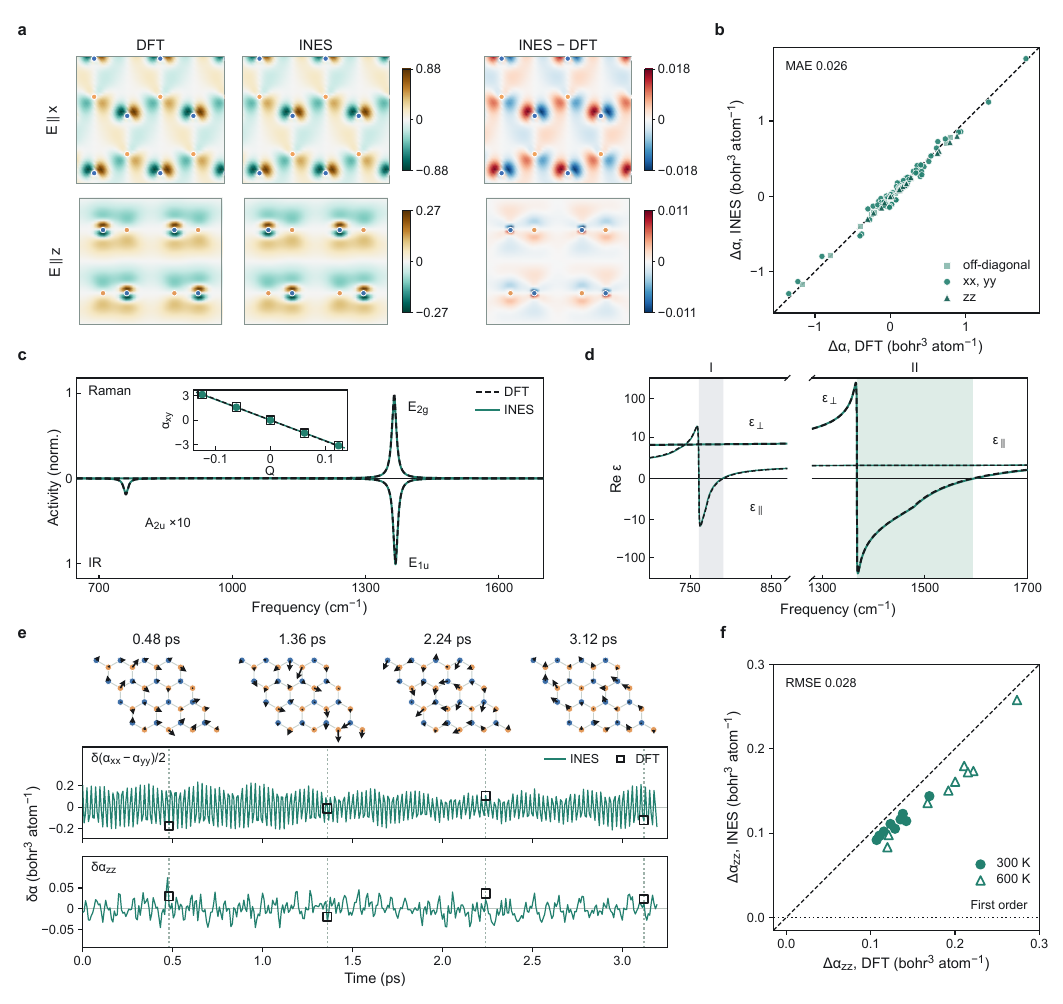}{0.75}
\subsection{Electric-field response and vibrational spectroscopy}
\label{sec:response}

An external electric field redistributes the electrons even at fixed atomic positions. 
INES captures this redistribution through the first-order density matrix $P_1^{E_a}$, learned by minimizing the residual of the linearized Kohn--Sham equations (see Eq.~\eqref{eq:objectives}).
In hBN, INES captures the distinct patterns of the induced density $\partial\rho/\partial E$ for in-plane and out-of-plane fields, with relative errors of 1.9\% and 1.6\%, respectively, at equilibrium (Fig.~\ref{fig:3}a). Across 40 held-out configurations containing 4--24 atoms, the median errors relative to DFPT are 1.9\% in the induced density and 0.27\% in the polarizability tensor $\alpha$. INES also resolves the changes in individual components of $\alpha$ induced by structural distortions from equilibrium (Fig.~\ref{fig:3}b).

The learned response accounts for the self-consistent screening of the applied field by the induced electronic density. At the same predicted ground state and with a common field operator, neglecting the induced potential changes the polarizability by 7.5--9.1\% and the induced density by 67--87\% relative to the fully solved response. INES recovers both quantities to within 0.98\% and 2.9\%, respectively, across all 40 configurations (Supplementary Note~\ref{si:field_screening}).

The structural dependence of the learned field response further connects electronic polarization to vibrational spectroscopy. For the high-frequency $E_{2g}$ mode of hBN, the same atomic motion that redistributes the electron density in Fig.~\ref{fig:2}d also changes the polarizability (Fig.~\ref{fig:3}c, inset). This variation determines the Raman tensor $\partial\alpha/\partial Q$, which INES reproduces with a relative error of 1.6\%, yielding a Raman activity within 3.2\% of DFT (Fig.~\ref{fig:3}c). To isolate the accuracy of the predicted vibrational couplings in Fig.~\ref{fig:3}c,d, we combine the directly predicted response quantities with INES-N phonon frequencies, which agree with the DFT zone-center optical frequencies to within 0.05~cm$^{-1}$ (Supplementary Note~\ref{si:gs}).

The same learned electronic response enters the Born effective charges, which describe how atomic displacements change the macroscopic polarization and thereby determine infrared activity. For boron, INES predicts in-plane and out-of-plane components of $2.724\,e$ and $0.5185\,e$, compared with $2.710\,e$ and $0.5301\,e$ from DFT. The infrared-active phonons of hBN open two Reststrahlen bands, where the real parts of the in-plane and out-of-plane dielectric functions have opposite signs and the crystal exhibits hyperbolic dielectric response~\cite{caldwell2014hyperbolic}. INES reproduces both bands, with upper edges within 4~cm$^{-1}$ of DFT (Fig.~\ref{fig:3}d and Supplementary Note~\ref{si:field_born}). Both Raman tensors and Born effective charges are thus obtained from the same learned electronic states without additional property-specific training.

At finite temperature, atomic motion induces fluctuations in polarizability that give rise to Raman scattering~\cite{grumet2024deltaml,berger2024raman,egger2025ramanml}. We evaluate the polarizability along 400 frames of a molecular-dynamics trajectory of hBN equilibrated at 300~K, using a 64-atom supercell twice the size of the largest training cell and without solving DFPT at each frame (Fig.~\ref{fig:3}e). At eight frames spread over 6.2~ps of the same trajectory and evaluated independently with DFPT, the full polarizability tensor has a mean relative error of 0.26\%. INES also tracks the fluctuations in the in-plane anisotropy and out-of-plane polarizability, with Pearson correlation coefficients of 0.997 and 0.986, respectively (Supplementary Note~\ref{si:field_traj}).

Thermal motion also reveals a nonlinear dependence of the electronic response on atomic displacements. In ideal hBN at fixed cell, symmetry forbids a first-order change in $\alpha_{zz}$ with atomic displacements. Nevertheless, DFPT gives mean increases of 0.13 and 0.19~bohr$^3$ per atom for configurations sampled at 300 and 600~K, respectively (Fig.~\ref{fig:3}f). INES captures both the positive increments and their increase with temperature, recovering 84\% of the mean increment across all 19 configurations. Although the learned response is first order in the electric field, its dependence on atomic structure retains contributions beyond first order in atomic displacements.

\mainfig{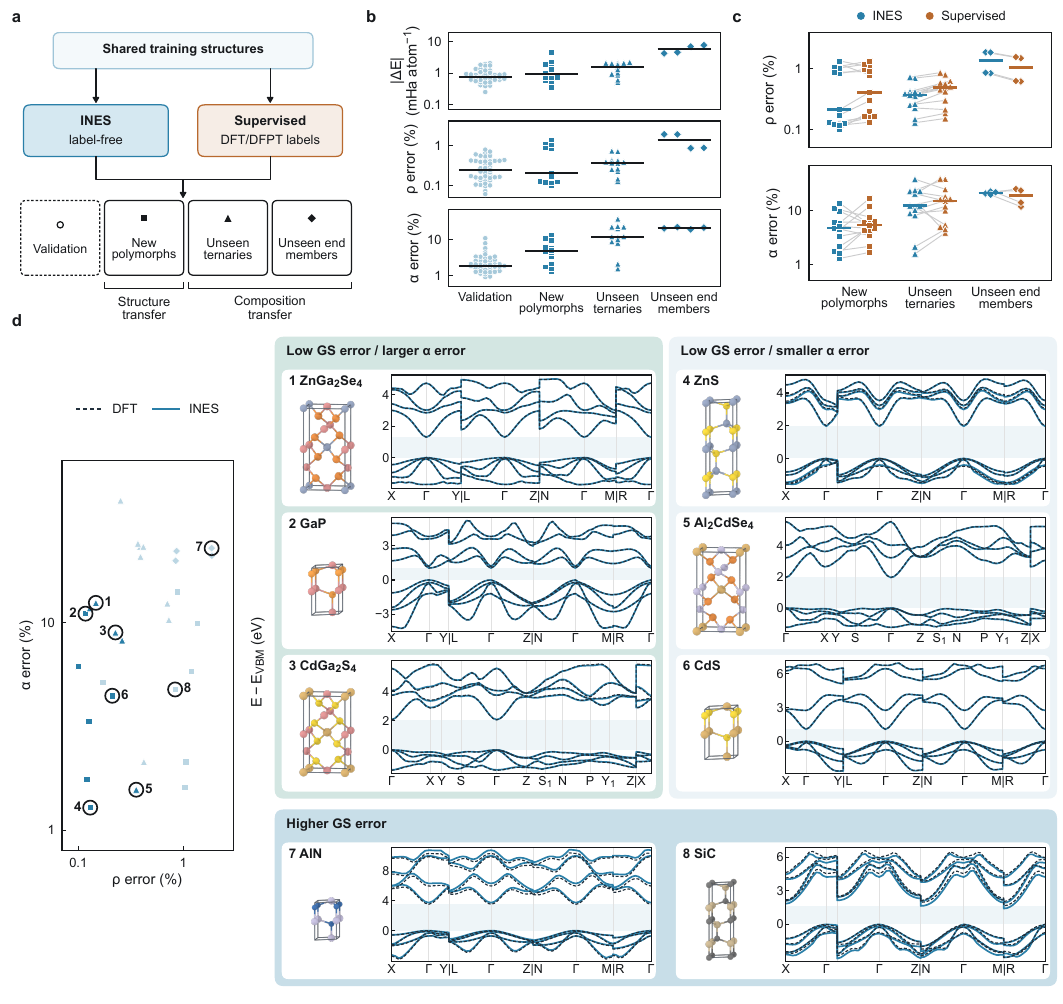}{0.82}
\subsection{Transfer across structures and compositions}
\label{sec:transfer}

Having established that INES captures both ground-state and response properties in hBN, we next examine whether a single model can learn electronic states across different materials. We trained INES on 400 structures of 40 tetrahedrally bonded materials spanning 18 elements (Fig.~\ref{fig:4}a and Methods). To distinguish transfer across crystal structures from transfer across chemical compositions, we consider new polymorphs of the training materials, as well as unseen ternary compounds and the unseen binary end members AlN and GaN of the training alloy AlGaN$_2$. Held-out configurations of the training materials provide a baseline for comparison. We focus on 30 test and 45 validation structures with reference fundamental gaps above 1~eV, with results for all 42 test structures reported in Supplementary Note~\ref{si:fig4}.

The ground-state density transfers particularly well across both crystal structures and chemical compositions (Fig.~\ref{fig:4}b). For new polymorphs, the median density error remains at 0.21\%, comparable to the 0.24\% obtained on the validation structures, and increases only to 0.37\% for unseen ternary compounds. Over the same groups, the median polarizability error increases from 1.9\% on the validation structures to 4.8\% for new polymorphs and 12.3\% for unseen ternaries. Both quantities are less accurate for the unseen end members, with median errors of 1.4\% and 21.5\%, respectively.

To assess how learning directly from physical equations compares with learning from their solutions, we trained a supervised model with the same architecture, training structures and schedule, using DFT ground states and DFPT field responses as targets (Fig.~\ref{fig:4}c). Across the 30 test structures, INES yields lower energy errors in 28 cases and lower median errors in both the density (0.39\% versus 0.54\%) and induced density (22.6\% versus 28.6\%). The supervised model achieves lower median errors in the polarizability (8.8\% versus 10.1\%) and electronic dielectric constant (3.9\% versus 6.1\%) (Supplementary Table~\ref{tab:s_medians}). Constructing the INES model requires 30 GPU hours, approximately one-fifth of the 154 GPU hours required to construct the supervised model, of which 142 are spent generating reference solutions (Supplementary Fig.~\ref{fig:s_buildcost}).

Despite their different training objectives, the two models show similar patterns of error across materials. Their polarizability errors have a Spearman rank correlation of 0.79 across the 30 test structures, and both underestimate the polarizability trace of unseen ternaries, with median underestimates of 11.7\% for INES and 11.6\% for the supervised model.

The transferability of the learned ground states extends to the electronic band structures (Fig.~\ref{fig:4}d). Although no eigenvalues are used as training targets, INES reproduces the fundamental band gaps with a median absolute error of 35~meV across the 30 test structures and 37~meV across all 42 test structures (Supplementary Note~\ref{si:fig4_gsalpha} and Supplementary Fig.~\ref{fig:s_bands}).

Because occupied--virtual energy differences enter the response equation directly, one might expect accurate band structures to be accompanied by accurate polarizabilities. Among the 11 structures with small errors in energy, density and band gap, however, the polarizability error varies by nearly an order of magnitude, from 1.3\% for ZnS to 12.4\% for ZnGa$_2$Se$_4$ (Fig.~\ref{fig:4}d). Across all 30 test structures, the polarizability error correlates weakly with the band-gap and density errors (Spearman coefficients of 0.17 and 0.23, respectively) and more strongly with the energy error (0.60) (Supplementary Fig.~\ref{fig:s_gs_alpha}). These ground-state observables alone therefore leave unresolved how much of the polarizability error originates in the predicted ground state and how much arises from its field response.

\subsection{Assessing and refining electronic states with physical equations}
\label{sec:refine}

To separate these two sources of error, we introduce $\alpha^{\ast}(P_{\mathrm{INES}})$, the polarizability obtained by solving the linear response equation to numerical convergence at the fixed INES-predicted ground-state density matrix $P_{\mathrm{INES}}$. The total polarizability error can then be decomposed as
\begin{equation}
\begin{aligned}
\alpha_{\mathrm{INES}}-\alpha_{\mathrm{DFT}}
={}&\underbrace{\alpha_{\mathrm{INES}}-\alpha^*(P_{\mathrm{INES}})}_{\text{response part}}\\
&+\underbrace{\alpha^*(P_{\mathrm{INES}})-\alpha_{\mathrm{DFT}}}_{\text{ground-state part}}.
\end{aligned}
\label{eq:decomp}
\end{equation}

The response part exceeds the ground-state part in magnitude for all 30 test structures (Fig.~\ref{fig:5}a). This decomposition explains the weak correlation between band-gap and polarizability errors noted above: the band-gap error correlates with the ground-state part (Spearman coefficient 0.66) but only weakly with the response part (0.16), which dominates the total error. The ground-state part, which also includes the effect of the model integration grid (Supplementary Note~\ref{si:num_grid}), has median values of 0.50\% and 0.63\% for new polymorphs and unseen ternaries, respectively, close to that of the validation structures (0.36\%), and reaches 6.8\% only for the unseen end members (Supplementary Table~\ref{tab:s_refine}). The predominance of the response part motivates refining the field response at fixed ground state.

\mainfig{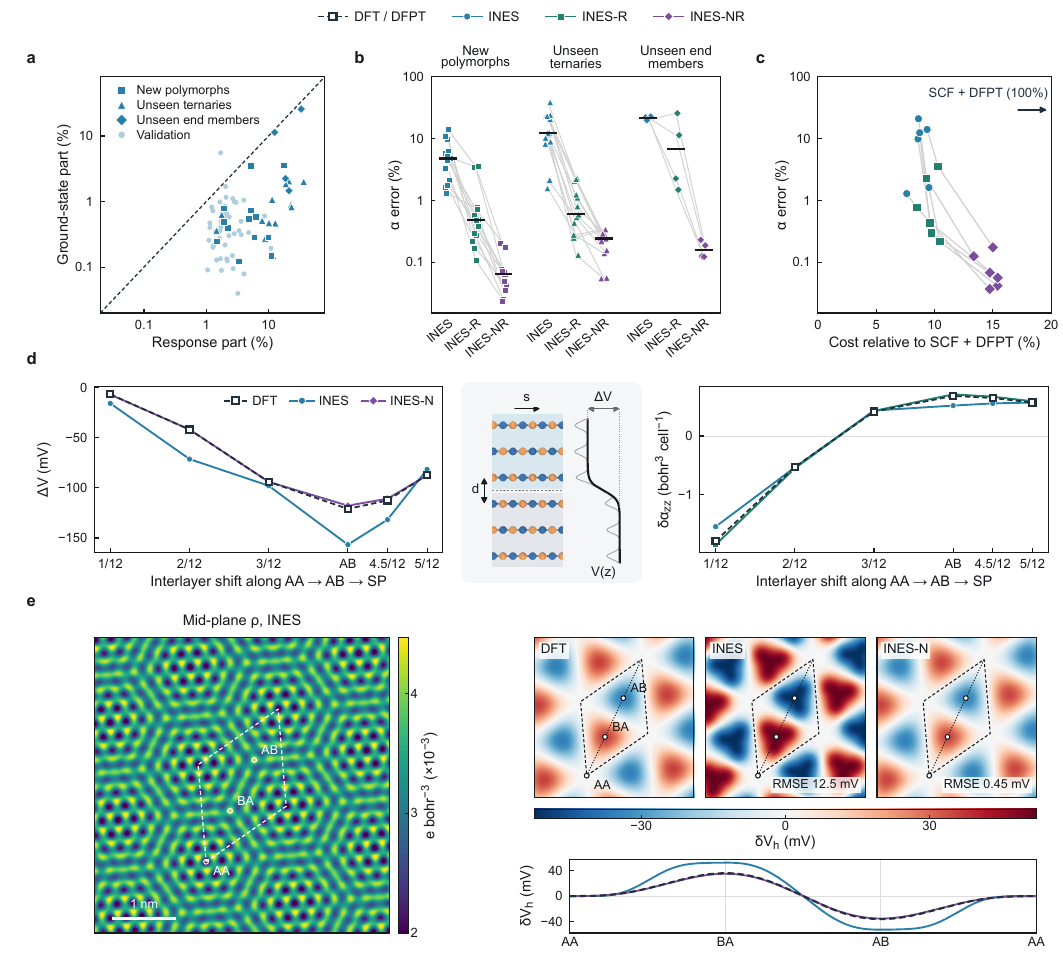}{0.82}

For a new structure, the reference solution needed for this decomposition is generally unavailable. The response part can nevertheless be estimated from the change in polarizability upon refinement. At fixed ground state and field operator, INES-R solves the response equation in a low-dimensional subspace that contains the learned response (Methods). For a positive-definite electronic Hessian $H$, this solution is variational. 
Relative to $\alpha^*(P_{\mathrm{INES}})$, the error in the refined polarizability along any field direction is quadratic in the error of the refined response amplitudes, whereas the corresponding error in the direct INES prediction is linear in the error of the learned amplitudes (Supplementary Note~\ref{si:theory_refine}).
Across the 30 test structures, the refined polarizability $\alpha_{\mathrm R}$ differs from $\alpha^*(P_{\mathrm{INES}})$ by a median of only 0.062\%.

The relative change upon refinement, $\lVert\alpha_{\mathrm{INES}}-\alpha_{\mathrm R}\rVert_F/\lVert\alpha_{\mathrm R}\rVert_F$, therefore provides a reference-free estimate of the response part. Because this contribution dominates the total error for most test structures, the estimate also closely tracks the total error of the direct prediction, with a Spearman rank correlation of 0.97 and agreement within a factor of 1.5 for 29 of the 30 structures (Supplementary Fig.~\ref{fig:s_estimate}). 

Beyond error estimation, response refinement substantially improves the accuracy of the predicted polarizability, reducing the median error relative to DFPT from 10.1\% to 0.58\% across the same 30 test structures (Fig.~\ref{fig:5}b).
For new polymorphs and unseen ternaries, the median errors fall from 4.8\% and 12.3\% to 0.48\% and 0.59\%, respectively, whereas the unseen end members retain a median error of 6.8\%. 
The remaining error largely reflects inaccuracies in the predicted ground state. When the two contributions partially cancel, reducing the response error can even increase the total error.
In zinc-blende GaN, for example, refining the response increases the polarizability error from 19.8\% to 25.7\%, close to the ground-state contribution of 25.8\% (Supplementary Note~\ref{si:refine_decomp}). 

Updating the ground state removes most of this remaining error. INES-NR, which rebuilds and refines the response after one Newton step, lowers the median polarizability error across the 30 test structures to 0.13\%, with a maximum of 0.34\% (Fig.~\ref{fig:5}b), and that of the unseen end members to 0.16\%. Across all 42 test structures, including the 12 with reference gaps of at most 1~eV, the median error is 0.19\% and every structure lies below 1\% (Supplementary Table~\ref{tab:s_refine}).

The real-space representation of the learned electronic states also allows refinement at Brillouin-zone sampling densities beyond those used in training. Without retraining, we evaluate INES on 12 test structures, seven of which have reference gaps of at most 1~eV, using reciprocal-space meshes with twice as many points along each reciprocal-lattice direction and thus eight times as many $k$ points. On these meshes, INES-NR achieves a median polarizability error of 0.13\% and a maximum of 0.46\% relative to DFPT on the same mesh (Supplementary Note~\ref{si:num_transfer}).

The three evaluation strategies provide a systematic way to balance accuracy and computational cost, all using the same trained model (Fig.~\ref{fig:5}c). For six of the 30 structures in Fig.~\ref{fig:5}b, direct prediction, including preparation and readout, takes 7.6--9.5\% of the time for self-consistent field (SCF) plus DFPT calculations (Supplementary Table~\ref{tab:s_timing}). INES-R adds approximately one percentage point, while INES-NR achieves polarizability errors below 0.2\% at 13.4--15.4\% of the reference time. On five calibration structures outside the test set, SCF started from the predicted ground state reaches the residual of one full-grid Newton step in comparable time (Supplementary Note~\ref{si:refine_cost}). The cost of the Newton step can itself be adjusted to the observable: relaxing its inner tolerance roughly halves its time for polarizability calculations, whereas the interfacial potential step examined below requires a more accurate update (Supplementary Fig.~\ref{fig:s_tolsweep}).

Parallel-stacked hBN interfaces allow the two refinement strategies to be examined within a single system, as changes in stacking modify both the ground-state charge distribution and its response to an electric field (Fig.~\ref{fig:5}d). Registries that break out-of-plane mirror symmetry give rise to an interface dipole, which underlies sliding ferroelectricity~\cite{yasuda2021stacking,vizner2021interfacial} and produces a step $\Delta V$ in the macroscopically averaged electrostatic potential. At an interface spacing of 3.30~\AA, this step reaches $-121$~mV in DFT near AB stacking, where upper-layer B atoms lie directly above lower-layer N atoms. Following label-free fine-tuning of the hBN model of Figs.~\ref{fig:2} and \ref{fig:3} on stacking, twisted and bulk geometries, INES achieves median density and polarizability errors of 0.10\% and 0.68\%, respectively, across 24 held-out interface cells, and the mean absolute error of $\Delta V$ decreases from 151 to 50~mV (Supplementary Table~\ref{tab:s_finetune}). Because the potential step is determined by the ground-state charge distribution, it benefits directly from ground-state refinement: a single Newton update with INES-N reduces its mean absolute error to 2.2~mV (Supplementary Note~\ref{si:refine_interface}). INES-R recovers the stacking-induced modulation of the out-of-plane polarizability $\alpha_{zz}$ while retaining the predicted ground state. Although the modulation spans only 2--3\% of the mean of $\alpha_{zz}$, refinement brings the regression slope against DFPT from 0.88 to 1.04 at an interface spacing of 3.30~\AA{} (Supplementary Fig.~\ref{fig:s_modulation}).

Having established that INES captures the interfacial properties of parallel-stacked hBN, we turn to the more challenging case of twisted hBN interfaces. Here, the local stacking varies continuously across the moir\'{e} supercell, giving rise to a spatial distribution of registry-dependent interface dipoles~\cite{bennett2022domains,zhao2021universal,kim2024electrostatic}. 
For a 148-atom periodic hBN cell with a twist angle of 9.43$^{\circ}$, larger than any cell used to train or fine-tune the model, INES resolves the AA, AB and BA regions in the interlayer valence density, with a relative error of 0.82\% at the mid-plane (Fig.~\ref{fig:5}e). The predicted potential difference across the interface captures the opposite signs in the AB and BA regions, but its peak-to-peak modulation reaches 104~mV, compared with 72~mV in DFT.

This discrepancy originates in a component of the charge distribution that vanishes at the mid-plane. For these rigid layers, the moir\'e-scale potential difference between planes equidistant from the mid-plane is determined by the part of the valence density that is antisymmetric about it (Supplementary Note~\ref{si:refine_twist}). Along the section in Supplementary Fig.~\ref{fig:s_moire_density}b, a single Newton update reduces the relative error of this component from 51\% to 2.0\%, bringing the peak-to-peak modulation to 70~mV and the root-mean-square error of the potential map from 12.5 to 0.45~mV. 
These results demonstrate that INES can transfer from small training cells to substantially larger and structurally complex systems, where first-principles refinement can resolve subtle electronic features such as moir\'{e}-scale variations in electrostatic potential.

\section{Discussion}

In this work, we have demonstrated an approach to \textit{ab initio} learning of electronic ground states and responses across diverse atomic configurations and materials. Rather than training on electronic states obtained from converged DFT or DFPT calculations, INES uses a neural network as an ansatz for the electronic solution and trains it directly against the governing first-principles equations. The neural network thus provides a transferable parameterization of the electronic solution space, with the governing equations supplying the learning signal.
A key advantage of learning electronic states is that a wide range of physical observables can be derived from a common representation without property-specific training. These range from electronic band structures, forces and phonons to polarizabilities, dielectric response and Raman spectra.

A second feature of INES is that the learned prediction need not be treated as the endpoint of the calculation. Direct inference provides a low-cost approximation to the electronic state, while the governing equations remain available to assess and refine the prediction. Because the learned state is typically already close to the converged solution, additional first-principles solver steps can selectively reduce the remaining ground-state or response errors. INES, INES-R, INES-N and INES-NR therefore form an accuracy--cost hierarchy within a single trained model. Direct inference can be used for broad screening, while more computationally demanding refinement can be reserved for systems or observables that warrant higher fidelity.
This combination of a rich electronic representation and systematic refinement is particularly relevant for large and structurally complex systems. Our results on hBN interfaces and moir\'{e} structures illustrate how electronic states learned from relatively small training cells can be transferred to larger systems, where first-principles refinement can resolve subtle electronic features.

Several limitations of the present formulation still exist and also suggest directions for further development. First, INES inherits the approximations of the underlying first-principles theory, including the choice of exchange--correlation functional, pseudopotentials, basis representation and Brillouin-zone sampling. Standard convergence testing and careful selection of the electronic-structure ingredients therefore remain essential.
Second, the present implementation adopts the zero-temperature insulating formulation of DFT and DFPT, with an idempotent occupied-state projector and an occupied--virtual representation of the electronic response. Extending INES to metallic systems would require accounting for fractional occupations, for example, by incorporating orbital occupations into the neural network parameterization of the electronic state and minimizing the corresponding finite-temperature free-energy functional under electron number conservation~\cite{mermin1965thermal,degironcoli1995metal}.
The atom-centered basis used here is also a choice of implementation. Because INES provides a learned ansatz for the electronic state within the DFT and DFPT formalism, the framework could accommodate alternative representations, including plane waves or hybrid approaches that map atomic graph representations into reciprocal space. Finally, the present work focuses on structural perturbations and linear response to static electric fields. Extensions to finite-frequency response, higher-order susceptibilities and other perturbations would further broaden the range of accessible physical observables.

Looking further ahead, INES raises the possibility of an \textit{ab initio} foundation model for materials, trained across vast chemical and structural spaces to provide a common electronic representation from which many physical properties can be derived. The empirical scaling behavior of large neural models~\cite{kaplan2020scaling,hoffmann2022empirical} suggests that electronic-structure models may similarly benefit from substantial increases in model capacity, training data and computational resources. Such a model could rapidly evaluate large libraries of candidate materials, including structures proposed by generative models, alleviating the growing computational bottleneck in materials discovery. It could also bring electronic-structure analysis at near-DFT/DFPT accuracy closer to experimental timescales, enabling the interpretation of complex systems such as interfaces, moir\'{e} materials and quantum materials alongside measurements from electron microscopy, diffraction and spectroscopy. More broadly, the combination of transferable electronic-state models and systematic first-principles refinement could provide a common computational framework linking materials generation, first-principles evaluation and experimental interpretation.
\section{Methods}

\subsection{Electronic-structure formulation}
\label{sec:m_problem}

We formulate INES within periodic spin-restricted Kohn--Sham DFT in a Gaussian atomic-orbital basis. The same electronic-structure equations define its training objectives, refinements and observables.

\paragraph{Admissible density matrices.} We consider insulating systems with $N_o$ doubly occupied valence orbitals at each sampled wavevector $\mathbf k$. In the nonorthogonal atomic-orbital basis with overlap matrix $S(\mathbf k)$, the occupied orbital coefficients $C_o(\mathbf k)$ satisfy $C_o^\dagger SC_o=I$ and define the density matrix $P=2C_oC_o^\dagger$; the $\mathbf k$ dependence is omitted where no ambiguity arises. To remove near-linear dependencies of the basis, we retain the overlap eigenvectors with eigenvalues above $10^{-6}$ and denote the projector onto this space by $\Pi_S$. An admissible density matrix is Hermitian, is supported on the retained space and satisfies
\begin{equation*}
PSP=2P,\qquad \operatorname{tr}(PS)=2N_o .
\end{equation*}
These conditions make $PS/2$ an idempotent projector onto the occupied space and fix the number of electrons (Supplementary Note~\ref{si:theory_admissible}).

\paragraph{Ground-state stationarity.} The ground state minimizes the Kohn--Sham energy $E_{\mathrm{KS}}[P]$ over admissible density matrices. Its first variation defines the Kohn--Sham matrix $F[P]$,
\begin{equation*}
\delta E_{\mathrm{KS}}=\frac1{N_k}\sum_{\mathbf k}\operatorname{Re}\operatorname{tr}\bigl[F(\mathbf k)\,\delta P(\mathbf k)\bigr],
\end{equation*}
where $N_k$ is the number of sampled wavevectors, and stationarity with respect to admissible variations requires
\begin{equation}
\Pi_S R[P]\Pi_S=0,\qquad R[P]\equiv F[P]\,PS-SP\,F[P].
\label{eq:m_stationarity}
\end{equation}
The energy provides the ground-state training objective, and the residual $R[P]$ measures the departure from stationarity. An admissible density matrix defines occupied and virtual subspaces even when it is not stationary. Within the retained space, we choose semicanonical orbitals $C_o$ and $C_v$ that span these subspaces and diagonalize $F[P]$ separately in each, with diagonal energy matrices $\varepsilon_o$ and $\varepsilon_v$. The remaining coupling between the two subspaces, $F_{vo}=C_v^\dagger F[P]C_o$, satisfies $C_v^\dagger R[P]C_o=2F_{vo}$ and therefore vanishes at stationarity (Supplementary Note~\ref{si:theory_linear}).

\paragraph{First-order field response.} We consider the response to a homogeneous electric field $\mathbf E$ with the ions clamped. The field leaves the overlap matrix unchanged, so the first-order change of an admissible density matrix must satisfy the linearized admissibility conditions. These exclude occupied--occupied and virtual--virtual blocks~\cite{mcweeny1962density} (Supplementary Note~\ref{si:theory_admissible}), and the response to the field component $E_a$ takes the form
\begin{equation}
P_1^{E_a}=2\bigl(C_vZ_aC_o^\dagger+C_oZ_a^\dagger C_v^\dagger\bigr),
\label{eq:m_tangent}
\end{equation}
where the amplitudes $Z_a(\mathbf k)$ describe the field-induced mixing of occupied and virtual orbitals. Eq.~\eqref{eq:m_tangent} defines the form of the learned response: the field projection described below maps the network output onto such amplitudes, so that every output yields an admissible first-order response.

The applied field changes the Kohn--Sham matrix both through its direct coupling to the electrons, $\sum_aE_aW_a$, with the field operator $W_a$ defined below, and through the potential induced by the redistribution of electronic charge. At a self-consistent ground state, differentiating Eq.~\eqref{eq:m_stationarity} with respect to $E_a$ at fixed $\Pi_S$ gives
\begin{equation*}
\Pi_S\bigl(\mathcal A[P]P_1^{E_a}+G_{E_a}[P]\bigr)\Pi_S=0,
\end{equation*}
with
\begin{equation}
\begin{aligned}
\mathcal A[P]P_1&=F_1PS+FP_1S-SP_1F-SPF_1,\\
G_{E_a}[P]&=W_aPS-SPW_a,
\end{aligned}
\label{eq:m_operators}
\end{equation}
where $F_1$ is the change of the Hartree and exchange--correlation potential induced by $P_1$. Substituting Eq.~\eqref{eq:m_tangent} and projecting with $C_v^\dagger(\cdot)C_o$ gives the response equation $HZ_a+g_a=0$, with the electronic Hessian $H$ and the drive $g_a$
\begin{equation}
\begin{aligned}
HZ&=\varepsilon_vZ-Z\varepsilon_o+C_v^\dagger F_1[P_1(Z)]\,C_o,\\
g_a&=C_v^\dagger W_aC_o.
\end{aligned}
\label{eq:m_hessian}
\end{equation}
The first two terms of $HZ$ contain the occupied--virtual energy differences that govern the independent-particle response. The last term describes the self-consistent screening by the induced potential and couples all sampled wavevectors through the induced density. The real-linear operator $H$ governs the curvature of the Kohn--Sham energy along admissible variations and is self-adjoint under $\operatorname{Re}\langle X,Y\rangle$, where $\langle X,Y\rangle=N_k^{-1}\sum_{\mathbf k}\operatorname{tr}[X^\dagger(\mathbf k)Y(\mathbf k)]$ (Supplementary Note~\ref{si:theory_linear}). This symmetry is used in the gradients of the response objective and in the variational refinement described below (Supplementary Notes~\ref{si:theory_grad} and \ref{si:theory_refine}).

\paragraph{Response and Newton equations at a predicted state.} At a self-consistent ground state, $HZ_a+g_a=0$ is the clamped-ion DFPT equation for the chosen field operator in the retained space. The projected equation remains defined at any admissible $P$, including a predicted, nonstationary one, although it is then no longer the complete linearization of Eq.~\eqref{eq:m_stationarity}. For invertible $H$, its solution $Z_a^*(P)=-H^{-1}g_a$ defines the fixed-state response at $P$, with polarizability $\alpha^*(P)$ (Supplementary Notes~\ref{si:theory_linear} and \ref{si:theory_field}). INES learns and refines the response through this equation at the predicted ground state, and $\alpha^*(P_{\mathrm{INES}})$ separates the two parts of the polarizability error in Eq.~\eqref{eq:decomp}.

The same Hessian determines how a nonstationary ground state can be improved. A Newton update seeks a tangent variation $\delta P=P_1(Z_{\mathrm N})$ that cancels the occupied--virtual residual to first order. Imposing $C_v^\dagger\bigl(R[P]+\mathcal A[P]\,\delta P\bigr)C_o=0$ yields
\begin{equation}
HZ_{\mathrm N}=-F_{vo}
\label{eq:m_newton}
\end{equation}
(Supplementary Note~\ref{si:theory_refine}). The response and Newton equations thus share the electronic Hessian: the former is driven by the applied field, the latter by the residual of the predicted ground state.

\paragraph{Electric-field operator.} Evaluating the drive $g_a$ requires the coupling of the electronic states to a homogeneous field. In a crystal the position operator is not lattice periodic, but its interband matrix elements are well defined for separated bands and are given by the Berry connection~\cite{baroni2001dfpt,gonze1997dfpt}. For generalized eigenstates $c_o$ and $c_v$ of the fixed Kohn--Sham matrix with distinct energies $\varepsilon_o$ and $\varepsilon_v$, and with the full overlap space retained~\cite{esteve2023bloch},
\begin{equation}
c_v^\dagger W_ac_o=i\,\frac{c_v^\dagger\bigl(\partial_{k_a}F-\varepsilon_o\,\partial_{k_a}S\bigr)c_o}{\varepsilon_o-\varepsilon_v}+c_v^\dagger\mathcal R_a^\dagger c_o,
\label{eq:m_field}
\end{equation}
where $\mathcal R_a(\mathbf k)$ is the Bloch sum of the position integrals between atomic orbitals, $\partial_{k_a}S=i(\mathcal R_a-\mathcal R_a^\dagger)$, and $\partial_{k_a}F$ is the derivative of the Kohn--Sham matrix at fixed density. At a predicted ground state, the semicanonical orbitals diagonalize $F[P]$ only within the occupied and virtual subspaces; the construction of $W_a$ in this case follows the readouts described below, and Supplementary Note~\ref{si:theory_field} treats discarded overlap directions and the dependence on lattice images.

\subsection{Neural representation and learning}
\label{sec:m_network}

A shared equivariant encoder maps the atomic species, positions and lattice vectors to features on each atom, and two decoders map these features to real-space atomic-orbital blocks of the ground state and of its first-order response to an electric field (Fig.~\ref{fig:1}b). A Bloch sum assembles the blocks into trial matrices on the chosen $\mathbf k$ mesh, and two physical projections impose the conditions derived above.

\paragraph{Equivariant representation.} For real spherical-harmonic orbitals, a rotation $\mathcal Q$ of the structure transforms the block of a matrix between orbitals of angular momenta $l$ and $l'$ on two atoms as $D^{l}(\mathcal Q)\,P_{ll'}\,D^{l'}(\mathcal Q)^{\mathsf T}$, where $D^l$ are real Wigner matrices. The encoder is an equivariant graph transformer of the EquiformerV2 type~\cite{liao2024equiformerv2}, adapted from the implementation of NeuralSCF~\cite{song2026neuralscf}, with three layers, 32 channels for each angular-momentum order up to $l=2$, four attention heads and neighbors within 7~\AA{}. The ground-state decoder uses Graph2Mat-type~\cite{febrer2025graph2mat} equivariant node blocks for individual atoms and edge blocks for atom pairs within 7~\AA{}; Clebsch--Gordan products assemble the blocks from irreducible features so that they obey this rotation rule. The field-response decoder has three layers and predicts blocks of the same form. The field enters as an $l=1$ feature through tensor products in its last layer, and every output term contains exactly one such field factor, so that the predicted response is linear in the field and equivariant under a joint rotation of the structure and the field. Hermitian symmetry is imposed by relating each block to its lattice-translated adjoint, and a Bloch sum gives the trial matrices $\widetilde P(\mathbf k)$ and $\widetilde P_1^{E_a}(\mathbf k)$.

\paragraph{Ground-state projection.} The trial ground-state matrix need not satisfy the admissibility conditions. With $S^{\pm1/2}$ set to zero on the discarded space, the ground-state projection selects the $N_o$ orthonormal eigenvectors $U$ of the full matrix $S^{1/2}\widetilde P S^{1/2}$ with the largest eigenvalues and returns
\begin{equation}
P=2\,S^{-1/2}UU^\dagger S^{-1/2}.
\label{eq:m_projection}
\end{equation}
When $\Pi_SU=U$, $P$ is admissible and is the admissible density matrix closest to the network output, minimizing $\lVert S^{1/2}(P-\widetilde P)S^{1/2}\rVert_F$ (Supplementary Note~\ref{si:theory_admissible}). Its occupied and virtual subspaces define the first-order variations of Eq.~\eqref{eq:m_tangent}.

\paragraph{Field-response amplitudes.} The field projection extracts the amplitudes of the trial response in the semicanonical orbitals of $P$ and rescales each orbital pair,
\begin{equation}
\begin{aligned}
Z_\phi^a&=\tfrac12\,\gamma\circ\bigl(C_v^\dagger S\,\widetilde P_1^{E_a}SC_o\bigr),\\
\gamma_{vo}&=\frac{\Delta_{\mathrm{ref}}}{\max(\Delta_{vo},0.01~\mathrm{eV})}\bigl[1+f_\phi(\Delta_{vo})\bigr],
\end{aligned}
\label{eq:m_fieldproj}
\end{equation}
where $\circ$ is the element-wise product, $\Delta_{vo}(\mathbf k)=\varepsilon_v(\mathbf k)-\varepsilon_o(\mathbf k)$ is the orbital separation and $\Delta_{\mathrm{ref}}=2$~eV. The learned scalar function $f_\phi$ is a perceptron with one hidden layer of 32 units acting on 16 Gaussian functions of $\Delta_{vo}$, with its output layer initialized to zero. Without the factor $\gamma$, Eq.~\eqref{eq:m_fieldproj} recovers the amplitudes of any response of the form of Eq.~\eqref{eq:m_tangent}. The inverse-gap factor incorporates the energy denominator of the independent-particle response, $-g_{a,vo}/\Delta_{vo}$, leaving the decoder to learn the remaining dependence on the field matrix elements and screening. The response reconstructed from $Z_\phi^a$ by Eq.~\eqref{eq:m_tangent} preserves idempotency and the electron count to first order (Supplementary Note~\ref{si:theory_admissible}).

\paragraph{Training from the electronic-structure equations.} The objectives of Eq.~\eqref{eq:objectives} are minimized in two stages, each averaged over the structures of a batch. In the ground-state stage, the encoder and the ground-state decoder minimize the Kohn--Sham energy per cell. A single evaluation of $F$ at each predicted density matrix gives the energy gradient $F(\mathbf k)/N_k$, which is propagated through the ground-state projection using the regularized spectral-projector derivative and through the network by automatic differentiation (Supplementary Note~\ref{si:theory_grad}).

In the field stage, the encoder and the ground-state decoder are frozen, and the field-response decoder minimizes the weighted response residual of Eq.~\eqref{eq:objectives} at the learned ground state, using the field operator of the standard readout described below. The Hessian $H$ and the drives $g_a$ are then fixed for each structure, so that the trainable parameters enter the residual $r_a=HZ_\phi^a+g_a$ only through the learned amplitudes. The weights $w_{vo}=1/\min(\Delta_{vo},8~\mathrm{eV})$ act as a diagonal preconditioner: if screening were neglected and all orbital separations lay below 8~eV, $w\circ r_a$ would equal the amplitude error $Z_\phi^a-Z_a^*$, and screening and the cap make this relation approximate. The self-adjointness of $H$ allows the objective and its gradient with respect to the amplitudes to be evaluated with two applications of $H$ per structure, $HZ_\phi^a$ for the residual and $H(w\circ w\circ r_a)$ for the gradient, each batched over the three field directions (Supplementary Note~\ref{si:theory_grad}). The gradient is then back-propagated through the field projection and decoder without differentiating through the induced density and potential. The parameter gradients of both stages agree with those from automatic differentiation of a separate implementation that keeps the full computational graph, with the same regularized projector derivative in the ground-state stage (Supplementary Note~\ref{si:verif_ops}).

\paragraph{Model sizes and optimization.} Most parameters reside in the output blocks of the decoders, which are specific to each pair of chemical elements, so that the decoders grow with the number of elements, whereas the encoders of all models are nearly identical. The encoder, ground-state decoder and field-response decoder have 0.74, 69.8 and 128 million trainable parameters in the multi-material and supervised models, which are built for 20 elements, 18 of them present in the training set, and 0.73, 0.76 and 1.76 million in the hBN and cubic BN models. The models are listed in Supplementary Table~\ref{tab:s_models}. Models trained from scratch use Adam~\cite{kingma2015adam} with batches of up to eight structures and gradient-norm clipping at 10. In each stage the learning rate rises linearly over the first 5\% of the steps and then decays along a cosine to 2\% of its peak value, which is $10^{-3}$ for the 80 epochs of the ground-state stage and $5\times10^{-3}$ for the 120 epochs of the field stage. Each epoch visits every structure once, a batch of the multi-material set contains at most one structure of each material, and large contractions are evaluated in single precision (Supplementary Table~\ref{tab:s_settings}). The final model averages the last five checkpoints of each stage.

\paragraph{Supervised comparison.} We used the same architecture, structures, training schedule and random seed and changed only the objectives. The first stage minimized $\sum_{\mathbf k}\lVert S^{1/2}(P-P_{\mathrm{DFT}})S^{1/2}\rVert_F^2/\sum_{\mathbf k}\lVert S^{1/2}P_{\mathrm{DFT}}S^{1/2}\rVert_F^2$ against the DFT density matrix. The second stage projected the DFPT response onto amplitudes $Z_a^{\mathrm{DFPT}}$ in the orbitals of the frozen supervised ground state, as in Eq.~\eqref{eq:m_fieldproj} without the factor $\gamma$, and minimized $\tfrac13\sum_a\lVert Z_\phi^a-Z_a^{\mathrm{DFPT}}\rVert^2/\lVert Z_a^{\mathrm{DFPT}}\rVert^2$.

\subsection{Physical readout and refinement}
\label{sec:m_refine}

\paragraph{Field-operator readouts.} The field operator $W_a$ used in training, direct prediction and refinement is constructed at a predicted, generally nonstationary, ground state $P$ by one of two readouts. The fast readout uses the semicanonical orbitals of $P$. The standard readout first takes an auxiliary Newton step, Eq.~\eqref{eq:m_newton}, which serves only to construct $W_a$. If this step lowers the relative occupied--virtual residual, $W_a$ is constructed from the orbitals, orbital energies and fixed-density derivatives of the updated state; otherwise, it is constructed from the eigenstates of the fixed $F[P]$ in the retained space, with the lowest $N_o$ taken as occupied. Both readouts include a term that vanishes at stationarity and accounts for changes of atomic lattice images, and set the occupied--occupied and virtual--virtual blocks of $W_a$ to zero in the basis used to construct it (Supplementary Note~\ref{si:theory_field}). The drive $g_a=C_v^\dagger W_aC_o$ is then formed with the orbitals of $P$, which also define $H$ and the learned amplitudes $Z_\phi^a$. The readout can therefore change $g_a$ but leaves $H$ and $Z_\phi^a$ unchanged, and the response remains defined at $P$. Direct polarizabilities use the fast readout for the hBN models and the standard readout for the cubic BN and multi-material models; refinements use the standard readout, except for the hBN cases listed in Supplementary Table~\ref{tab:s_settings}. Supplementary Note~\ref{si:readouts} and Supplementary Table~\ref{tab:s_readouts} assess the accuracy of the field operator and compare the two readouts for direct and refined polarizabilities.

\paragraph{Response refinement.} The equations used in training remain available at inference, so that each prediction can be refined without retraining (Fig.~\ref{fig:1}a). INES-R holds $P$ and $W_a$ fixed and solves $HZ_a+g_a=0$ in a real subspace shared by the three field directions. For each direction, the subspace contains two starting vectors, the learned response $Z_\phi^a$ and the independent-particle response $Z_{\mathrm i}^a=-D\circ g_a$, together with the preconditioned residual of each, which adds one preconditioned Krylov step. With $r_a(Z)=HZ+g_a$ and $D_{vo}=1/\Delta_{vo}$, without the cap used in training,
\begin{equation*}
\begin{aligned}
\mathcal V=\operatorname{span}_{\mathbb R}\bigl\{&Z_\phi^a,\ Z_{\mathrm i}^a,\\
&D\circ r_a(Z_\phi^a),\ D\circ r_a(Z_{\mathrm i}^a)\bigr\}_{a=x,y,z},
\end{aligned}
\end{equation*}
which has at most twelve spanning vectors $V_j$. With $M_{ij}=\operatorname{Re}\langle V_i,HV_j\rangle$ and $B_{ia}=\operatorname{Re}\langle V_i,g_a\rangle$, the refined amplitudes $Z_{\mathrm R,a}=\sum_jV_jC_{ja}$ follow from the projected system $MC=-B$, which is symmetrized numerically and solved by least squares, as the spanning vectors can be nearly linearly dependent (Supplementary Note~\ref{si:theory_refine}). The two kinds of starting vector complement each other across the validation and test structures (Supplementary Note~\ref{si:refine_estimate}).

\paragraph{Ground-state refinement.} INES-N updates the ground state by one Newton step. It solves Eq.~\eqref{eq:m_newton} by conjugate gradients preconditioned with $D$, forms $\delta P=P_1(Z_{\mathrm N})$ by Eq.~\eqref{eq:m_tangent} and reprojects $P+\delta P$ by Eq.~\eqref{eq:m_projection}. INES-NR follows this step by rebuilding the orbitals, $W_a$, $H$, $g_a$ and the predicted response amplitudes at the updated state and then applies INES-R. For the accuracy benchmark of Fig.~\ref{fig:5}b, the Newton step is solved separately, and the predicted state is retained if the update does not lower the occupied--virtual residual. For the timing benchmark of Fig.~\ref{fig:5}c, the accepted auxiliary state of the standard readout serves as the updated ground state, which avoids a separate INES-N solve (Supplementary Note~\ref{si:refine_cost}). Supplementary Table~\ref{tab:s_settings} lists the integration grids and solver tolerances used in each benchmark.

\paragraph{Reference-free error estimate.} The fixed-state polarizability $\alpha^*(P_{\mathrm{INES}})$ in Eq.~\eqref{eq:decomp} is obtained by solving the response equation at the predicted ground state, with the field operator of the direct prediction, to a relative tolerance of $10^{-8}$. At fixed $P$ and $W_a$, the change of the polarizability on refinement, $\alpha_{\mathrm{INES}}-\alpha_{\mathrm R}$, is the sum of the response part $\alpha_{\mathrm{INES}}-\alpha^*(P)$ and the Galerkin error $\alpha^*(P)-\alpha_{\mathrm R}$. The response part is linear in the learned-amplitude error, whereas the Galerkin error, for positive definite $H$ and a subspace shared by the three field directions, is quadratic in the refined-amplitude error (Supplementary Note~\ref{si:theory_refine}). When refinement brings $\alpha_{\mathrm R}$ close to $\alpha^*(P)$, $\lVert\alpha_{\mathrm{INES}}-\alpha_{\mathrm R}\rVert_F/\lVert\alpha_{\mathrm R}\rVert_F$ therefore estimates the relative magnitude of the response part without a reference calculation (Supplementary Fig.~\ref{fig:s_estimate}).

\subsection{Calculation of physical observables}
\label{sec:m_observables}

Ground-state properties follow from the density matrix $P$, and electric-field response properties from $P$ and its first-order response $P_1^{E_a}$ (Fig.~\ref{fig:1}b). Their dependence on atomic positions gives forces, phonons and vibrational spectra.

\paragraph{Electronic structure and phonons.} Contracting $P$ with the periodic atomic orbitals gives the valence electron density, and the electronic bands follow from the generalized eigenvalues of $F[P]$ in the overlap metric. For hBN (Fig.~\ref{fig:2}c), the bands are evaluated along $\Gamma$--K--M--$\Gamma$ and aligned to the valence-band maximum of each method; the strained cells apply biaxial in-plane strains of $\pm1\%$ and $\pm2\%$ or $c$-axis strains of $\pm2\%$ and $\pm4\%$ to the equilibrium cell, with fractional coordinates held fixed.

Forces of the direct prediction are evaluated as $-\mathrm dE_{\mathrm{KS}}[P(\mathbf R),\mathbf R]/\mathrm d\mathbf R$, including the geometry dependence of the atomic orbitals~\cite{pulay1969forces} and differentiating the predicted density matrix with the same regularized spectral-projector derivative as in training. For INES-N, the occupied projector of the updated state is instead held fixed in the moving L\"owdin-orthogonalized basis~\cite{lowdin1950orthogonalization}; at stationarity, this derivative equals the total derivative. Force constants are obtained by central differences of the forces at atomic displacements of $\pm0.01$~\AA{}. For cubic BN, DFT, INES and INES-N use the same displacements in a 64-atom $2\times2\times2$ conventional supercell with a $3\times3\times3$ $k$ mesh; the force constants are constructed and symmetrized in Phonopy~\cite{togo2023phonopy}, and the dispersion follows $\Gamma$--X--W--K--$\Gamma$--L with 81 points per segment. To isolate the force constants, Fig.~\ref{fig:2}f omits the non-analytical correction~\cite{gonze1997born} for all methods. In Supplementary Fig.~\ref{fig:s_cbn_nac}, INES and INES-N use the same directly predicted electronic dielectric constant and Born effective charges for this correction, and DFT uses its reference values; the phonon inset of Fig.~\ref{fig:1}b combines the INES-N force constants with the reference values (Supplementary Note~\ref{si:gs}).

\paragraph{Field response and polarizability.} Contracting $P_1^{E_a}$ with the periodic atomic orbitals gives the derivative of the valence electron density with respect to the field. Contracting the field response with the field operator gives the polarizability per cell,
\begin{equation}
\alpha_{ab}=-\frac{1}{N_k}\sum_{\mathbf k}\operatorname{Re}\operatorname{tr}\bigl[W_a(\mathbf k)\,P_1^{E_b}(\mathbf k)\bigr],
\label{eq:m_alpha}
\end{equation}
from which the clamped-ion dielectric tensor follows as $\varepsilon_\infty=I+4\pi\alpha/\Omega$ in atomic units, where $\Omega$ is the cell volume.

\paragraph{Density derivatives and Raman tensors.} To compare derivatives along the same atomic motion, the density derivative of Fig.~\ref{fig:2}d and the Raman tensors of Fig.~\ref{fig:3}c are evaluated for all methods along common mode coordinates $Q$, with displacements $\Delta R_{I\alpha}=Qe_{I\alpha}/\sqrt{M_I}$ of atoms $I$ with masses $M_I$, where $e_{I\alpha}$ is the normalized mass-weighted DFT eigenvector. The density derivative $\partial\rho/\partial Q$ is the central difference along the $x$ partner of the high-frequency $E_{2g}$ mode of hBN with $Q=\pm0.062$~amu$^{1/2}$\,\AA{}, a maximum atomic displacement of 0.01~\AA{}; the two displaced cells belong to the normal-mode displacements of the evaluation set. The Raman tensor $\partial\alpha/\partial Q$~\cite{lazzeri2003raman} is obtained by a linear fit to the polarizabilities at $Q=0$, $\pm0.062$ and $\pm0.124$~amu$^{1/2}$\,\AA{}, corresponding to maximum atomic displacements of 0, 0.01 and 0.02~\AA{}, and the Raman activity is $45\bar a^2+7\gamma^2$~\cite{porezag1996infrared}, where $\bar a$ and $\gamma$ are the isotropic and anisotropic invariants of $\partial\alpha/\partial Q$.

\paragraph{Born effective charges.} An atomic displacement moves the basis functions with the atom and relaxes the occupied subspace. At a stationary ground state with consistent field and displacement derivatives, the interchange theorem~\cite{gonze1997born} expresses the relaxation contribution to the Born effective charge through the field-response amplitudes $Z_a$, so that
\begin{equation}
\begin{aligned}
Z^*_{\kappa,ab}={}&Z_\kappa\delta_{ab}+\frac{\partial\mu_a[P_\Pi(u)]}{\partial u_{\kappa b}}\\
&-\frac{2}{N_k}\sum_{\mathbf k}\operatorname{Re}\operatorname{tr}\Bigl[Z_a^\dagger C_v^\dagger\,\frac{\partial R[P_\Pi(u)]}{\partial u_{\kappa b}}\,C_o\Bigr],
\end{aligned}
\label{eq:m_born}
\end{equation}
where $Z_\kappa$ is the charge of the pseudo-ion $\kappa$, $u_{\kappa b}$ its displacement and $\mu_a$ the Berry-phase electronic dipole per cell~\cite{king1993polarization}. The density matrix $P_\Pi(u)=S(u)^{-1/2}S^{1/2}PS^{1/2}S(u)^{-1/2}$ holds the occupied projector fixed in the moving orthogonalized basis, with all overlap directions retained along the displacements considered here. The three terms are the pseudo-ionic charge, the dipole change at fixed occupied projector and the relaxation of the occupied subspace. INES evaluates this expression with the predicted ground state and learned amplitudes, without solving a displacement-response equation for each atomic displacement, and both derivatives are central differences at displacements of $\pm0.01$~\AA{} (Supplementary Note~\ref{si:theory_born}). Supplementary Note~\ref{si:field_born} compares the hBN charges with finite differences of the Berry-phase polarization and examines their dependence on the $k$ mesh.

\paragraph{Vibrational spectra.} The INES spectra of Fig.~\ref{fig:3}c,d combine directly predicted response quantities with frequencies from INES-N. The Raman tensors are evaluated along the DFT mode coordinates defined above, and the mode effective charge $Z_\nu$ is the contraction of the directly predicted Born effective charges with the mass-weighted eigenvector of mode $\nu$ from the direct prediction; the INES-N frequencies are matched to these modes in frequency order within the infrared-active and infrared-inactive groups. DFT uses its own frequencies, eigenvectors and response. Supplementary Table~\ref{tab:s_gamma} lists the zone-center frequencies of hBN, and Supplementary Fig.~\ref{fig:s_hbn_spectra} compares the spectra obtained with directly predicted and INES-N frequencies. In the Raman and infrared spectra, each mode contributes a Lorentzian of half width at half maximum 6~cm$^{-1}$, weighted by its Raman activity or by its infrared activity $|Z_\nu|^2$, and the infrared dielectric function of Fig.~\ref{fig:3}d is, in atomic units,
\begin{equation}
\varepsilon_{jj}(\omega)=\varepsilon_{\infty,jj}+\frac{4\pi}{\Omega}\sum_\nu\frac{|Z_{\nu j}|^2}{\omega_\nu^2-\omega^2-i\Gamma\omega},
\label{eq:m_epsir}
\end{equation}
with damping $\Gamma=4$~cm$^{-1}$; the edges of the Reststrahlen bands are the zeros of its real parts.

\paragraph{Finite-temperature polarizability.} For the trajectory of Fig.~\ref{fig:3}e, the polarizability is tracked through the in-plane anisotropy $(\alpha_{xx}-\alpha_{yy})/2$ and $\alpha_{zz}$ of the symmetrized tensor per atom. The mean of each INES channel over the 400 frames is subtracted from the INES trace and from the DFPT points alike, so that a constant offset between the two methods remains visible. Pearson correlations and fluctuation errors are evaluated at the eight DFPT frames, the latter after subtracting from each method its own mean over these frames (Supplementary Note~\ref{si:field_traj}).

In Fig.~\ref{fig:3}f, $\alpha_{zz}$ per atom of 19 thermal configurations of a 16-atom cell is referred to the equilibrium value of the same method, rather than to the common DFPT tensor of Fig.~\ref{fig:3}b. The contribution first order in the atomic displacements vanishes by symmetry for ideal hBN at fixed cell, as no zone-center optical mode is totally symmetric and displacements at finite wavevector do not change a macroscopic tensor at first order. Its small numerical residual along the two high-frequency $E_{2g}$ coordinates is removed using the Raman tensors of the same method. The fraction of the increment recovered by INES is the ratio of the mean increments over the 19 configurations. Supplementary Note~\ref{si:num_k} examines the dependence of the increments on the out-of-plane $k$ sampling.

\paragraph{Interfacial electrostatic potentials.} The electrostatic potential $V$ is obtained from the valence electron density and Gaussian ionic charges by solving the Poisson equation. For the stacked interfaces of Fig.~\ref{fig:5}d, the planar potential is macroscopically averaged~\cite{baldereschi1988band} over a window of one interlayer spacing centered on the middle layer of each trilayer, and $\Delta V$ is the difference between the two averages, upper minus lower (Supplementary Note~\ref{si:refine_interface}). For the twisted interfaces of Fig.~\ref{fig:5}e, $\Delta V_h(x,y)=V(x,y,z_0+h)-V(x,y,z_0-h)$ is the local potential difference across the interlayer mid-plane $z_0$, with $h=1$~\AA{}. The same in-plane low-pass filter is applied to the maps of all methods to isolate the moir\'e-scale modulation, and the cell average of the DFT map is subtracted from every map to give $\delta V_h$ (Supplementary Note~\ref{si:refine_twist}).

\subsection{Training and evaluation datasets}
\label{sec:m_data}

We used separate hBN and cubic BN models to test predictions for new atomic configurations and for cells larger than those used in training (Figs.~\ref{fig:2} and \ref{fig:3}). We then tested a single multi-material model on new crystal structures and chemical compositions (Figs.~\ref{fig:4} and \ref{fig:5}a--c). For the interfacial applications of Fig.~\ref{fig:5}d,e, we fine-tuned the hBN model without labels on interface structures. Supplementary Table~\ref{tab:s_models} summarizes the models.

\paragraph{Bulk hBN.} We trained the hBN model on 524 configurations with 4--32 atoms, including the equilibrium cell of the Materials Project~\cite{jain2013mp}, with $a=2.512$~\AA{} and $c=7.707$~\AA{}. Of these, 460 were built from the primitive cell and its $2\times2\times1$, $2\times3\times1$, $1\times1\times2$ and $2\times2\times2$ supercells with random biaxial in-plane strains of up to 3\%, out-of-plane strains of up to 6\%, traceless in-plane strains with components of up to 2\%, rigid interlayer shifts of up to 0.2~\AA{} and Gaussian atomic displacements with standard deviations of up to 0.06~\AA{}. The remaining 64 configurations, containing 16 or 24 atoms, were sampled every 200~fs from Langevin molecular dynamics at 300 and 600~K using the pretrained MACE-MPA-0 potential~\cite{batatia2025foundation}. Supplementary Note~\ref{si:scaling} and Supplementary Table~\ref{tab:s_scaling} compare the full model with models trained on nested subsets of 66, 131 and 262 configurations.

Ground-state errors were evaluated on 52 held-out configurations (Fig.~\ref{fig:2}a), and field-response errors on the 40 of them with 4--24 atoms (Fig.~\ref{fig:3}b). These 40 comprised 11 deformed cells generated in the same way with other random seeds, ten displacements of the four-atom cell along zone-center normal modes and 19 thermal configurations with 16 atoms, which also form the set of Fig.~\ref{fig:3}f and were sampled at 300 and 600~K using a different pretrained potential, MACE-MH-1~\cite{batatia2025crosslearning}. The remaining 12 configurations were 36-atom $3\times3\times1$ supercells, larger than any training cell, and belonged to the 39 configurations of this supercell used to compare forces (Fig.~\ref{fig:2}e). These comprised 30 snapshots from 36-atom trajectories generated in the same way at 300 and 600~K, seven cells with random strains of up to 3\% and Gaussian displacements with standard deviations of 0.02--0.06~\AA{}, and two cells displaced along the high-frequency $E_{2g}$ mode with a maximum atomic displacement of 0.01~\AA{}.

\paragraph{Molecular-dynamics trajectory.} For Fig.~\ref{fig:3}e, we evaluated the hBN model on a 64-atom $4\times4\times1$ supercell. The trajectory was generated with MACE-MH-1~\cite{batatia2025crosslearning,batatia2022mace} fine-tuned on 85 configurations with 36 atoms, whose INES-N energies and forces were obtained with a separately trained hBN model. After 2~ps of Langevin equilibration at 300~K, the cell was propagated at constant energy with a time step of 0.5~fs. INES evaluated the polarizability of 400 frames spaced by 8~fs and of eight frames spaced by 0.88~ps from 0.48 to 6.64~ps, which were also evaluated with DFPT; four of these eight frames lie in the plotted interval. All INES evaluations of this trajectory used the mixed-precision readout and $k$ step of Supplementary Table~\ref{tab:s_settings}. All hBN trajectories in this work used a harmonic restraint on the in-plane center of mass of each layer to suppress interlayer sliding.

\paragraph{Cubic BN.} The cubic BN model was trained on 248 configurations with up to 54 atoms, derived from the lattice constant of 3.6365~\AA{} obtained from a third-order Birch--Murnaghan equation-of-state fit~\cite{birch1947finite} with ASE~\cite{larsen2017atomic} at the reference settings; the 224 configurations with at most 32 atoms entered the field stage. The 64-atom supercell used for the force constants of Fig.~\ref{fig:2}f is larger than any training cell. The dielectric response of this model is reported in Supplementary Note~\ref{si:gs}.

\paragraph{Multi-material training set.} Candidate materials were taken from a published DFPT phonon dataset~\cite{petretto2018dielectric}, considering parent cells of at most eight atoms and materials of at most three elements drawn from a set of 32 elements, namely 30 s- and p-block elements together with Zn and Cd. The parent material was required to have a PBE band gap of at least 0.5~eV, taken from a published dielectric dataset~\cite{petousis2017screen} where available and otherwise computed at the reference settings.

Structural classification was based on the first coordination shell of each atom, defined by a distance cutoff of 1.15 times its shortest interatomic distance. The material family comprises adamantine structures, in which all atoms are four-coordinated, and ordered-vacancy structures, in which cations are four-coordinated and anions are three- or four-coordinated. Filled tetrahedral structures were classified using the same criteria after excluding Li from the coordination analysis.

Each of the 40 training materials contributed its equilibrium cell from the Materials Project~\cite{jain2013mp} and nine perturbed configurations, giving 400 structures spanning 18 elements (Supplementary Table~\ref{tab:s_compounds}). INES and its supervised counterpart used all 400 structures in the ground-state stage and the same 397 in the field stage. The three excluded structures were those for which the learned ground state of the label-free model lacked a positive occupied--virtual energy separation at one or more sampled $k$ points.

\paragraph{Transfer across structures and compositions.} The 78 validation structures were additional perturbed configurations of the training materials and provided a baseline for transfer within the same structural family and set of elements (Fig.~\ref{fig:4}a). The 42 test structures comprised three groups (see Data Availability). First, 20 new polymorphs kept the composition of a training material but changed its crystal structure. Second, nine ternary compositions absent from training each contributed an equilibrium and a perturbed configuration, giving 18 structures; each pair of elements in these ternaries occurred together in at least one training material. For example, training included Cd and Ga in CdGa$_2$Se$_4$, Cd and S in CdS, and Ga and S in ZnGa$_2$S$_4$, whereas CdGa$_2$S$_4$ (structure 3 of Fig.~\ref{fig:4}d) was held out. Third, AlN and GaN each contributed a wurtzite and a zinc-blende structure; training included their alloy AlGaN$_2$, but neither binary end member. All polymorph and end-member structures and one configuration of each ternary were perturbed with Gaussian atomic displacements with standard deviations of 0.02--0.06~\AA{} and random homogeneous strains with components of up to 2\%.

\paragraph{Main-text subset.} The main-text analysis uses the structures whose reference fundamental gap on the sampled $k$ mesh exceeds 1~eV, a threshold established on the validation set. These are 45 of the 78 validation structures and 30 of the 42 test structures: 13 new polymorphs, 13 configurations of seven unseen ternary compositions and all four end-member structures. Supplementary Tables~\ref{tab:s_medians} and \ref{tab:s_refine} report direct and refined results for all 42 test structures and separately for the 12 with gaps of at most 1~eV, and Supplementary Fig.~\ref{fig:s_bands} shows the band structures of all 42. The sensitivity of the reference polarizabilities to Brillouin-zone sampling is examined in Supplementary Note~\ref{si:num_k}.

\paragraph{Stacked and twisted hBN interfaces.} The training set of the hBN model contained no parallel-stacked interface. For Fig.~\ref{fig:5}d,e, the hBN model was fine-tuned without labels on 246 configurations spanning stacking, interface, twisted and bulk geometries, with up to 28 atoms per cell and interface separations of 3.0--3.9~\AA{}. Fine-tuning used the objectives of Eq.~\eqref{eq:objectives} for 40 and 60 epochs, with peak learning rates of $2\times10^{-4}$ and $10^{-3}$ in the ground-state and field stages, respectively; four configurations were omitted from the field stage because of GPU memory constraints, leaving 242. The fine-tuned model was evaluated on 24 held-out stacked interface cells; the fine-tuning set included other cells with the same two-trilayer construction and shifts along the same stacking path (Supplementary Note~\ref{si:refine_interface} and Supplementary Table~\ref{tab:s_finetune}). The twisted cells adapted the 28-, 76- and 148-atom commensurate hBN geometries of ref.~\cite{lou2026moire} to three-dimensional periodicity (Supplementary Note~\ref{si:refine_twist} and Supplementary Table~\ref{tab:s_twist}). The fine-tuning set included configurations of the 28-atom cell, whereas the 76- and 148-atom cells are larger than any cell used in training or fine-tuning.

\subsection{Reference calculations and benchmarking}
\label{sec:m_reference}

\paragraph{Reference calculations.} For each structure, the predictions and the DFT or DFPT reference share the exchange--correlation functional, pseudopotentials, atomic-orbital basis, occupation convention and $\Gamma$-centered $k$ mesh, so that errors against the reference measure agreement on that mesh. We used the PBE functional~\cite{perdew1996pbe}, GTH-PBE pseudopotentials~\cite{goedecker1996gth,krack2005potentials} and periodic Gaussian integrals from PySCF~\cite{sun2020pyscf}, with the GTH-DZVP basis and GTH-DZVP-MOLOPT-SR for Zn, Se, Cd, In, Sb and Te~\cite{vandevondele2007molopt}. The references comprise the self-consistent ground state and, where required, the clamped-ion response to a homogeneous electric field from DFPT~\cite{baroni2001dfpt,gonze1997dfpt}, obtained by solving $HZ_a+g_a=0$ at that ground state; the resulting polarizability is denoted $\alpha_{\mathrm{DFT}}$ in Eq.~\eqref{eq:decomp}. The GPU code that implements the equations above for INES, built on PySCF, also computed most references. Supplementary Note~\ref{si:verif_impl} specifies the implementation used for each reference, and Supplementary Notes~\ref{si:verif_ref} and \ref{si:verif_ops} verify the code against independent calculations and automatic differentiation.

\paragraph{Real-space integration.} Densities and potentials are evaluated on uniform real-space grids. The full grid is the mesh that PySCF generates for each cell at a precision setting of $10^{-10}$, and the model grid has one third as many points along each lattice vector, rounded up. Training, direct polarizability predictions, INES-R and $\alpha^*$ used the model grid, whereas energies, band gaps, forces, force constants and Born effective charges were evaluated on the full grid for predictions and references alike. The reference SCF and DFPT calculations used the full grid, except that for the 40 hBN evaluation cells with 4--24 atoms and the equilibrium cell, the response equation was solved on the model grid at the PySCF ground states, separately for each field direction, by preconditioned conjugate-gradient least squares. Supplementary Note~\ref{si:num_grid} examines the effect of the integration grid and checks these hBN references, and Supplementary Table~\ref{tab:s_settings} lists the grid, floating-point precision and solver tolerances of each calculation, including the Newton updates.

\paragraph{Brillouin-zone sampling.} For an $n_1\times n_2\times n_3$ supercell of the primitive hBN cell, we used a $\lceil6/n_1\rceil\times\lceil6/n_2\rceil\times1$ mesh, that is, the $6\times6\times1$ mesh of the primitive cell scaled by the in-plane replication, unless a dedicated mesh is stated, as for the Born effective charges ($6\times6\times4$). For cubic BN, an $n\times n\times n$ supercell of the primitive cell used $\lceil8/n\rceil$ points along each direction, and the eight-atom conventional cell a $6\times6\times6$ mesh. For the multi-material sets, the mesh has $\lceil|\mathbf b_i|/\Delta k\rceil$ points along each reciprocal-lattice vector $\mathbf b_i$, with $\Delta k=0.5$~\AA$^{-1}$ for cells of up to four atoms and 0.67~\AA$^{-1}$ for larger cells; six validation structures used the mesh of the corresponding equilibrium cell (Supplementary Note~\ref{si:fig4}). The sensitivity of the reference polarizabilities to the mesh was examined on two successively denser meshes for 18 test structures and at denser out-of-plane sampling for hBN (Supplementary Note~\ref{si:num_k}). For 12 of these test structures, the trained models were also evaluated without retraining on meshes with twice as many points along each reciprocal-lattice vector, with errors measured against DFPT on the same mesh (Supplementary Note~\ref{si:num_transfer}).

\paragraph{Error measures.} The energy error is $(E_{\mathrm{KS}}[P]-E_{\mathrm{DFT}})/N_{\mathrm{at}}$ for $N_{\mathrm{at}}$ atoms, with both energies evaluated by the same implementation. This signed difference is nonnegative when the reference minimizes the discrete functional over admissible states, and its magnitude is reported as the absolute energy error. Density errors are relative real-space $L^2$ norms including the quadrature weights, evaluated for prediction and reference on a common grid; for the field-induced density, the error is the largest over the three field directions unless a direction is specified. The polarizability error is $\lVert\alpha-\alpha_{\mathrm{DFT}}\rVert_F/\lVert\alpha_{\mathrm{DFT}}\rVert_F$ for the full $3\times3$ tensor, Raman tensors are compared in the same way, and the dielectric error is the relative error of $\operatorname{tr}(\varepsilon_\infty)/3$. The band-gap error is the absolute difference between the Kohn--Sham gaps of the predicted and the reference density matrix, on the sampled $k$ mesh for the multi-material statistics and along the indicated high-symmetry path for the band-structure examples. Phonon frequencies are sorted at each wavevector and compared branch by branch; for cubic BN, the root-mean-square deviation pools all 2,430 frequency differences of the six branches at the 405 path points, and the median relative deviation is taken over the frequencies whose DFT value exceeds 200~cm$^{-1}$. For the held-out materials, medians are taken over structures.

\paragraph{Model construction cost.} Training and inference were timed on NVIDIA RTX PRO 6000 Blackwell Server Edition GPUs (96~GB). For each multi-material model, we summed the elapsed times of single-GPU jobs for problem preparation and optimization in training and, for the supervised model, for setting up and generating the DFT and DFPT labels of all 400 training structures. Both totals exclude process start-up, model and optimizer initialization, final checkpoint averaging and the validation and test references (Supplementary Note~\ref{si:cost}).

\paragraph{Inference time.} Inference was timed on one GPU for six of the 30 test structures of Fig.~\ref{fig:5}b, and each time is given relative to the reference time of the same structure (Fig.~\ref{fig:5}c). Direct prediction comprised the preparation of the structure on the model grid, the prediction of the ground state and field response, the construction of the response operators and the evaluation of the polarizability; INES-R added the subspace solve, and INES-NR added the same response steps at the accepted auxiliary Newton state. The reference comprised preparation, a minimal-basis (MINAO) initial guess, SCF and DFPT. The device was synchronized between stages and model loading was excluded; each structure was run three times in succession in one process, the second run is reported, and the reference was timed once after the third (Supplementary Table~\ref{tab:s_timing}). The hBN size scan of Supplementary Fig.~\ref{fig:s_scaling} followed a separate protocol (Supplementary Note~\ref{si:refine_cost}). In a control on five calibration structures outside the test set, SCF and a full-grid Newton step were started from the same predicted density matrix, and their elapsed times were compared at a matched occupied--virtual residual (Supplementary Note~\ref{si:refine_cost}).

\begingroup\small
\section*{Data availability}

The data supporting this study will be made publicly available upon acceptance of the manuscript.

\section*{Code availability}

The source code required to reproduce the results presented in this work will be made publicly available upon acceptance of the manuscript.

\section*{Competing interests}
The authors declare no competing interests.

\begin{acknowledgments}

This work is partly supported by the U.S. Department of Energy (DOE), Office of Science, Basic Energy Sciences (BES) under the Genesis Mission Phase II project: AI-empowered Design of Functional Quantum Magnets (QuMIND).
The authors used ChatGPT (OpenAI) for language editing and readability improvements and take full responsibility for the final manuscript.

\end{acknowledgments}

\section*{Author Contributions}

T.Z., Y.C., and Z.C. conceived the research.
T.Z. and Z.C. developed the code.
T.Z., R.L., and T.S. performed the computations and analysis.
Y.C. and Z.C. supervised the research.
T.Z. and Z.C. wrote the initial draft of the manuscript, with input and revisions from all authors.

\endgroup
\renewcommand{\bibfont}{\fontsize{9}{11}\selectfont}
\bibliography{references}

\clearpage
\onecolumngrid
\makeatletter\def\input@path{{si/}}\makeatother
\graphicspath{{figures/}{si/figs/}}
\renewcommand{\thesection}{\arabic{section}}
\renewcommand{\thesubsection}{\thesection.\arabic{subsection}}
\setcounter{section}{0}\setcounter{figure}{0}\setcounter{table}{0}\setcounter{equation}{0}
\renewcommand{\thefigure}{S\arabic{figure}}
\renewcommand{\thetable}{S\arabic{table}}
\renewcommand{\theequation}{S\arabic{equation}}
\renewcommand{\theHsection}{supp.\arabic{section}}
\renewcommand{\theHfigure}{supp.\arabic{figure}}
\renewcommand{\theHtable}{supp.\arabic{table}}
\renewcommand{\theHequation}{supp.\arabic{section}.\arabic{equation}}
\makeatletter\renewcommand\p@subsection{}\makeatother

\section*{Supplementary Information}
\addcontentsline{toc}{section}{Supplementary Information}
Supplementary Table~\ref{tab:s_models} summarizes the models used in this work. Supplementary Notes~\ref{si:theory} and \ref{si:verification} give the derivations behind the equations of Methods and the verification of their implementation. Supplementary Notes~\ref{si:gs}--\ref{si:refine} provide supporting results for Figs.~\ref{fig:2}--\ref{fig:5}, together with the dependence of the hBN model on the number of training structures, and Supplementary Note~\ref{si:numerics} examines the numerical discretization of the calculations and evaluates the trained models on denser $k$ meshes. Throughout, INES denotes Implicit Neural Electronic Structure, and INES-R, INES-N and INES-NR refer to response refinement, Newton refinement of the ground state and their combined application, respectively. The model and full integration grids are defined in Methods.

\begin{table}[h]
\caption{\textbf{Electronic-state models used in this work.} All models listed here share the architecture and, except for the supervised model, the two-stage label-free training described in Methods. Epochs are given for the ground-state and the field stage. Here hBN and cBN denote hexagonal and cubic boron nitride. The field-operator comparison of Supplementary Note~\ref{si:readouts} and the force-field training data for the trajectory of Fig.~\ref{fig:3}e were obtained with separately trained models.}
\label{tab:s_models}
\small
\begin{tabular}{lp{0.52\textwidth}ll}
\hline
Model & Training structures & Epochs & Used in \\
\hline
hBN & 524 hBN configurations with 4--32 atoms & 80 + 120 & Figs.~1--3 \\
hBN, subsets & nested subsets of 262, 131 and 66 of the hBN configurations & 80 + 120 & Supplementary Note~\ref{si:scaling} \\
cBN & 248 cubic BN configurations (224 in the field stage) & 80 + 120 & Figs.~1b, 2f \\
Multi-material & 400 structures of 40 materials with 18 elements (397 in the field stage) & 80 + 120 & Figs.~4, 5a--c \\
Supervised & the structures of the multi-material model, with DFT and DFPT labels & 80 + 120 & Fig.~4 \\
hBN, fine-tuned & the hBN model, fine-tuned on 246 configurations (242 in the field stage) & 40 + 60 & Fig.~5d,e \\
\hline
\end{tabular}
\end{table}

\section{Supplementary theoretical formulation}
\label{si:theory}
\subsection{Admissible ground states and first-order responses}
\label{si:theory_admissible}

All matrices below refer to one sampled wavevector $\mathbf k$ unless a sum over $\mathbf k$ is written. With $\Pi_S$ the projector onto the retained overlap space of Methods, we assume $\operatorname{rank}\Pi_S\ge N_o$. The powers $S^{\pm1/2}$ act on this space and vanish on its complement.
A Hermitian density matrix supported on $\operatorname{ran}\Pi_S$ is admissible if it can be written as $P=2C_oC_o^\dagger$ with $C_o^\dagger SC_o=I$ for $N_o$ orbitals, which is equivalent to
\begin{equation}
PSP=2P,\qquad \operatorname{tr}(PS)=2N_o .
\label{eq:s_admissible}
\end{equation}
The ground-state projection forms $M=S^{1/2}\widetilde PS^{1/2}$ from the Hermitian part of the network output $\widetilde P$, takes the $N_o$ orthonormal eigenvectors $U$ of $M$ with the largest eigenvalues and returns $P=2S^{-1/2}UU^\dagger S^{-1/2}$. If $\Pi_SU=U$, then $C_o^\dagger SC_o=U^\dagger\Pi_SU=I$ for $C_o=S^{-1/2}U$, giving $PSP=2P$ and $\operatorname{tr}(PS)=2N_o$. Each admissible $P$ corresponds to an orthogonal projector $Q$ of rank $N_o$ supported on $\operatorname{ran}\Pi_S$, and
\begin{equation}
\bigl\lVert S^{1/2}(P-\widetilde P)S^{1/2}\bigr\rVert_F^2=\lVert 2Q-M\rVert_F^2=4N_o-4\operatorname{tr}(QM)+\lVert M\rVert_F^2
\end{equation}
is minimized by the leading subspace of $M$ within $\operatorname{ran}\Pi_S$ (Ky Fan's maximum principle~\cite{fan1949theorem}). Under the condition $\Pi_SU=U$, this gives $Q=UU^\dagger$.

A first-order change $P_1$ that keeps $P$ admissible satisfies the linearized conditions~\cite{mcweeny1962density}
\begin{equation}
P_1SP+PSP_1=2P_1,\qquad \operatorname{tr}(P_1S)=0 ,
\label{eq:s_tangent_conditions}
\end{equation}
since the clamped-ion field response leaves $S$ unchanged. With the virtual orbitals $C_v$ completing $C_o$ to an $S$-orthonormal basis of the retained space, write $P_1=C_oK_{oo}C_o^\dagger+C_oK_{vo}^\dagger C_v^\dagger+C_vK_{vo}C_o^\dagger+C_vK_{vv}C_v^\dagger$. The first condition reduces to $C_oK_{oo}C_o^\dagger=C_vK_{vv}C_v^\dagger$, so that $K_{oo}=K_{vv}=0$, and the trace condition then holds automatically. The general solution is therefore
\begin{equation}
P_1=2\bigl(C_vZC_o^\dagger+C_oZ^\dagger C_v^\dagger\bigr),
\label{eq:s_tangent}
\end{equation}
so the occupied--virtual amplitudes $Z(\mathbf k)=\tfrac12K_{vo}(\mathbf k)$ parametrize all admissible first-order variations. For an admissible ground state, the field projection maps the network output onto occupied--virtual amplitudes and thus yields an admissible first-order response for any output; $Z=\tfrac12C_v^\dagger SP_1SC_o$ recovers the amplitudes from $P_1$.

\subsection{Electronic Hessian and linear response}
\label{si:theory_linear}

The Kohn--Sham energy per cell~\cite{kohn1965ks} is
\begin{equation}
E_{\mathrm{KS}}[P]=\frac1{N_k}\sum_{\mathbf k}\operatorname{tr}\bigl[P(\mathbf k)h(\mathbf k)\bigr]+E_{\mathrm{Hxc}}[\rho]+E_{\mathrm{nn}},\qquad
\rho(\mathbf r)=\frac1{N_k}\sum_{\mathbf k}\sum_{\mu\nu}\chi_{\mu\mathbf k}(\mathbf r)\,P_{\mu\nu}(\mathbf k)\,\chi_{\nu\mathbf k}^*(\mathbf r),
\label{eq:s_energy}
\end{equation}
where $h$ is the one-electron matrix, $E_{\mathrm{Hxc}}$ the Hartree and exchange--correlation energy, $E_{\mathrm{nn}}$ the ion--ion energy and $\chi_{\mu\mathbf k}(\mathbf r)=\sum_{\mathbf T}e^{i\mathbf k\cdot\mathbf T}\chi_\mu(\mathbf r-\mathbf T)$ the Bloch sum of the atomic orbital $\chi_\mu$ over the lattice vectors $\mathbf T$. For any variation, $\delta E_{\mathrm{KS}}=N_k^{-1}\sum_{\mathbf k}\operatorname{Re}\operatorname{tr}[F(\mathbf k)\,\delta P(\mathbf k)]$ with the Kohn--Sham matrix $F=h+V_{\mathrm{Hxc}}[\rho]$. In the semicanonical orbitals of Methods, with $C_o$ spanning the occupied space defined above, $F$ is diagonal within the occupied and the virtual blocks, and the occupied--virtual block $F_{vo}=C_v^\dagger FC_o$ remains.

Along the admissible path $P(t)=2C_o(t)C_o(t)^\dagger$ with $C_o(t)=(C_o+tC_vZ)(I+t^2Z^\dagger Z)^{-1/2}$, whose tangent is Eq.~\eqref{eq:s_tangent}, the energy expands as
\begin{equation}
E_{\mathrm{KS}}[P(t)]=E_{\mathrm{KS}}[P]+4t\operatorname{Re}\langle F_{vo},Z\rangle+2t^2\operatorname{Re}\langle Z,HZ\rangle+O(t^3),
\label{eq:s_expansion}
\end{equation}
with $\langle X,Y\rangle=N_k^{-1}\sum_{\mathbf k}\operatorname{tr}[X(\mathbf k)^\dagger Y(\mathbf k)]$ and the electronic Hessian
\begin{equation}
HZ=\varepsilon_vZ-Z\varepsilon_o+C_v^\dagger F_1[P_1(Z)]\,C_o .
\label{eq:s_hessian}
\end{equation}
Here, $F_1$ is the change of $V_{\mathrm{Hxc}}$ induced by $P_1(Z)$: the Hartree potential of the induced density $\rho_1$, obtained from $P_1$ as $\rho$ is from $P$, plus the exchange--correlation kernel of the Perdew--Burke--Ernzerhof (PBE) functional~\cite{perdew1996pbe} acting on $\rho_1$ and $\nabla\rho_1$, both at the density of $P$. The first-order term in Eq.~\eqref{eq:s_expansion} follows from $\operatorname{tr}[FP_1(Z)]=4\operatorname{Re}\operatorname{tr}[F_{vo}^\dagger Z]$; the second-order term collects $\operatorname{tr}[FP'']$ with $P''=\mathrm d^2P/\mathrm dt^2$, which gives $\varepsilon_vZ-Z\varepsilon_o$, and the second derivative of $E_{\mathrm{Hxc}}$, which gives the screening term. Stationarity on the admissible manifold thus requires $F_{vo}=0$ at every $\mathbf k$. This is equivalent to $\Pi_S R[P]\Pi_S=0$ because $C_v^\dagger RC_o=2F_{vo}$ and the occupied--occupied and virtual--virtual blocks of $R$ vanish identically.

The operator $H$ is self-adjoint with respect to $\operatorname{Re}\langle\cdot,\cdot\rangle$. Because the induced potential $v_1[Z]$, whose matrix is $F_1$, satisfies $\int v_1[Z]\,\rho_1[Y]\,\mathrm d\mathbf r=N_k^{-1}\sum_{\mathbf k}\operatorname{tr}[P_1(Y)F_1]=4\operatorname{Re}\langle Y,C_v^\dagger F_1C_o\rangle$,
\begin{equation}
\operatorname{Re}\langle Y,HZ\rangle=\operatorname{Re}\langle Y,\varepsilon_vZ-Z\varepsilon_o\rangle+\tfrac14\int\!\!\int\rho_1[Y](\mathbf r)\,f_{\mathrm{Hxc}}(\mathbf r,\mathbf r')\,\rho_1[Z](\mathbf r')\,\mathrm d\mathbf r\,\mathrm d\mathbf r',
\label{eq:s_selfadjoint}
\end{equation}
where $f_{\mathrm{Hxc}}$ is the second functional derivative of $E_{\mathrm{Hxc}}$ (for the gradient-corrected functional the double integral includes the terms in $\nabla\rho_1$). Both terms are symmetric in $Y$ and $Z$. At a local minimum the second variation is nonnegative. At a nondegenerate minimum $H$ is positive definite on the real occupied--virtual tangent space.

A homogeneous field $\mathbf E$ adds $\sum_aE_aW_a$ to $F$. Differentiating $\Pi_S R[P]\Pi_S=0$ with respect to $E_a$ at fixed $\Pi_S$ gives $\Pi_S\bigl(\mathcal A[P]P_1^{E_a}+G_{E_a}[P]\bigr)\Pi_S=0$, with the operators of Methods Eq.~\eqref{eq:m_operators},
\begin{equation}
\mathcal A[P]P_1=F_1PS+FP_1S-SP_1F-SPF_1,\qquad G_{E_a}[P]=W_aPS-SPW_a .
\label{eq:s_linearized}
\end{equation}
For $P_1$ of the form of Eq.~\eqref{eq:s_tangent}, the relations $C_o^\dagger SC_o=I$ and $C_v^\dagger SC_o=0$ and the semicanonical form give, at any admissible $P$,
\begin{equation}
\tfrac12C_v^\dagger\bigl(\mathcal A[P]P_1\bigr)C_o=HZ,\qquad \tfrac12C_v^\dagger G_{E_a}C_o=C_v^\dagger W_aC_o\equiv g_a .
\label{eq:s_ovproj}
\end{equation}
Both operators are anti-Hermitian, so their virtual--occupied blocks also fix the occupied--virtual ones. The occupied--occupied and virtual--virtual blocks of $\mathcal A[P]P_1$, $2(F_{vo}^\dagger Z-Z^\dagger F_{vo})$ and $2(F_{vo}Z^\dagger-ZF_{vo}^\dagger)$, vanish at a ground state, and those of $G_{E_a}$ vanish identically. At a ground state, $HZ_a+g_a=0$ is therefore the complete clamped-ion DFPT equation on the retained space for the chosen field operator~\cite{baroni2001dfpt,gonze1997dfpt}. At a nonstationary $P$, where these blocks need not vanish, the projected equation still defines a response at that fixed state, which is used in Supplementary Notes~\ref{si:theory_field} and \ref{si:theory_refine}. The same electronic Hessian thus governs both the local curvature of the ground-state energy, Eq.~\eqref{eq:s_expansion}, and the linear response to an external perturbation. For $H>0$, $Z_a$ minimizes $J_a(Z)=\operatorname{Re}\langle Z,HZ\rangle+2\operatorname{Re}\langle g_a,Z\rangle$, a scaled Hylleraas functional~\cite{gonze1995adiabatic}. Since only the occupied--virtual block of $W_a$ enters,
\begin{equation}
\alpha_{ab}=-\frac1{N_k}\sum_{\mathbf k}\operatorname{Re}\operatorname{tr}\bigl[W_aP_1^{E_b}\bigr]=-4\operatorname{Re}\langle g_a,Z_b\rangle ,
\label{eq:s_alpha}
\end{equation}
so for the solution $Z_b=-H^{-1}g_b$, which exists for invertible $H$, $\alpha_{ab}=4\operatorname{Re}\langle g_a,H^{-1}g_b\rangle$ is symmetric. For $H>0$ the polarizability is positive semidefinite, and is positive definite when the three field drives are linearly independent over the reals.

\subsection{Electric-field operator in periodic systems}
\label{si:theory_field}

The position operator is not lattice periodic, but its matrix elements between different bands at the same $\mathbf k$ are well defined and given by the interband Berry connection~\cite{baroni2001dfpt,gonze1997dfpt}. For orbitals $\psi_n=\sum_\mu\chi_{\mu\mathbf k}c_{\mu n}$ with cell-periodic parts $u_n=e^{-i\mathbf k\cdot\mathbf r}\psi_n$,
\begin{equation}
\langle\psi_v|r_a|\psi_o\rangle=i\langle u_v|\partial_{k_a}u_o\rangle=i\,c_v^\dagger S\,\partial_{k_a}c_o+c_v^\dagger\mathcal R_a^\dagger c_o ,
\label{eq:s_berryconn}
\end{equation}
where $\mathcal R_a(\mathbf k)_{\mu\nu}=\sum_{\mathbf T}e^{i\mathbf k\cdot\mathbf T}\langle\chi_\mu|r_a|\chi_\nu(\cdot-\mathbf T)\rangle$. The second term comes from the $\mathbf k$ dependence of the Bloch phases of the basis functions; the same lattice sum gives $\partial_{k_a}S=i(\mathcal R_a-\mathcal R_a^\dagger)$. With the full overlap space retained and the occupied and virtual bands separated, differentiating $Fc_o=\varepsilon_oSc_o$ and projecting onto a generalized eigenvector $c_v$ gives~\cite{esteve2023bloch}
\begin{equation}
c_v^\dagger S\,\partial_{k_a}c_o=\frac{c_v^\dagger\bigl(\partial_{k_a}F-\varepsilon_o\,\partial_{k_a}S\bigr)c_o}{\varepsilon_o-\varepsilon_v},
\label{eq:s_pert}
\end{equation}
with $\partial_{k_a}F$ evaluated at fixed density.

The implementation evaluates these expressions on the retained space and at predicted, generally nonstationary, density matrices. For generalized eigenstates in a smoothly varying retained space, differentiating $\Pi_S r_j=0$, where $r_j=(F-\varepsilon_jS)c_j$, adds $c_v^\dagger(\partial_{k_a}\Pi_S)r_o+r_v^\dagger(\partial_{k_a}\Pi_S)c_o$ to the numerator. The implementation uses Eq.~\eqref{eq:s_pert} on the retained orbitals with $\Pi_S$ held fixed in the derivative. The field operator is the atomic-orbital matrix $W_a=SC_vw_aC_o^\dagger S+\mathrm{h.c.}$, where $w_a$ collects the elements of Eq.~\eqref{eq:s_berryconn}, so that $C_v^\dagger W_aC_o=w_a$ and the occupied--occupied and virtual--virtual blocks vanish in this construction basis.

At a nonstationary density matrix, semicanonical orbitals diagonalize $F$ only within the occupied and virtual subspaces, and the interband expression must account for the phase change when a basis atom is assigned to a different lattice image. The implementation refers these phases to the atomic positions by adding $-i\bigl(C_v^\dagger\tau_aSC_v\,F_{vo}-F_{vo}\,C_o^\dagger S\tau_aC_o\bigr)$ to the matrix of numerators in Eq.~\eqref{eq:s_pert}, where $\tau_a$ is the diagonal matrix of the $a$th coordinates of the atoms on which the basis functions are centered. This term vanishes at stationarity. With the full overlap space retained and continuous $k$ derivatives, it makes the atomic-orbital representation of $W_a$ covariant under a change of atomic lattice image. $\partial_{k_a}F$ is evaluated by central differences of the one-electron matrix and the potential matrix of the fixed density at the shifted wavevectors, with the steps listed in Supplementary Table~\ref{tab:s_settings}; for smooth matrix elements the central difference preserves this covariance to second order in the step size.

The two readouts of Methods differ in the orbitals used in this construction. The fast readout uses the semicanonical orbitals of the predicted $P$. The standard readout takes one auxiliary Newton step, Eq.~\eqref{eq:s_newton}, with the inner tolerance of Supplementary Table~\ref{tab:s_settings}, and uses the orbitals of the updated state. If the step does not lower the relative occupied--virtual residual $\max_{\mathbf k}\lVert F_{vo}\rVert_F/\lVert C^\dagger FC\rVert_F$ with $C=(C_o,C_v)$, the field operator is constructed from the eigenstates of the fixed $F[P]$ in the retained space, with the lowest $N_o$ states taken as occupied. Within the standard readout, the auxiliary state enters only through $W_a$: the drive $G_{E_a}=W_aPS-SPW_a$, the operator $H$ and the orbitals that define $Z$ all belong to the predicted $P$. At a predicted state with invertible $H$, the projected equation defines the fixed-state response $Z_a^*(P)=-H(P)^{-1}g_a(P)$ and the polarizability $\alpha^*(P)$ of Eq.~\eqref{eq:s_alpha}, which separates the two parts of the polarizability error (Supplementary Note~\ref{si:refine}).

\subsection{Gradients of the training objectives}
\label{si:theory_grad}

In the ground-state stage the objective is the energy per cell of Eq.~\eqref{eq:s_energy}. Because $\delta E_{\mathrm{KS}}=N_k^{-1}\sum_{\mathbf k}\operatorname{Re}\operatorname{tr}[F\,\delta P]$ holds for any variation, its gradient with respect to the network parameters $\theta$ is
\begin{equation}
\frac{\partial E_{\mathrm{KS}}}{\partial\theta}=\frac1{N_k}\sum_{\mathbf k}\operatorname{Re}\operatorname{tr}\Bigl[F(\mathbf k)\,\frac{\partial P_\theta(\mathbf k)}{\partial\theta}\Bigr],
\label{eq:s_gsgrad}
\end{equation}
with $F$ evaluated once, at the predicted density matrix, on the model grid. The implementation differentiates the surrogate $\sum_{\mathbf k}\operatorname{Re}\operatorname{tr}[G(\mathbf k)^\dagger P_\theta(\mathbf k)]$, with $G=(F+F^\dagger)/(2N_k)$ held fixed, by automatic differentiation through the network and the Bloch sum. The derivative of the projection is supplied explicitly. For a change $\delta M$, the projector $Q=UU^\dagger$ changes by
\begin{equation}
\delta Q=U_vEU^\dagger+\mathrm{h.c.},\qquad E_{vo}=\frac{(U_v^\dagger\,\delta M\,U)_{vo}}{\lambda_o-\lambda_v},
\label{eq:s_projgrad}
\end{equation}
where $U_v$ are the remaining eigenvectors of $M$ and $\lambda$ the eigenvalues. The derivative is defined while the leading subspace is separated by a gap at the occupation cut. The backward pass uses $x/(x^2+\eta^2)$ in place of $1/x$~\cite{liao2019differentiable}, with $\eta=10^{-4}$, damping contributions most strongly near the cut.

In the field stage the ground state is frozen: $P$, $C_o$, $C_v$, the orbital energies, the exchange--correlation kernel and the drives $g_a$ are computed once per structure, and the parameters enter only through the learned amplitudes $Z_\phi^a=\tfrac12\gamma\circ(C_v^\dagger S\widetilde P_1^{E_a}SC_o)$, including the learned function $f_\phi$ in $\gamma$. With $r_a=HZ_\phi^a+g_a$, the field-stage objective of each structure is the weighted residual
\begin{equation}
\mathcal L_E=\frac13\sum_a\frac{\lVert w\circ r_a\rVert^2}{\lVert w\circ g_a\rVert^2}
\end{equation}
with $\lVert X\rVert^2=\langle X,X\rangle$ (the ratio does not depend on how the norms are normalized), which changes by $\delta\mathcal L_E=\tfrac23\sum_a\operatorname{Re}\langle w\circ r_a,w\circ H\delta Z_\phi^a\rangle/\lVert w\circ g_a\rVert^2$. Because $w$ is real and $H$ self-adjoint, the gradient with respect to $\operatorname{Re}\langle\cdot,\cdot\rangle$ is
\begin{equation}
\frac{\partial\mathcal L_E}{\partial Z_\phi^a}=\frac23\,\frac{H\bigl(w\circ w\circ r_a\bigr)}{\lVert w\circ g_a\rVert^2}.
\label{eq:s_lossgrad}
\end{equation}
A training step therefore needs two products with $H$ per structure, $HZ_\phi^a$ for the loss and $H(w\circ w\circ r_a)$ for its gradient, each batched over the three field directions. The parameter gradient follows by automatic differentiation of the surrogate $\sum_a\operatorname{Re}\langle\partial\mathcal L_E/\partial Z_\phi^a,Z_\phi^a\rangle$ with the first factor held fixed. Supplementary Note~\ref{si:verif_ops} compares both parameter gradients with automatic differentiation of a separate implementation that keeps the full computational graph.

The relation to the relative amplitude error is exact in the uncapped independent-particle limit. If $H$ were diagonal with elements $\Delta_{vo}$ and all $\Delta_{vo}$ lay below the cap of 8~eV, then $w\circ r_a=Z_\phi^a-Z_a^*$ and $w\circ g_a=-Z_{\mathrm i}^a$, with $Z_{\mathrm i}^a=-D\circ g_a$ the independent-particle response and $D_{vo}=1/\Delta_{vo}$, so that $\mathcal L_E=\frac13\sum_a\lVert Z_\phi^a-Z_a^*\rVert^2/\lVert Z_{\mathrm i}^a\rVert^2$; screening and the cap make this an approximation.

\subsection{Born effective charges from the field response}
\label{si:theory_born}

The field responses that give the polarizability also give the electronic relaxation contribution to the Born effective charges, without a separate response calculation for each atomic displacement. The Born effective charge of atom $\kappa$ is $Z^*_{\kappa,ab}=Z_\kappa\delta_{ab}+\partial\mu_a/\partial u_{\kappa b}$, where $Z_\kappa$ is the charge of the pseudo-ion, $\mu$ the electronic dipole per cell and $u_{\kappa b}$ the displacement of atom $\kappa$ along $b$ (atomic units). The electronic dipole follows from the Berry phase of the occupied subspace~\cite{king1993polarization}. For each reciprocal-lattice vector $\mathbf b_i$ sampled with $N_i$ points at spacing $\Delta\mathbf k_i=\mathbf b_i/N_i$,
\begin{equation}
\varphi_i=-\frac1{N_{\mathrm s}}\sum_{\text{strings}}\operatorname{Im}\ln\prod_{\mathbf k}\det\bigl[C_o(\mathbf k)^\dagger M_i(\mathbf k)\,C_o(\mathbf k+\Delta\mathbf k_i)\bigr],\qquad
\mu=-2\sum_i\frac{\varphi_i}{2\pi}\,\mathbf a_i ,
\label{eq:s_berry}
\end{equation}
where $M_i(\mathbf k)_{\mu\nu}=\int_{\mathrm{cell}}\chi_{\mu\mathbf k}^*(\mathbf r)\,e^{-i\Delta\mathbf k_i\cdot\mathbf r}\,\chi_{\nu,\mathbf k+\Delta\mathbf k_i}(\mathbf r)\,\mathrm d\mathbf r$ is evaluated on the real-space grid, the product runs over the $N_i$ points of a string parallel to $\mathbf b_i$, $N_{\mathrm s}$ is the number of strings and $\mathbf a_i$ are the lattice vectors; the factor $-2$ accounts for the electron charge and spin, and $\mu$ is defined modulo $2\mathbf a_i$. In a displaced structure the phase of each string is followed continuously from the undisplaced one.

A displacement changes the ground state in two ways: the basis functions move with the atoms, and the occupied subspace relaxes. Let $\Pi=S^{1/2}PS^{1/2}$, twice the occupied projector of the undisplaced ground state in the L\"owdin-orthogonalized basis~\cite{lowdin1950orthogonalization}, and define for the displaced structure $P_\Pi(u)=S(u)^{-1/2}\,\Pi\,S(u)^{-1/2}$. This path holds the occupied projector fixed in the moving orthogonalized basis and is admissible when the occupied space lies within the displaced retained space. All overlap directions are retained throughout the displacements considered here. The displaced ground state is $P(u)=P_\Pi(u)+X(u)$ with $X$ tangent at first order, and
\begin{equation}
\frac{\partial\mu_a}{\partial u}=\frac{\partial\mu_a[P_\Pi(u)]}{\partial u}+\delta\mu_a[X'],\qquad X'=\frac{\mathrm dX}{\mathrm du}\Big|_{u=0}.
\end{equation}
The first term requires no self-consistent calculation. The second follows from the stationarity condition, which holds at every $u$: to first order, $\partial_uR[P_\Pi(u)]+\mathcal A[P]X'=0$, so that $X'=P_1(Z_u)$ with $HZ_u=-h_u$ and $h_u=\tfrac12C_v^\dagger(\partial_uR[P_\Pi(u)])C_o$, by Eq.~\eqref{eq:s_ovproj}. With a field operator consistent with the polarization derivative, the dipole change of a tangent variation is $\delta\mu_a[X']=-N_k^{-1}\sum_{\mathbf k}\operatorname{Re}\operatorname{tr}[W_aX']=-4\operatorname{Re}\langle g_a,Z_u\rangle$, and with $HZ_a=-g_a$ and the self-adjointness of $H$ (the interchange theorem~\cite{gonze1997born}), $\operatorname{Re}\langle g_a,Z_u\rangle=-\operatorname{Re}\langle Z_a,HZ_u\rangle=\operatorname{Re}\langle Z_a,h_u\rangle$. Hence
\begin{equation}
Z^*_{\kappa,ab}=Z_\kappa\delta_{ab}+\frac{\partial\mu_a[P_\Pi(u)]}{\partial u_{\kappa b}}-\frac2{N_k}\sum_{\mathbf k}\operatorname{Re}\operatorname{tr}\Bigl[Z_a(\mathbf k)^\dagger\,C_v(\mathbf k)^\dagger\,\frac{\partial R[P_\Pi(u)](\mathbf k)}{\partial u_{\kappa b}}\,C_o(\mathbf k)\Bigr].
\label{eq:s_born}
\end{equation}
This expression evaluates the relaxation contribution from the field-response amplitudes $Z_a$, without solving the displacement-response equation $HZ_u=-h_u$. Both derivatives are central differences with displacements of $\pm0.01$~\AA{}. At each displaced geometry, $P_\Pi(u)$ is constructed from the overlap matrix $S(u)$ of that geometry, and its one-electron matrix and basis functions are used to evaluate $R=FP_\Pi S-SP_\Pi F$ and the Berry phase that gives $\mu$. For the direct prediction, $P$ is the predicted ground state and $Z_a$ is replaced by the learned amplitudes $Z_\phi^a$, so the Born charges come from the same predicted quantities as the polarizability, evaluated on the full integration grid.

The rigid term uses the discrete Berry phase on the $k$ mesh, whereas the relaxation term uses the $k$ derivative contained in $W_a$; the two discretizations approach the same limit as the mesh is refined (Supplementary Note~\ref{si:field_born}).

\subsection{Physical refinement and its variational properties}
\label{si:theory_refine}

The Newton step sets the first variation of the quadratic energy model to zero. With $\delta P=P_1(Z)$, the projected equation $C_v^\dagger(R[P]+\mathcal A[P]\delta P)C_o=0$ reads
\begin{equation}
HZ=-F_{vo}.
\label{eq:s_newton}
\end{equation}
It is solved as described in Methods, by preconditioned conjugate gradients until the relative residual $\lVert HZ+F_{vo}\rVert/\lVert F_{vo}\rVert$ falls below the inner tolerance, followed by reprojection. Near a nondegenerate minimum with a smooth Hessian, the updated residual is quadratic in the initial residual for an exact Newton solve, or if the relative inner tolerance decreases at least linearly with the residual~\cite{dembo1982inexact}. In the multi-material benchmark of Fig.~\ref{fig:5}b, the predicted state is kept if the update does not lower the occupied--virtual residual.

Response refinement restricts the amplitudes of all three field directions to the space $\mathcal V$ spanned by the learned response, the independent-particle response and their preconditioned residuals (Methods), which contains $Z_\phi^a$. For $H>0$, the refined amplitudes $Z_{\mathrm R,a}$ minimize the Hylleraas functional $J_a$ of Supplementary Note~\ref{si:theory_linear} over $\mathcal V$. With $Z_{\mathrm R,a}=\sum_jV_jC_{ja}$ for spanning vectors $V_j$ of $\mathcal V$, the stationarity conditions form the projected system
\begin{equation}
MC=-B,\qquad M_{ij}=\operatorname{Re}\langle V_i,HV_j\rangle,\qquad B_{ia}=\operatorname{Re}\langle V_i,g_a\rangle .
\label{eq:s_galerkin}
\end{equation}
$M$ is symmetric by Eq.~\eqref{eq:s_selfadjoint} and is symmetrized numerically; the system is solved by least squares because the twelve vectors can be nearly linearly dependent. By Eq.~\eqref{eq:s_alpha}, the refined polarizability is $\alpha_{\mathrm R}=-4B^{\mathsf T}C$, which is symmetric. Constructing $\mathcal V$ and $M$ requires twelve products with $H$: $HZ_\phi^a$ and $HZ_{\mathrm i}^a$ for the residuals, and the products of the two preconditioned residuals.

If $H$ is positive definite, $J_a(Z)-J_a(Z_a^*)=\operatorname{Re}\langle Z-Z_a^*,H(Z-Z_a^*)\rangle$, and the Galerkin condition $\operatorname{Re}\langle V,HZ_{\mathrm R,a}+g_a\rangle=0$ for all $V$ in $\mathcal V$ gives $J_a(Z_{\mathrm R,a})=-\alpha_{\mathrm R,aa}/4$. Therefore
\begin{equation}
\alpha^*_{aa}-\alpha_{\mathrm R,aa}=4\operatorname{Re}\bigl\langle Z_{\mathrm R,a}-Z_a^*,\,H(Z_{\mathrm R,a}-Z_a^*)\bigr\rangle\ \ge 0 .
\label{eq:s_variational}
\end{equation}
Eq.~\eqref{eq:s_variational} bounds the refined diagonal polarizabilities from above by the corresponding fixed-state values, with an error quadratic in the refined-amplitude error. Because $\mathcal V$ is shared by the three directions, the same holds along any direction, so $\alpha^*(P)-\alpha_{\mathrm R}$ is positive semidefinite. The error of the direct prediction, $\alpha_{\mathrm{INES},ab}-\alpha^*_{ab}=-4\operatorname{Re}\langle g_a,Z_\phi^b-Z_b^*\rangle$, is instead linear in the error of the learned amplitudes. Since $Z_\phi^a$ lies in $\mathcal V$ and $Z_{\mathrm R,a}$ minimizes the error in the norm $\lVert X\rVert_H^2=\operatorname{Re}\langle X,HX\rangle$, the refined amplitudes are never further from $Z_a^*$ in this norm than the learned ones. These relations compare responses with the same drives $g_a$, that is, with the same field operator. The bound refers to $\alpha^*(P)$ at the chosen state and field operator; the error relative to DFPT also contains the ground-state part of Eq.~\eqref{eq:decomp}, as for zinc-blende GaN in Supplementary Note~\ref{si:refine_decomp}.

In the error decomposition of Eq.~\eqref{eq:decomp}, $\alpha^*(P_{\mathrm{INES}})$ is obtained by solving the response equation at the predicted ground state with a relative solver tolerance of $10^{-8}$. At fixed $P$ and $W$, the refinement change $\alpha_{\mathrm{INES}}-\alpha_{\mathrm R}$ differs from the response part $\alpha_{\mathrm{INES}}-\alpha^*(P)$ of this decomposition only by the Galerkin error $\alpha^*(P)-\alpha_{\mathrm R}$. This motivates the reference-free estimate $\lVert\alpha_{\mathrm{INES}}-\alpha_{\mathrm R}\rVert_F/\lVert\alpha_{\mathrm R}\rVert_F$ of the response part used in Methods, which is compared with the total error of the direct prediction in Supplementary Fig.~\ref{fig:s_estimate}.

\section{Numerical implementation and verification}
\label{si:verification}
\subsection{Computational implementation}
\label{si:verif_impl}
The equations of Methods are implemented in a GPU electronic-structure code built on PySCF~\cite{sun2020pyscf}, which provides the cell, basis, pseudopotentials and the overlap and kinetic integrals. Pseudopotential integrals are evaluated either with PySCF or by real-space quadrature; across 43 cells, the two agree to within a maximum absolute matrix-element difference of $5.3\times10^{-8}$~Ha. Densities, potentials and Kohn--Sham matrices are evaluated on the real-space grid, and the Hartree potential is obtained by fast Fourier transform. On the full grid, Bloch atomic-orbital values are generated for one block of grid points and one group of $k$ points at a time and discarded after use, so that no array of size $N_k\times N_{\mathrm{grid}}\times N_{\mathrm{AO}}$ is stored. The SCF uses Pulay mixing~\cite{pulay1980diis} of the Kohn--Sham matrix with the commutator $FPS-SPF$ as error vector. The full-grid reference response solver uses preconditioned conjugate gradients in occupied--virtual coordinates with the three field directions batched, so that each iteration requires one density pass and one Kohn--Sham-matrix pass.

This implementation provides the energies, Kohn--Sham matrices, field operators and Hessian products used in training, readout and refinement. It also computes the full-grid references of the multi-material sets, of cubic BN and of the twelve 36-atom hBN cells of Fig.~\ref{fig:2}a, for which only ground states are required. PySCF gives the ground states of the other 40 hBN evaluation cells, of the equilibrium cell and of the 13 structures of the field-operator comparison in Supplementary Note~\ref{si:readouts}, as well as the hBN reference bands of Fig.~\ref{fig:2}c and the zone-center phonons of hBN. The reference Born charges of the infrared spectra are computed with GPU4PySCF~\cite{li2024gpu4pyscf,wu2025gpu4pyscf}, and the independent checks of Supplementary Note~\ref{si:verif_ref} use further programs.

\subsection{Independent verification}
\label{si:verif_ref}
Independent checks used separate SCF, finite-field and finite-wavevector calculations and a second implementation of the Berry-phase dipole.

\paragraph{Ground-state energies.} For seven cells, hBN with 4, 16, 36 and 64 atoms, Si, Li$_2$O and CdS, SCF energies from minimal-basis (MINAO) starting guesses agree with those of GPU4PySCF~\cite{li2024gpu4pyscf,wu2025gpu4pyscf} to within $5\times10^{-11}$~Ha per atom. For the 120 multi-material structures and 52 hBN configurations of Supplementary Note~\ref{si:num_grid} and the 24 interface cells of Supplementary Table~\ref{tab:s_finetune}, the full-grid energy of the reference density matrix, evaluated by our implementation, reproduces the reference energy to within $7\times10^{-8}$~Ha per atom.

\paragraph{Molecular polarizabilities.} For N$_2$, CO, H$_2$O and H$_2$ in cubic boxes, the periodic response at the $\Gamma$ point, corrected for the Lorentz local field of the periodic images~\cite{tobik2004localfield}, $\alpha_{\mathrm{mol}}=(I+4\pi\alpha_{\mathrm{box}}/3V)^{-1}\alpha_{\mathrm{box}}$, is compared with finite-field polarizabilities of the isolated molecules from PySCF in the same basis and functional (using fields of $\pm2\times10^{-4}$ and $\pm4\times10^{-4}$~a.u.\ and Richardson extrapolation). The relative difference decreases monotonically with the box size and is 0.012\%, 0.014\%, 0.067\% and 0.002\% for boxes of 12~\AA{}, against 0.18--0.47\% without the correction.

\paragraph{Crystal dielectric constants.} For Si and LiF, the longitudinal dielectric constant~\cite{wiser1963dielectric} was obtained without the response equation, from pairs of PySCF SCF calculations in $N\times1\times1$ supercells with external potentials $\pm\lambda\cos(\mathbf q\cdot\mathbf r)$ of wavevector $|\mathbf q|=|\mathbf b_1|/N$ ($\lambda=10^{-3}$~Ha; $N=2$, 3, 4, 6 and 12 for Si and $N=2$, 3, 4 and 6 for LiF). The supercell meshes fold exactly onto the primitive $12\times4\times4$ mesh of the response calculation. The amplitude $a(q)$ of the $\cos(\mathbf q\cdot\mathbf r)$ component of the induced electron density per unit perturbation is obtained by central difference. The inverse longitudinal dielectric function is then given by $1/\varepsilon_L(q)=1+4\pi a(q)/q^2$, corresponding to the ratio of the screened electrostatic potential to the external potential at wavevector $\mathbf q$. Polynomial fits of $1/\varepsilon_L(q)$ in $q^2$ (Si: second and third order on the four smallest $q$ and fourth order on all five; LiF: first and second order on the three smallest $q$) extrapolate to 12.94--13.13 for Si and 1.998--2.004 for LiF, against 13.15 and 2.004 from the response equation on the same sampling. The largest relative differences from these extrapolations are about 1.6\% for Si and 0.3\% for LiF.

\paragraph{Berry-phase dipole.} Finite differences ($\pm0.01$~\AA{}) of the Berry-phase polarization~\cite{king1993polarization} computed with our implementation and with GPU4PySCF differ by at most $2.2\times10^{-5}\,e$ for all Born-charge components of equilibrium hBN on a $6\times6\times4$ mesh.

\subsection{Verification of physical operators and training gradients}
\label{si:verif_ops}

\paragraph{Energy gradient and electronic Hessian.}
The two operators on which training and refinement rest, the Kohn--Sham matrix as the derivative of the energy and the electronic Hessian as the derivative of the occupied--virtual residual, were tested by directional finite differences. Along an admissible path $P(t)$, obtained by projecting $P+t\,\delta P$ with $\delta P$ of the form of Eq.~\eqref{eq:m_tangent} for a random $Z$ of unit norm, the central difference of the energy is compared with $\operatorname{Re}\langle F,\delta P\rangle$. For the Hessian check, the central difference of the occupied--virtual block $\tfrac12C_v^\dagger R[P(t)]C_o$ of the atomic-orbital residual $R[P]=F[P]PS-SPF[P]$, evaluated with the orbitals of the unperturbed $P$, is compared with $HZ$ (Eq.~\eqref{eq:s_ovproj}). The checks use four-atom cells of hBN and GaP in double precision, the model and the full grid, and two density matrices: the reference, which is stationary on the full grid, and the direct prediction, which is not. At the predicted density matrix, the relative error of the energy gradient, $|\Delta_t-\operatorname{Re}\langle F,\delta P\rangle|/|\operatorname{Re}\langle F,\delta P\rangle|$ with $\Delta_t$ the central difference, is below $6\times10^{-7}$ at $t=10^{-3}$; at the reference density matrix the derivative is small or vanishes, and the comparison is limited by rounding. The relative error of the Hessian product, $\lVert\Delta_t-HZ\rVert/\lVert HZ\rVert$, is below $4\times10^{-9}$ at $t=10^{-4}$ for the operator used in training, on both grids and at both density matrices, and below $10^{-9}$ for the operator used for $\alpha^*$ and INES-R in the accuracy comparisons, which is evaluated on the model grid. Between $t=10^{-2}$ and $10^{-3}$ this error decreases a hundredfold, as expected for the second-order error of central differences. For the training operator, $|\operatorname{Re}\langle Z_1,HZ_2\rangle-\operatorname{Re}\langle HZ_1,Z_2\rangle|/|\operatorname{Re}\langle Z_1,HZ_2\rangle|$ for two random amplitudes is below $6\times10^{-12}$ on both grids and at both density matrices, as required by Eq.~\eqref{eq:s_selfadjoint}.

\paragraph{Parameter gradients.}
Training uses the analytical gradients derived in Supplementary Note~\ref{si:theory_grad}: the ground-state stage back-propagates $F(\mathbf k)/N_k$ at each wavevector, and the field stage the closed-form gradient of Eq.~\eqref{eq:s_lossgrad}. These parameter gradients were compared with those obtained by automatic differentiation of a separate implementation of the same objectives that keeps the full computational graph; both ground-state gradient calculations use the same regularized projector backward pass. For the ground-state stage, with cubic BN cells of 2 atoms ($8\times8\times8$ mesh) and 16 atoms ($2\times2\times2$ and $4\times4\times4$), the gradients with respect to the encoder and ground-state decoder parameters differ by $3.4\times10^{-8}$ in relative norm in double precision; the $4\times4\times4$ mesh of the 16-atom cell was compared in single precision only. For the field stage, with AlAs, AlGaN$_2$ and cubic BN cells of 2--4 atoms, the gradients with respect to the field-response decoder parameters agree to $1.4\times10^{-7}$--$6.3\times10^{-7}$. With the reference density contraction in single precision for the ground-state check and mixed-precision contractions for the field check, the differences are $1.3\times10^{-6}$--$2.1\times10^{-5}$.

\section{Lattice dynamics and dielectric response of hexagonal and cubic BN}
\label{si:gs}
The low-frequency interlayer shear and breathing modes of hBN are sensitive to dispersion interactions, which are not adequately captured by the PBE functional used here. For the Materials Project cell used in this work (Methods), which was not re-relaxed at the reference settings, DFT gives an imaginary shear-mode frequency of $28.54i$~cm$^{-1}$. We therefore examine the phonon dispersion of cubic BN in the main text. Supplementary Table~\ref{tab:s_gamma} gives the zone-center frequencies of this four-atom cell, obtained with a $6\times6\times1$ $k$ mesh from displacements of each atom by $\pm0.01$~\AA{} along each Cartesian direction, with the acoustic sum rule imposed on the force constants. For the four intralayer optical modes, the direct prediction lies 2.7--17.1~cm$^{-1}$ above DFT, at most 1.3\%. INES-N agrees with DFT to within 0.05~cm$^{-1}$ for all six tabulated frequencies, including the imaginary shear mode.

The learned ground state and electric-field response of cubic BN together provide the force constants, electronic dielectric constant and Born effective charges required to describe its lattice dynamics, including long-range dipole--dipole interactions. For the equilibrium primitive cell, a training configuration evaluated with an $8\times8\times8$ $k$ mesh, INES gives $\varepsilon_\infty=4.501$ and a boron Born effective charge of $1.847\,e$, compared with reference values of 4.623 and $1.940\,e$, respectively. A full-grid response solve at the Newton-updated ground state yields 4.622 and $1.939\,e$. The reference Born charge is obtained from Eq.~\eqref{eq:s_born} using the self-consistent ground state and its solved field response.

\begin{figure}[tb]
\centering
\includegraphics[width=\textwidth]{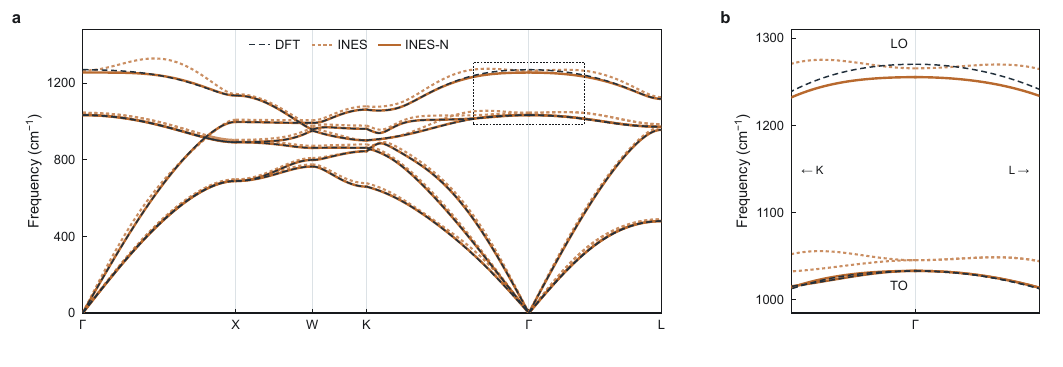}
\caption{\textbf{Phonon dispersions of cubic BN from learned ground states and electric-field responses.} \textbf{a,} Phonon dispersions including non-analytical corrections along the reciprocal-space path of Fig.~\ref{fig:2}f. \textbf{b,} Enlarged view of the optical branches near $\Gamma$, corresponding to the dashed rectangle in \textbf{a}, showing the longitudinal optical (LO) and transverse optical (TO) modes. INES and INES-N use force constants obtained from the directly predicted and Newton-updated ground states, respectively, together with the same electronic dielectric constant and Born effective charges predicted directly by INES. DFT uses the corresponding reference quantities obtained from the self-consistent ground state and its solved field response.}
\label{fig:s_cbn_nac}
\end{figure}

Combining the force constants of Fig.~\ref{fig:2}f with the dielectric response gives the phonon dispersions including non-analytical corrections~\cite{gonze1997born} (Supplementary Fig.~\ref{fig:s_cbn_nac}). To separate the force constants from the dielectric response, INES and INES-N both use the directly predicted $\varepsilon_\infty$ and Born effective charges and differ only in their force constants. Relative to DFT with the reference correction, the root-mean-square deviation of the frequencies decreases from 18.58 to 2.46~cm$^{-1}$ upon the Newton update of the ground state, with the remaining deviations concentrated primarily in the longitudinal optical (LO) branch near $\Gamma$. For cubic BN, the difference $\omega_{\mathrm{LO}}^2-\omega_{\mathrm{TO}}^2$ between the squared LO and transverse optical (TO) frequencies in the long-wavelength limit is proportional to $(Z^*_{\mathrm B})^2/\varepsilon_\infty$, which INES reproduces at 93.1\% of the reference value. The corresponding LO--TO splittings are 220.0, 222.1 and 237.0~cm$^{-1}$ for INES, INES-N and DFT, respectively. Combining the INES-N force constants with the response solved at the Newton-updated ground state further reduces the root-mean-square deviation to 0.053~cm$^{-1}$, comparable to the 0.054~cm$^{-1}$ obtained with the reference correction used in Fig.~\ref{fig:1}b.

\begin{table}[h]
\caption{\textbf{Zone-center phonons of hBN.} Frequencies in cm$^{-1}$ from DFT, from the direct prediction (INES) and from the Newton-updated ground state (INES-N) for the four-atom Materials Project cell (Methods), a training configuration. Modes are assigned by the symmetry of their eigenvectors, degenerate pairs are averaged, and $i$ marks an imaginary frequency. No non-analytical correction is applied, so the infrared-active $A_{2u}$ and $E_{1u}$ frequencies are transverse optical; their LO--TO splittings are given in Supplementary Note~\ref{si:field_born}.}
\label{tab:s_gamma}
\small
\setlength{\tabcolsep}{8pt}
\begin{tabular}{llrrr}
\hline
Mode & Character & DFT & INES & INES-N \\
\hline
$E_{2g}$ & Interlayer shear & 28.54$i$ & 32.04 & 28.56$i$ \\
$B_{1g}$ & Interlayer breathing & 62.92 & 67.07 & 62.96 \\
$A_{2u}$ & Out of plane, infrared active & 760.53 & 763.21 & 760.56 \\
$B_{1g}$ & Out of plane, silent & 788.91 & 792.28 & 788.91 \\
$E_{2g}$ & In plane, Raman active & 1364.24 & 1381.34 & 1364.25 \\
$E_{1u}$ & In plane, infrared active & 1367.36 & 1380.61 & 1367.38 \\
\hline
\end{tabular}
\end{table}

\newpage
\section{Electric-field response and vibrational spectroscopy}
\label{si:field}
\subsection{Electronic screening}
\label{si:field_screening}
The response equation contains the potential induced by the response itself, which describes the self-consistent screening of the applied field (Methods). Its effect is shown by comparing three responses at the same predicted ground state, on the model grid and with the standard readout of the field operator: the independent-particle response $Z_{\mathrm i}^a=-D\circ g_a$, which omits the induced potential, the learned response $Z_\phi^a$, and the fully solved response, whose polarizability is $\alpha^*$ (Methods). For the 40 configurations of Fig.~\ref{fig:3}b, the independent-particle polarizability deviates from $\alpha^*$ by 7.5--9.1\% (relative Frobenius norm); its diagonal components exceed those of $\alpha^*$ by 2.2--2.8\% in the plane and by 25--35\% along the $c$ axis, and its induced density differs from that of the solved response by 67--87\%. The learned response differs from the solved response by 0.10--0.98\% in the polarizability and by 1.2--2.9\% in the induced density, while $\alpha^*$ agrees with DFPT to within 0.19\%. The learned response thus captures the self-consistent electronic screening. In all 40 configurations, the response part of the polarizability error exceeds the ground-state part (Eq.~\eqref{eq:decomp}), with a median ratio of 3.8.

\subsection{Vibrational spectroscopy and Born effective charges}
\label{si:field_born}
\begin{figure}[H]
\centering
\includegraphics[width=\textwidth]{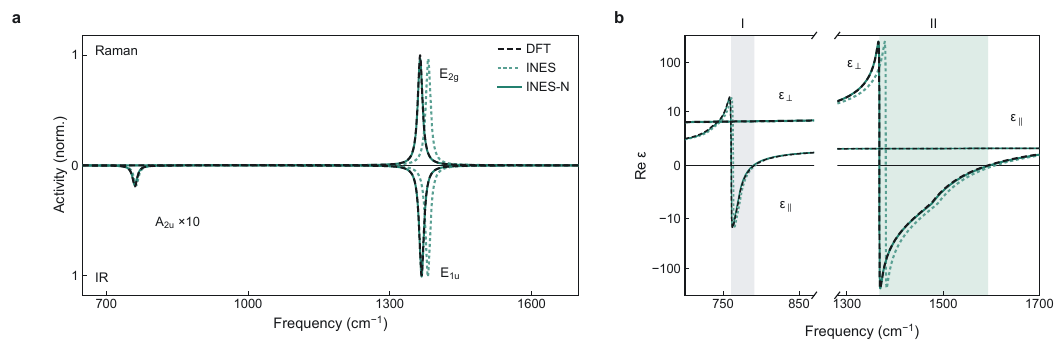}
\caption{\textbf{Vibrational spectra of hBN with directly predicted and Newton-updated phonon frequencies.} \textbf{a,} Raman (top) and infrared (bottom) spectra. \textbf{b,} Real parts of the frequency-dependent dielectric functions perpendicular ($\varepsilon_\perp$) and parallel ($\varepsilon_\parallel$) to the $c$ axis, with the DFT hyperbolic intervals shaded (types I and II). INES and INES-N use the same directly predicted response quantities, differing only in their phonon frequencies; the INES-N curves correspond to the INES results in Fig.~\ref{fig:3}c,d. Raman tensors are evaluated along the DFT normal coordinates, while for both INES curves the infrared mode effective charges are obtained from the directly predicted phonon eigenvectors and Born effective charges. All broadening and normalization conventions follow Fig.~\ref{fig:3}c,d.}
\label{fig:s_hbn_spectra}
\end{figure}

With $\parallel$ and $\perp$ referring to the $c$ axis, hBN is hyperbolic of type I where $\operatorname{Re}\varepsilon_\parallel<0<\operatorname{Re}\varepsilon_\perp$ and of type II where $\operatorname{Re}\varepsilon_\perp<0<\operatorname{Re}\varepsilon_\parallel$. Supplementary Fig.~\ref{fig:s_hbn_spectra} compares the vibrational spectra obtained with directly predicted phonon frequencies (INES) and with frequencies from the Newton-updated ground state (INES-N, as in Fig.~\ref{fig:3}c,d), using the same learned response quantities in both cases. The direct predictions reproduce the Raman and infrared spectral features, with frequency shifts of 3--17~cm$^{-1}$, while the Newton update brings the spectral positions into close agreement with DFT. For the dielectric functions constructed as described in Methods, the hyperbolic intervals are 761--791 and 1367--1593~cm$^{-1}$ for DFT, shaded in Fig.~\ref{fig:3}d, 763--792 and 1381--1608~cm$^{-1}$ for INES, and 761--790 and 1367--1597~cm$^{-1}$ for INES-N. The undamped longitudinal--transverse optical (LO--TO) splittings of the in-plane and out-of-plane modes are 226.0 and 30.8~cm$^{-1}$ for DFT, 227.5 and 29.4~cm$^{-1}$ for INES, and 229.4 and 29.5~cm$^{-1}$ for INES-N. As in cubic BN (Supplementary Note~\ref{si:gs}), the directly predicted dielectric response determines the squared-frequency difference $\omega_{\mathrm{LO}}^2-\omega_{\mathrm{TO}}^2$, which is identical for INES and INES-N and amounts to 101.6\% and 95.7\% of the DFT values for the in-plane and out-of-plane modes, respectively. For the equilibrium cell, the electronic dielectric constants perpendicular and parallel to the $c$ axis are 4.178 and 2.250 for INES, compared with 4.200 and 2.251 from DFPT.

The Born effective charges of hBN are evaluated from the field response by Eq.~\eqref{eq:s_born} (Supplementary Note~\ref{si:theory_born}), with displacements of $\pm0.01$~\AA{} and a $6\times6\times4$ $k$ mesh. For boron, INES gives $Z^*_{\mathrm B,xx}=2.724\,e$ and $Z^*_{\mathrm B,zz}=0.5185\,e$, compared with $2.710\,e$ and $0.5301\,e$ from finite differences of the DFT Berry-phase polarization at the same settings. At finite $k$-point sampling, the Berry-phase and response-based evaluations differ even at the self-consistent ground state: evaluating the same expression with the self-consistent ground state and its solved field response gives $2.755\,e$ and $0.5316\,e$, the latter obtained as $-Z^*_{\mathrm N,zz}$ through the acoustic sum rule $\sum_\kappa Z^*_{\kappa,ab}=0$. The INES charges satisfy this rule to within $6.5\times10^{-5}\,e$ in every component. The self-consistent response-based value of $Z^*_{\mathrm B,xx}$ exceeds the Berry-phase value by 0.045, 0.021 and $0.012\,e$ on $6\times6\times4$, $9\times9\times4$ and $12\times12\times4$ meshes, while the Berry-phase value changes by $0.006\,e$; extrapolation of the two finest in-plane meshes in $(\Delta k)^2$ brings the two to within about 0.02\%.

\subsection{Polarizability fluctuations}
\label{si:field_traj}
At the eight DFPT frames of the 64-atom trajectory of Fig.~\ref{fig:3}e, a cell twice as large as the largest training cell, the relative error of the full polarizability tensor of INES is 0.26\% on average and at most 0.34\%. After subtracting from each method its own mean over these frames, the root-mean-square error (RMSE) is 0.0078~bohr$^3$ per atom for the in-plane anisotropy $(\alpha_{xx}-\alpha_{yy})/2$ and 0.0034~bohr$^3$ per atom for the out-of-plane component $\alpha_{zz}$. For the latter, the decrease from an uncentered RMSE of 0.0166~bohr$^3$ per atom indicates that the error arises predominantly from a mean offset rather than from the fluctuations themselves. The Pearson correlation coefficients between INES and DFPT over these frames are 0.997 for the in-plane anisotropy and 0.986 for $\alpha_{zz}$.

\subsection{Field-operator construction and readout accuracy}
\label{si:readouts}
The sensitivity of the field operator to the state at which it is constructed was assessed on the model grid for 13 validation structures of a separately trained multi-material model, against the field operator $W^*$ constructed at the converged reference ground state. The relative Frobenius deviations from $W^*$, given as median (maximum), are 8.0\% (101\%) at the predicted state, 1.4\% (6.7\%) with the eigenstates of $F[P]$ and 0.15\% (4.5\%) at the auxiliary Newton state of the standard readout. With the response equation solved to a relative tolerance of $10^{-7}$ at the same predicted ground state, the median (maximum) polarizability error falls from 3.8\% (639\%) with the predicted-state operator to 0.83\% (1.6\%) with the auxiliary-state operator; the reference operator $W^*$ used at this predicted ground state gives 0.92\% (1.9\%).

Supplementary Table~\ref{tab:s_readouts} compares the fast and standard readouts for the hBN and multi-material models of this work. With the predicted ground state and learned response held fixed, the two readouts give similar polarizability errors over the 40 hBN configurations and the 41 multi-material test structures. The choice of field operator becomes more consequential upon response refinement: solving in the six-vector refinement subspace with the fast and standard operators gives median polarizability errors of 1.11\% and 0.074\%, respectively, for the 40 hBN configurations. For the hBN models, the change from direct prediction to standard-readout refinement thus includes both the change of the field operator and the correction of the response.

\begin{table}[h]
\caption{\textbf{Fast and standard readouts of the field operator.} Errors against DFPT for polarizabilities and Raman tensors evaluated using the fast and standard field-operator readouts. Both readouts use the same predicted ground state and, for direct predictions, the same learned response; errors of tensors are relative Frobenius errors. The interface cells are the 24 cells of Supplementary Table~\ref{tab:s_finetune}, before and after fine-tuning. Ranges for the high-frequency $E_{2g}$ mode cover its two partners and maximum atomic displacements of 0.01 and 0.02~\AA{}; the shear-mode Raman tensor uses a maximum atomic displacement of 0.05~\AA{}. Refinement solves the response equation in the subspace of the learned response and its preconditioned residuals (six vectors, INES-R without the independent-particle vectors of Methods). Both readouts are available for 41 of the 42 multi-material test structures; the paired comparison excludes ZnS mp-555763.}
\label{tab:s_readouts}
\small
\setlength{\tabcolsep}{8pt}
\begin{tabular}{lrr}
\hline
 & Fast & Standard \\
\hline
\multicolumn{3}{l}{\textit{hBN models, direct prediction}}\\
$\alpha$, 40 configurations, median (maximum) error (\%) & 0.27 (0.69) & 0.28 (0.95) \\
$\alpha$, interface cells, median (maximum) error (\%) & 2.54 (3.88) & 4.62 (6.25) \\
\quad after fine-tuning & 0.68 (1.14) & 0.53 (0.92) \\
Raman tensor, high-frequency $E_{2g}$, error (\%) & 1.59--1.61 & 0.65--0.73 \\
Raman tensor, shear mode, error (\%) & 29.2 & 10.9 \\
\multicolumn{3}{l}{\textit{hBN model, six-vector refinement}}\\
$\alpha$, 40 configurations, median (maximum) error (\%) & 1.11 (2.54) & 0.074 (0.18) \\
Auxiliary solve, 40 configurations (conjugate-gradient iterations) & none & 8--13 \\
\multicolumn{3}{l}{\textit{Multi-material model, direct prediction}}\\
$\alpha$, 41 test structures, median (maximum) error (\%) & 11.8 (49.1) & 11.0 (51.0) \\
\hline
\end{tabular}
\end{table}

\section{Data scaling and transferability}
\label{si:transfer}
\subsection{Dependence on training-set size}
\label{si:scaling}
To examine how electronic-state learning benefits from additional structural data, we trained hBN models on nested subsets of 66, 131 and 262 configurations and on the full set of 524 configurations, using the same architecture, number of epochs and learning-rate schedule. Increasing the training-set size systematically reduces the errors in energy, density, polarizability and induced density (Supplementary Table~\ref{tab:s_scaling}). These improvements are achieved without generating additional reference electronic states or response labels, suggesting a route toward improving electronic-state predictions through larger structural datasets.

\begin{table}[H]
\centering
\caption{\textbf{Errors of hBN models trained on subsets of the training set.} Mean errors over the 11 deformed cells of Fig.~\ref{fig:2}a: energy error $|\Delta E|$ in mHa per atom, evaluated on the full grid (Supplementary Note~\ref{si:numerics}), and errors of the density ($\rho$), the polarizability ($\alpha$, fast readout) and the induced density ($\partial\rho/\partial E$) in percent.}
\label{tab:s_scaling}
\small
\setlength{\tabcolsep}{8pt}
\begin{tabular}{rrrrr}
\hline
Training structures & $|\Delta E|$ & $\rho$ & $\alpha$ & $\partial\rho/\partial E$ \\
\hline
66 & 0.70 & 0.27 & 1.19 & 5.2 \\
131 & 0.51 & 0.18 & 0.53 & 3.3 \\
262 & 0.39 & 0.13 & 0.44 & 2.4 \\
524 & 0.28 & 0.10 & 0.39 & 2.0 \\
\hline
\end{tabular}
\end{table}

\subsection{Transferability across materials}
\label{si:fig4}

The multi-material and supervised models, the training and test sets and the error measures are described in Methods. Published phonon and dielectric datasets~\cite{petretto2018dielectric,petousis2017screen} were used for compound screening, and the 40 training materials are listed in Supplementary Table~\ref{tab:s_compounds}. The 78 validation structures are further configurations of these materials, none of which is used in training; for six of them, the $k$ mesh is that of the corresponding equilibrium cell. The per-structure evaluation results for the test and validation sets are included in the data supporting this study (see Data Availability). All results in this Note are direct predictions, without refinement.

The main text uses the structures whose reference fundamental gap $E_g$, the lowest unoccupied minus the highest occupied Kohn--Sham energy over the sampled $k$ mesh, exceeds 1~eV: 30 of the 42 test structures (13 new polymorphs, 13 configurations of seven unseen ternary compounds and all four unseen end members) and 45 of the 78 validation structures. The other 12 test structures have gaps between 0.45 and 0.85~eV. Supplementary Table~\ref{tab:s_medians} gives the median errors of both models for each group, including these 12 structures. For these 12 structures, both models exhibit larger errors in polarizability, dielectric constant and induced density than for the main-text set, whereas their ground-state energy and density errors remain comparable or smaller.

\begin{table}[h]
\caption{\textbf{Median errors of the direct predictions by group.} INES and the supervised model (Sup.). The validation structures and the test structures with $E_g>1$~eV are the 45 of 78 and 30 of 42 structures used in the main text (Fig.~\ref{fig:4}); the new polymorphs, unseen ternaries and unseen end members are subsets of these 30 test structures. $|\Delta E|$ is the energy error in mHa per atom, evaluated on the full grid; $\rho$, $\alpha$, $\varepsilon_\infty$ and $\partial\rho/\partial E$ are the relative errors in percent of the density, the polarizability tensor (Frobenius norm), $\operatorname{tr}(\varepsilon_\infty)/3$ and the field-induced density (largest over the three field directions), as defined in Methods. Medians over $n$ structures are given to three significant figures.}
\label{tab:s_medians}
\small
\setlength{\tabcolsep}{4pt}
\begin{tabular}{lrrrrrrrrrr}
\hline
 & \multicolumn{2}{c}{$|\Delta E|$} & \multicolumn{2}{c}{$\rho$} & \multicolumn{2}{c}{$\alpha$} & \multicolumn{2}{c}{$\varepsilon_\infty$} & \multicolumn{2}{c}{$\partial\rho/\partial E$} \\
Group ($n$) & INES & Sup. & INES & Sup. & INES & Sup. & INES & Sup. & INES & Sup. \\
\hline
Validation, $E_g>1$~eV (45) & 0.738 & 1.20 & 0.243 & 0.322 & 1.87 & 1.72 & 1.33 & 1.36 & 8.39 & 15.8 \\
Test, $E_g>1$~eV (30) & 1.47 & 2.02 & 0.390 & 0.537 & 10.1 & 8.84 & 6.09 & 3.87 & 22.6 & 28.6 \\
\quad New polymorphs (13) & 0.938 & 1.27 & 0.211 & 0.413 & 4.76 & 5.45 & 1.40 & 0.863 & 18.1 & 24.3 \\
\quad Unseen ternaries (13) & 1.60 & 2.10 & 0.370 & 0.488 & 12.3 & 15.1 & 10.9 & 11.0 & 33.0 & 37.8 \\
\quad Unseen end members (4) & 5.88 & 4.95 & 1.37 & 1.06 & 21.5 & 19.0 & 17.5 & 14.9 & 26.1 & 40.3 \\
Test, $E_g\le1$~eV (12) & 1.48 & 1.82 & 0.285 & 0.441 & 17.1 & 17.6 & 13.2 & 11.8 & 40.0 & 38.8 \\
All test (42) & 1.48 & 1.96 & 0.364 & 0.480 & 10.6 & 12.0 & 8.05 & 7.02 & 26.1 & 31.3 \\
\hline
\end{tabular}
\end{table}

\subsection{Ground-state accuracy and field-response errors}
\label{si:fig4_gsalpha}

The median absolute error in the fundamental band gap, evaluated on the reference $k$ meshes, is 35~meV for the 30 test structures considered in the main text and 37~meV over all 42 test structures. The polarizability error is only partly reflected in the ground-state errors: across the 30 structures, the Spearman rank correlation with the polarizability error is 0.60 for the energy error, 0.23 for the density error and 0.17 for the band-gap error (Supplementary Fig.~\ref{fig:s_gs_alpha}). The band structures of all 42 test structures are shown in Supplementary Fig.~\ref{fig:s_bands}.

\begin{figure}[tbp]
\centering
\includegraphics[width=\textwidth]{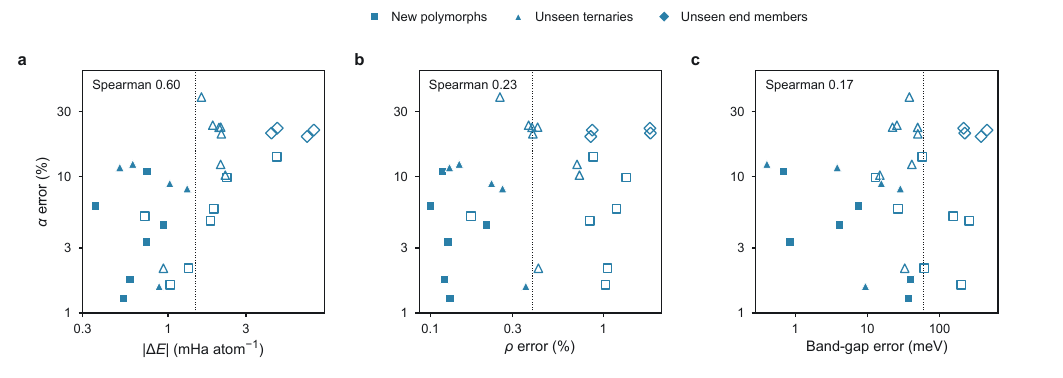}
\caption{\textbf{Ground-state errors and the polarizability error for the 30 test structures of the main text.} Polarizability error of the direct INES prediction against its errors in energy per atom (\textbf{a}), density (\textbf{b}) and band gap on the reference $k$ mesh (\textbf{c}), with Spearman rank correlations. Dotted lines mark the thresholds of the selection rule for Fig.~4d (Supplementary Note~\ref{si:fig4_gsalpha}); filled symbols are the eleven structures that exceed none of the three, whose polarizability errors range from 1.28\% to 12.4\%. Symbols denote test groups as in Fig.~4.}
\label{fig:s_gs_alpha}
\end{figure}

\paragraph{Examples of Fig.~4d.}
The eight examples are selected by a fixed rule. A structure has low ground-state errors if its energy and density errors do not exceed the medians of the 30 test structures (1.47~mHa per atom and 0.390\%) and its band-gap error does not exceed their 75th percentile (60.2~meV); the polarizability errors of the 11 such structures range from 1.28\% to 12.4\%. With one structure per compound, the three with the largest and the three with the smallest polarizability errors are examples 1--3 and 4--6. Of the five structures that exceed all three thresholds, namely AlN and GaN in the zinc-blende and wurtzite structures and 4H-SiC, those with the largest and the smallest polarizability error are examples 7 and 8.

\begin{table}[H]
\caption{\textbf{Training materials of the multi-material model.} Materials Project identifier and number of atoms in the equilibrium cell. Each material enters training with its equilibrium cell and nine cells with Gaussian atomic displacements of standard deviation 0.01--0.08~\AA{} and random homogeneous strains with components of up to 3\%; for the 20 materials with two or four atoms per cell, two of the nine are eight-atom supercells. The validation structures are further configurations of the same materials.}
\label{tab:s_compounds}
\small
\setlength{\tabcolsep}{5pt}
\begin{tabular}{llr@{\hspace{14pt}}llr@{\hspace{14pt}}llr}
\hline
Material & Identifier & Atoms & Material & Identifier & Atoms & Material & Identifier & Atoms \\
\hline
C & mp-66 & 2 & ZnSe & mp-1190 & 2 & ZnGa$_2$S$_4$ & mp-5350 & 7 \\
Si & mp-149 & 2 & ZnTe & mp-2176 & 2 & ZnIn$_2$Se$_4$ & mp-22607 & 7 \\
SiC & mp-8062 & 2 & CdS & mp-2469 & 2 & Ga$_2$Te$_5$ & mp-2371 & 7 \\
GeC & mp-1002164 & 2 & CdSe & mp-2691 & 2 & CdGeP$_2$ & mp-3668 & 8 \\
BN & mp-1639 & 2 & CdTe & mp-406 & 2 & CdSiP$_2$ & mp-4666 & 8 \\
BP & mp-1479 & 2 & LiZnN & mp-7575 & 3 & ZnGeP$_2$ & mp-4524 & 8 \\
BAs & mp-10044 & 2 & LiZnP & mp-10182 & 3 & ZnSiP$_2$ & mp-4763 & 8 \\
BSb & mp-997618 & 2 & LiZnAs & mp-9124 & 3 & ZnSiAs$_2$ & mp-3595 & 8 \\
AlP & mp-1550 & 2 & AlGaN$_2$ & mp-1008556 & 4 & InS & mp-19795 & 8 \\
AlAs & mp-2172 & 2 & Al$_2$CdS$_4$ & mp-5928 & 7 & LiAlTe$_2$ & mp-4586 & 8 \\
AlSb & mp-2624 & 2 & Al$_2$ZnSe$_4$ & mp-7907 & 7 & LiGaTe$_2$ & mp-5048 & 8 \\
GaP & mp-2490 & 2 & CdGa$_2$Se$_4$ & mp-3772 & 7 & LiInSe$_2$ & mp-20187 & 8 \\
ZnO & mp-1986 & 2 & CdIn$_2$Se$_4$ & mp-22304 & 7 & LiInTe$_2$ & mp-20782 & 8 \\
ZnS & mp-10695 & 2 &  &  &  &  &  &  \\
\hline
\end{tabular}
\end{table}

For each method, the Kohn--Sham matrix is built from its own density matrix and diagonalized without further self-consistency at 80 $k$ points along the high-symmetry path that ASE~\cite{larsen2017atomic} generates for the test cell following the Setyawan--Curtarolo convention~\cite{setyawan2010high}, and each band structure is aligned to its own valence-band maximum. The band gaps along the high-symmetry paths are included in the per-structure evaluation data. The structure drawings of Fig.~4 are idealized conventional cells, whereas the calculations use the test cells, 33 of which include atomic displacements and strain.

\begin{figure}[H]
\centering
\includegraphics[width=\textwidth,height=0.86\textheight,keepaspectratio]{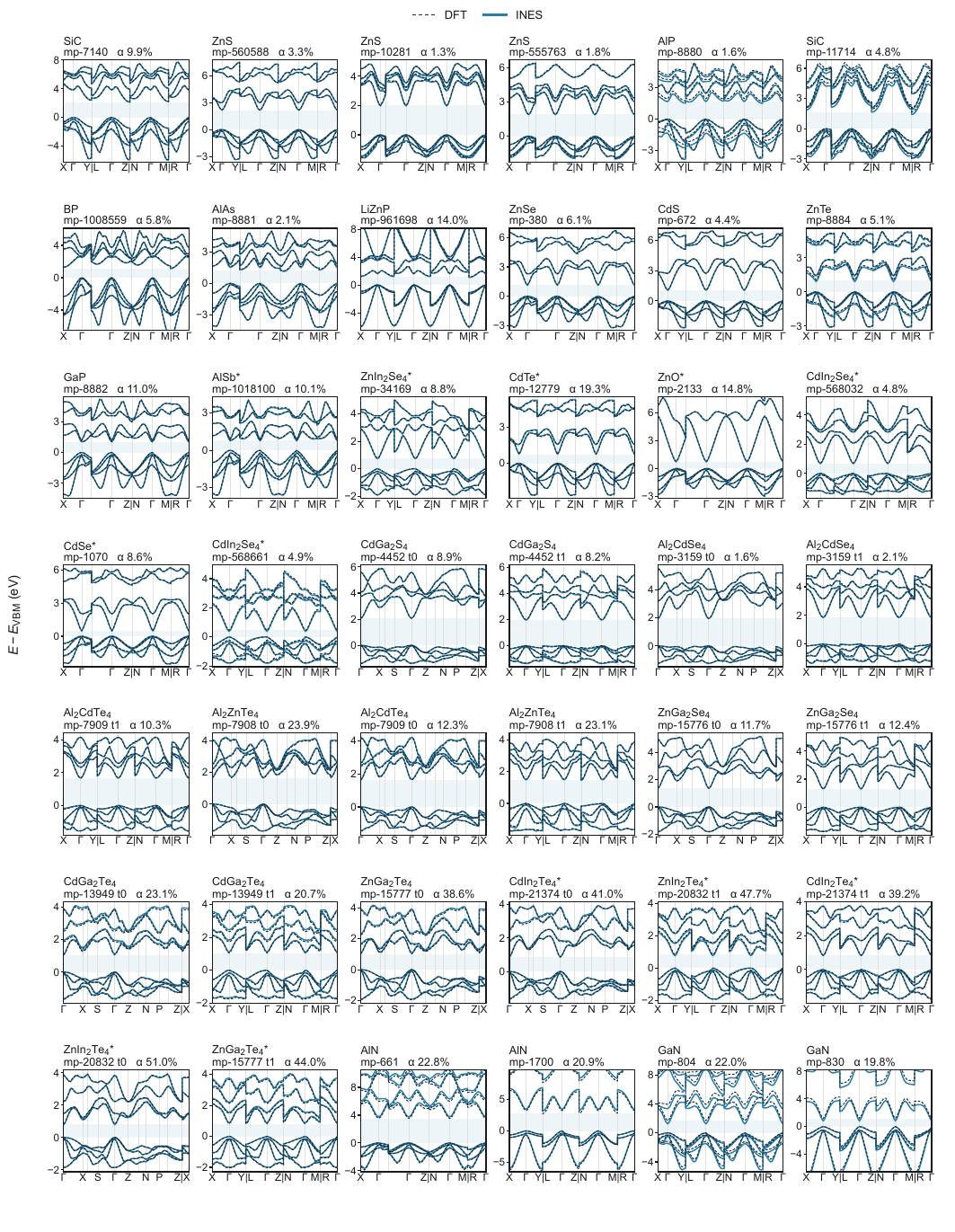}
\caption{\textbf{Band structures of all 42 test structures.} DFT (dashed) and direct INES (solid), each aligned to its own valence-band maximum, along the high-symmetry path of each test cell; up to four valence and four conduction bands are shown within the indicated energy window. The structures are grouped into new polymorphs, unseen ternaries and unseen end members, and ordered by decreasing reference fundamental band gap within each group. Shading marks the DFT gap. Labels give the formula, the Materials Project identifier, with t0 and t1 marking the equilibrium and perturbed configurations of each unseen ternary, and the direct polarizability error; structures marked $^{*}$ have reference gaps of at most 1~eV. High-symmetry labels that would overlap are omitted.}
\label{fig:s_bands}
\end{figure}

\subsection{Cost of model construction}
\label{si:cost}

\begin{figure}[H]
\centering
\includegraphics[width=\textwidth]{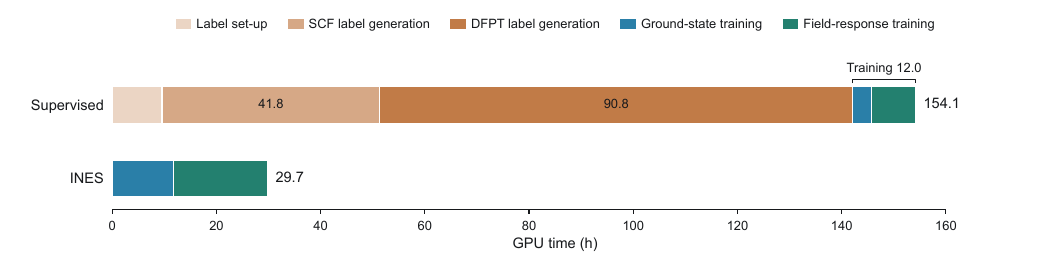}
\caption{\textbf{Computational cost of label-free and supervised electronic-state learning.} Summed elapsed wall-clock times of jobs that each used one GPU for constructing the multi-material INES model and its supervised counterpart. Label generation comprises problem set-up, ground-state SCF and electric-field DFPT calculations. Ground-state and field-response training times include problem preparation and optimization. Both routes use the same training schedules and timing conventions, excluding process start-up, model and optimizer initialization, and final checkpoint averaging. Validation and test reference calculations are excluded from both totals.}
\label{fig:s_buildcost}
\end{figure}

The computational cost of constructing an electronic-state model includes both training and the generation of reference solutions used for supervision. For the multi-material models trained on the same structural dataset, generating the reference labels took 142.12 GPU hours, followed by 12.00 GPU hours of supervised training (Supplementary Fig.~\ref{fig:s_buildcost}). INES instead incorporates the governing electronic-structure equations directly into training, which took 29.74 GPU hours without reference labels. Although training itself is more computationally demanding, the total recorded cost of constructing INES is approximately one-fifth that of its supervised counterpart.

\section{Physical refinement and interfacial electronic phenomena (Fig.~5)}
\label{si:refine}
\subsection{Error decomposition and refinement}
\label{si:refine_decomp}
Fig.~5a shows the response and ground-state parts of Eq.~\eqref{eq:decomp}, with $\alpha^*(P_{\mathrm{INES}})$ computed as in Supplementary Note~\ref{si:theory_refine}. For the 30 test structures of the main text, the response part ranges from 1.5\% to 36.6\% and the ground-state part from 0.12\% to 25.8\%. The refinements are defined in Methods, and Supplementary Table~\ref{tab:s_settings} gives the grid and inner tolerance of the Newton update for each experiment. Supplementary Table~\ref{tab:s_refine} lists the median ground-state parts and polarizability errors by group, including the 12 test structures with reference gaps of at most 1~eV and all 42 test structures. After INES-NR, the largest error is 0.339\% for the 30 test structures of the main text and 0.895\% for all 42, so that every test structure lies below 1\%. The values for each structure are included in the per-structure evaluation data (see Data Availability).

\begin{table}[h]
\caption{\textbf{Polarizability errors and physical refinement across material groups.} Medians in percent of the ground-state part of Fig.~5a and of the relative Frobenius errors against DFPT of the direct prediction, INES-R and INES-NR, for $n$ structures. The three indented rows divide the 30 test structures of the main text by group; $E_g$ is the reference fundamental gap on the sampled $k$ mesh. The Newton update is not evaluated for the validation structures.}
\label{tab:s_refine}
\small
\setlength{\tabcolsep}{8pt}
\begin{tabular}{lrrrrr}
\hline
Structures & $n$ & Ground-state part & INES & INES-R & INES-NR \\
\hline
Validation, $E_g>1$~eV & 45 & 0.360 & 1.87 & 0.363 & -- \\
Test, $E_g>1$~eV & 30 & 0.607 & 10.1 & 0.578 & 0.132 \\
\quad New polymorphs & 13 & 0.496 & 4.76 & 0.475 & 0.0634 \\
\quad Unseen ternaries & 13 & 0.629 & 12.3 & 0.592 & 0.241 \\
\quad Unseen end members & 4 & 6.80 & 21.5 & 6.79 & 0.155 \\
Test, $E_g\le1$~eV & 12 & 3.59 & 17.1 & 3.36 & 0.285 \\
All test & 42 & 0.943 & 10.6 & 1.04 & 0.192 \\
\hline
\end{tabular}
\end{table}

Because INES-R brings the polarizability close to $\alpha^*(P_{\mathrm{INES}})$, its error approaches the ground-state part. Where the two parts partially cancel in the direct prediction, so that the ground-state part exceeds the total error, INES-R can increase the total error, as for zinc-blende GaN (mp-830; 19.8\% to 25.7\%, with a ground-state part of 25.8\%) and CdIn$_2$Se$_4$ (mp-568661; 4.95\% to 23.5\%, with a ground-state part of 23.7\%). INES-NR, which first updates the ground state, reduces both errors below 1\%.

\subsection{Reference-free error assessment}
\label{si:refine_estimate}
The learned and independent-particle responses provide complementary starting vectors for response refinement (Methods). For the 45 validation structures, the subspace constructed from the learned response yields a smaller median deviation of the polarizability from $\alpha^*(P_{\mathrm{INES}})$ than that constructed from the independent-particle response (0.063\% versus 0.136\%). For the 30 test structures of the main text, the ordering reverses (0.48\% versus 0.091\%). Combining both responses gives the smallest median deviation for both sets (0.023\% and 0.062\%, respectively) and keeps the deviation below 0.3\% across all 75 structures.

\begin{figure}[H]
\centering
\includegraphics{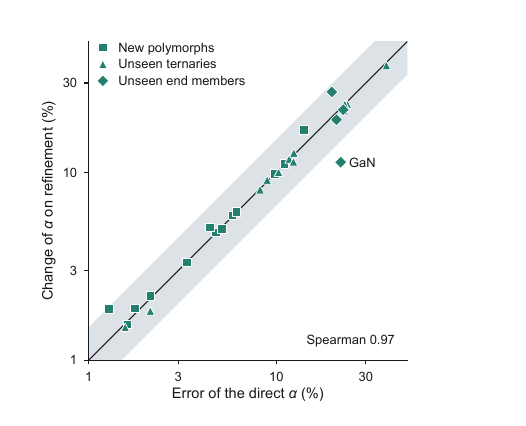}
\caption{\textbf{Reference-free response-error estimate and total direct prediction error.} Change of the polarizability on response refinement, $\lVert\alpha_{\mathrm{INES}}-\alpha_{\mathrm R}\rVert_F/\lVert\alpha_{\mathrm R}\rVert_F$, against the error of the direct prediction, $\lVert\alpha_{\mathrm{INES}}-\alpha_{\mathrm{DFPT}}\rVert_F/\lVert\alpha_{\mathrm{DFPT}}\rVert_F$, for the 30 test structures of the main text. The line marks equality. The shaded band spans estimate-to-total-error ratios from 2/3 to 1.5. The point below the band is wurtzite GaN. Symbols denote test groups as in Fig.~4.}
\label{fig:s_estimate}
\end{figure}

The close agreement between $\alpha_{\mathrm R}$ and $\alpha^*(P_{\mathrm{INES}})$ allows the change in polarizability upon response refinement, $\lVert\alpha_{\mathrm{INES}}-\alpha_{\mathrm R}\rVert_F/\lVert\alpha_{\mathrm R}\rVert_F$, to serve as a reference-free estimate of the response part of the error (Supplementary Note~\ref{si:theory_refine}). With the response part dominating in the 30 test structures of the main text, this estimate also tracks the total prediction error, with a Spearman rank correlation of 0.97 (Supplementary Fig.~\ref{fig:s_estimate}). The corresponding correlations are 0.95 for all 42 test structures and 0.81 for the 45 validation structures.

\subsection{Computational cost and controllable accuracy}
\label{si:refine_cost}
Supplementary Table~\ref{tab:s_timing} lists the inference times of the six structures of Fig.~5c, with the device synchronized between stages. The time of the direct prediction comprises the preparation of the structure on the model grid, the prediction of $P$, the construction of the response operators and the prediction of $P_1^E$ with the evaluation of the polarizability. INES-R adds the subspace solve. INES-NR takes the auxiliary Newton state of the readout as the updated ground state and adds, at this state, the response operators, the prediction of the response and the subspace solve; the operators account for 80--88\% of this addition. The separate model-grid Newton step of Fig.~5b solves the same equation to a looser tolerance; across the 29 test structures checked with both implementations, the resulting polarizability tensors agree to within $3\times10^{-8}$ in relative Frobenius norm. The reference comprises the preparation on the full grid, the MINAO guess, SCF and DFPT; its DFPT iterations use selected single-precision contractions and a double-precision right-hand side, which reproduces double-precision polarizabilities to within $10^{-6}$ for the cells of Supplementary Fig.~\ref{fig:s_scaling}. In the direct prediction, the two evaluations of the network account for 4--25\% of the time, and most of the remainder arises from the preparation of the structure and the construction of the operators.

\begin{table}[H]
\caption{\textbf{Inference times of the six structures of Fig.~5c.} Summed stage times on one GPU of the INES routes and of the reference (SCF + DFPT), and their shares of the reference time. Each structure is run three times in succession in one process and the second run is reported; the reference is timed once, after the third run. Loading of the model is excluded from all routes.}
\label{tab:s_timing}
\small
\setlength{\tabcolsep}{7pt}
\begin{tabular}{llrrrrrrr}
\hline
Structure & & \multicolumn{4}{c}{Time (s)} & \multicolumn{3}{c}{Share (\%)} \\
 & & INES & INES-R & INES-NR & SCF + DFPT & INES & INES-R & INES-NR \\
\hline
mp-8880 & AlP & 8.9 & 9.7 & 14.3 & 93.2 & 9.5 & 10.5 & 15.4 \\
mp-7140 & SiC & 34.9 & 39.7 & 60.0 & 407.1 & 8.6 & 9.8 & 14.7 \\
mp-1700 & AlN & 48.9 & 52.8 & 75.7 & 566.8 & 8.6 & 9.3 & 13.4 \\
mp-961698 & LiZnP & 117.6 & 129.4 & 188.5 & 1256.5 & 9.4 & 10.3 & 15.0 \\
mp-15776 (t1) & ZnGa$_2$Se$_4$ & 156.0 & 171.7 & 275.7 & 1787.3 & 8.7 & 9.6 & 15.4 \\
mp-10281 & ZnS & 156.4 & 174.4 & 302.5 & 2054.6 & 7.6 & 8.5 & 14.7 \\
\hline
\end{tabular}
\end{table}

\paragraph{System size.}
For bulk hBN supercells containing 4--36 atoms ($1\times1$, $2\times1$, $2\times2$, $3\times2$ and $3\times3$ in plane) at fixed $k$-point density ($k$ meshes from $6\times6\times1$ to $2\times2\times1$ by the rule of Methods), INES, INES-R and INES-NR require 3.9--6.6\%, 12.1--15.1\% and 22.6--28.3\% of the cost of SCF plus DFPT, with polarizability errors of 0.52--0.54\%, 0.18--0.19\% and 0.14--0.16\%, respectively (Supplementary Fig.~\ref{fig:s_scaling}). Each supercell is run twice in succession and the second run is reported; the reference, and INES-NR for the cells with 8--36 atoms, are timed only in the second. Because the direct prediction of the hBN model uses the fast readout of the field operator, INES-R adds to it the construction of the field operator with the standard readout, which takes nine to eleven conjugate-gradient iterations, as well as the subspace solve. INES-NR starts from the fast-readout prediction, takes a separate Newton step on the full grid and adds, at the updated ground state, the response operators with the fast readout, the prediction of the response and the subspace solve.

\begin{figure}[H]
\centering
\includegraphics[width=\textwidth]{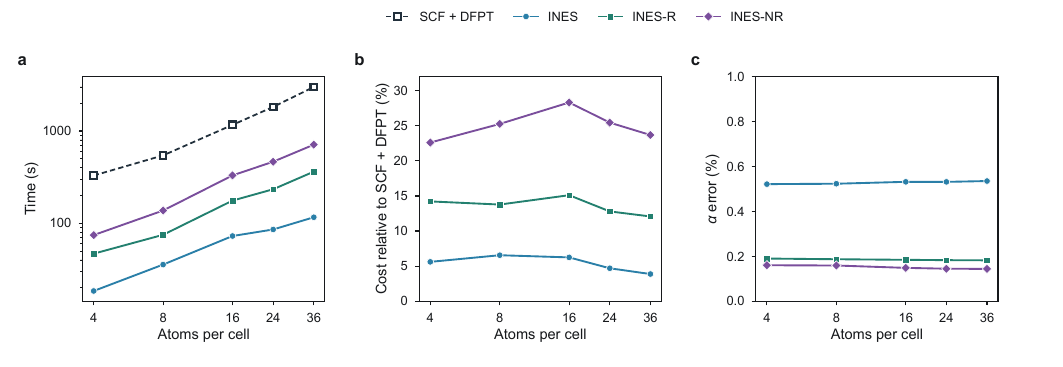}
\caption{\textbf{Cost and accuracy against system size for bulk hBN supercells.} \textbf{a,} Wall time on one GPU for SCF plus DFPT and for the three INES routes. \textbf{b,} Cost of each route relative to SCF plus DFPT. \textbf{c,} Polarizability error relative to DFPT. Inner tolerance $3\times10^{-3}$ for the Newton step of INES-NR; INES-R, timed in a separate run, includes the construction of the field operator with the standard readout (inner tolerance $10^{-7}$); $k$-point density fixed.}
\label{fig:s_scaling}
\end{figure}

\begin{figure}[H]
\centering
\includegraphics[width=\textwidth]{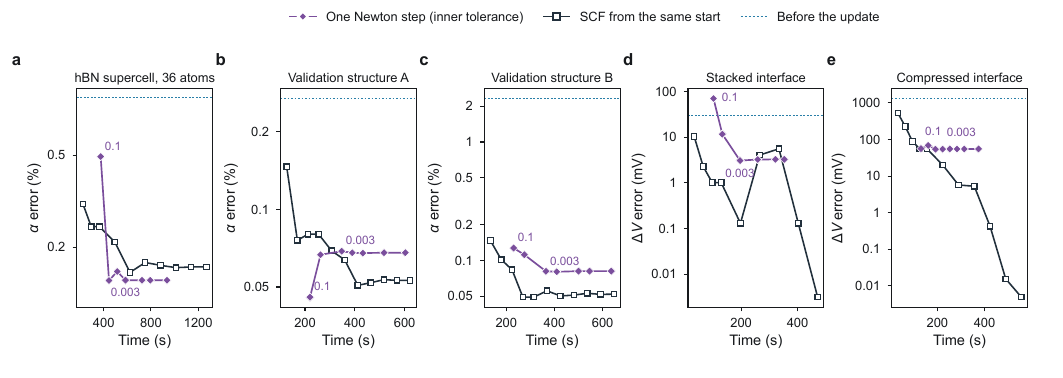}
\caption{\textbf{Newton tolerance and SCF from the same predicted ground state.} Error of the target quantity against the time spent after the prediction, for five calibration structures outside the test set: one Newton step at inner tolerances from $10^{-1}$ to $10^{-6}$ (labels mark 0.1 and 0.003) and SCF started from the same prediction, with each iterate shown. Dotted lines give the error before the update. For the polarizability (\textbf{a--c}), response refinement at the resulting ground state is included on both routes; validation structures A and B are mp-4763 and mp-3595 of the multi-material validation set. For the interface step (\textbf{d,e}), the compressed interface is AB-stacked at 2.80~\AA.}
\label{fig:s_tolsweep}
\end{figure}

\paragraph{Newton tolerance and SCF from the predicted ground state.}
Supplementary Fig.~\ref{fig:s_tolsweep} examines the inner tolerance of one Newton step on five calibration structures outside the test set. For the three polarizability calculations, the error after one Newton update reaches a plateau at an inner tolerance of $3\times10^{-3}$, requiring four or five conjugate-gradient iterations instead of the nine to eleven at $10^{-6}$ and roughly halving the time of the Newton step. In contrast, the interfacial potential step remains sensitive to the accuracy of the update (Supplementary Fig.~\ref{fig:s_tolsweep}d,e). We therefore use $3\times10^{-3}$ for the full-grid Newton steps in the hBN size scan and on both $k$ meshes of Supplementary Table~\ref{tab:s_dense}, and retain $10^{-6}$ for the interface results. From predictions of the hBN model, one Newton step lowers the relative occupied--virtual residual from $2.6\times10^{-3}$ to $5.9\times10^{-6}$ for a four-atom cell on the model grid (inner tolerance $10^{-7}$, nine conjugate-gradient iterations) and from $2.3\times10^{-3}$ to $4.3\times10^{-6}$ for a 36-atom cell on the full grid (inner tolerance $3\times10^{-3}$, four iterations). On the five calibration structures, SCF started from the same predicted ground state reaches the residual of one full-grid Newton step at an inner tolerance of $3\times10^{-3}$ in four to seven iterations, and the two continuations take times within a factor of two of each other. For five AB-stacked interface cells compressed to separations of 2.80--3.00~\AA{} in steps of 0.05~\AA{}, including that of Supplementary Fig.~\ref{fig:s_tolsweep}e, a second Newton update at an inner tolerance of $10^{-6}$ reduces the potential-step errors from 8.7--55~mV after the first update to 0.02--0.53~mV.

\subsection{Stacking-dependent interfacial properties}
\label{si:refine_interface}
The fine-tuned hBN model (Supplementary Table~\ref{tab:s_models}) is evaluated on 24 periodic cells that are not used in fine-tuning. Each contains two AA$'$ trilayers with an internal layer spacing of 3.33~\AA{}; the upper trilayer is shifted in the plane by $s$ and separated from the lower one by $d$, so that the periodic cell contains two interfaces with opposite dipoles. Eighteen cells combine six shifts along the AA$\rightarrow$AB$\rightarrow$SP path, at 1/12, 1/6, 1/4, 1/3 (AB, with upper-layer B directly above lower-layer N), 3/8 and 5/12 of the diagonal of the primitive cell, with $d=3.20$, 3.30 and 3.45~\AA{}. The other six are AB-stacked cells with $d=3.15$, 3.25 and 3.35~\AA{} and three cells with shifts away from this path at $d=3.25$~\AA{}.

\paragraph{Fine-tuning without labels.}
The training set of the hBN model contains no parallel-stacked interface. The fine-tuning set (Methods) includes six configurations of the 21.79$^{\circ}$ twisted cell at interface separations of 3.05--3.65~\AA{} and 28 cells with the same two-trilayer construction as the 24 evaluation cells, with shifts sampled along the same stacking path at $d=3.18$--3.55~\AA{}. For the 24 evaluation cells, label-free fine-tuning reduces the median errors of the energy, density, polarizability and induced density and the MAE of $\Delta V$ in the direct prediction by factors of three to six (Supplementary Table~\ref{tab:s_finetune}).

\begin{table}[h]
\caption{\textbf{Direct predictions for the 24 interface cells before and after label-free fine-tuning.} Median errors of the energy, the density, the polarizability and the induced density, and mean absolute error (MAE) of the potential step $\Delta V$. Energies are evaluated on the full grid (Supplementary Note~\ref{si:numerics}).}
\label{tab:s_finetune}
\small
\setlength{\tabcolsep}{8pt}
\begin{tabular}{lrr}
\hline
Quantity & hBN model & hBN model, fine-tuned \\
\hline
$|\Delta E|$ (mHa per atom) & 1.54 & 0.39 \\
$\rho$ error (\%) & 0.56 & 0.10 \\
$\alpha$ error (\%) & 2.54 & 0.68 \\
$\partial\rho/\partial E$ error (\%) & 14.7 & 3.0 \\
MAE of $\Delta V$ (mV) & 151 & 50.3 \\
\hline
\end{tabular}
\end{table}

\paragraph{Potential step.}
The plane-averaged valence density and Gaussian ionic sheets of width $\sigma=0.4$~bohr enter the one-dimensional Poisson equation, and the potential is macroscopically averaged~\cite{baldereschi1988band} over a window of one interlayer spacing centered on the middle layer of each trilayer; $\Delta V$ is the difference between the two averages, upper minus lower. Over the 24 cells, the mean absolute error is 50.3~mV for INES and 2.17~mV for INES-N, whose largest error is 5.1~mV.

\begin{figure}[!htb]
\centering
\includegraphics[width=\textwidth]{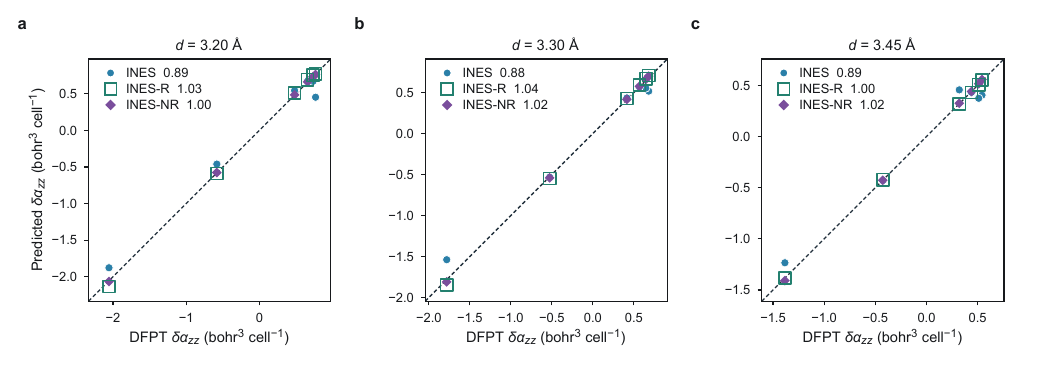}
\caption{\textbf{Registry modulation of $\alpha_{zz}$ at three interface separations.} Mean-subtracted $\alpha_{zz}$ of INES, INES-R and INES-NR against DFPT for the six shifts at $d=3.20$, 3.30 and 3.45~\AA. The dashed line marks equality; numbers give the modulation slopes.}
\label{fig:s_modulation}
\end{figure}

\paragraph{Polarizability modulation.}
Along the path, the peak-to-peak variation of $\alpha_{zz}$ in the reference is 2.9\%, 2.6\% and 2.1\% of its mean for $d=3.20$, 3.30 and 3.45~\AA{}. For each method and separation, the modulation is $\delta\alpha_{zz}(s_i)=\alpha_{zz}(s_i)-\tfrac16\sum_j\alpha_{zz}(s_j)$ for the six shifts along the path, and its slope against the reference is $\beta=\sum_i\delta\alpha^{\mathrm{ref}}_i\delta\alpha_i/\sum_i(\delta\alpha^{\mathrm{ref}}_i)^2$. For these interfaces, INES-R retains the predicted ground state while switching from the fast to the standard field-operator readout (Supplementary Note~\ref{si:readouts}). At the three separations, $\beta$ is 0.88--0.89 for INES and 1.000--1.036 after refinement (Supplementary Fig.~\ref{fig:s_modulation}). Over the 24 cells, the largest relative error of $\alpha_{zz}$ against DFPT falls from 1.57\% for INES to 0.11\% for INES-R and 0.057\% for INES-NR.

\subsection{Electronic structure of twisted interfaces}
\label{si:refine_twist}
In the 148-atom cell, the mid-plane valence density of INES has a relative error of only 0.82\%, yet the peak-to-peak amplitude of its potential difference across the mid-plane is 104.4~mV, compared with 71.5~mV in DFT (Supplementary Table~\ref{tab:s_twist}). The analysis below traces this discrepancy to the moir\'e-scale part of the valence density that is antisymmetric about the mid-plane and therefore vanishes on the plane itself.

\begin{figure}[H]
\centering
\includegraphics[width=\textwidth]{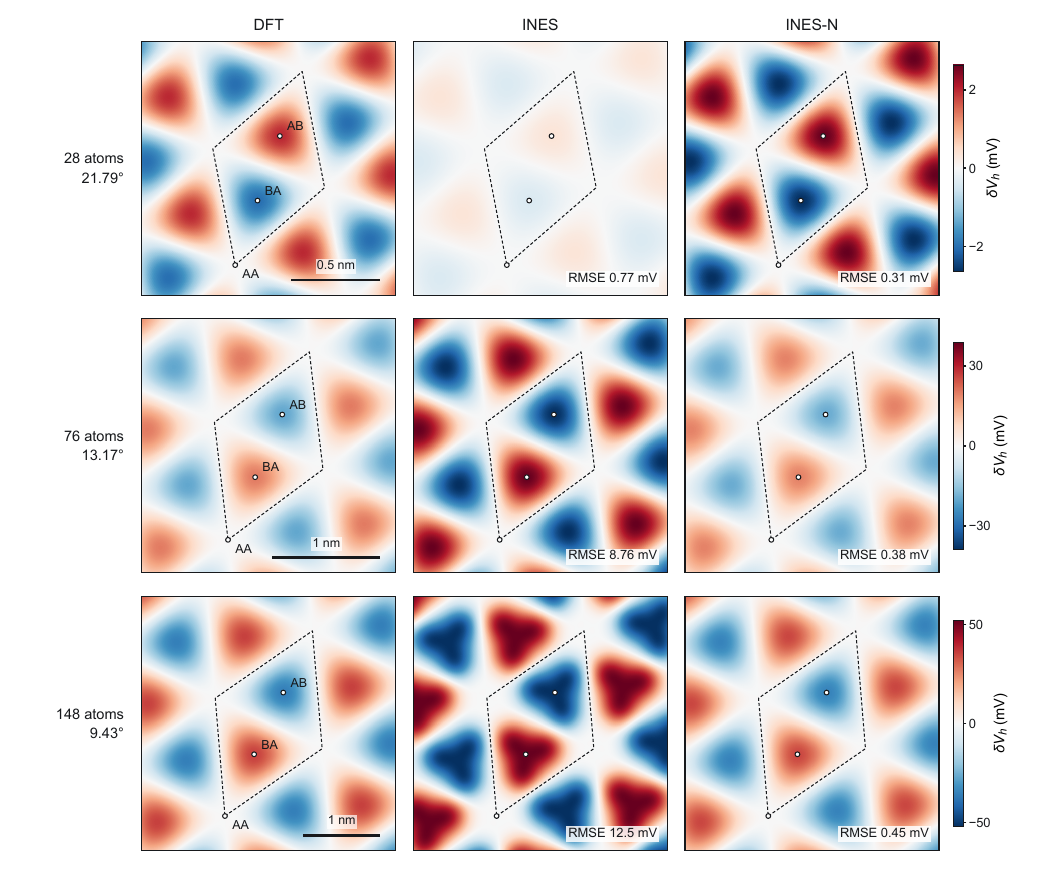}
\caption{\textbf{Potential difference across the twisted hBN interfaces.} $\delta V_h$ at $h=1.0$~\AA{} for the cells with 28, 76 and 148 atoms (rows), from DFT, the direct prediction of INES and INES-N (columns); the maps of the 148-atom cell are those of Fig.~5e. Each row has its own color scale, symmetric about zero. The maps include periodic images of the computed cell (dashed line), and dots mark the centers of the AA, AB and BA regions. Numbers give the RMSE relative to DFT (Supplementary Table~\ref{tab:s_twist}).}
\label{fig:s_twist}
\end{figure}

The twisted cells use the commensurate bilayer geometries of hBN of ref.~\cite{lou2026moire} with $a=2.5124$~\AA{} and an interlayer spacing of 3.4677~\AA{}, repeated periodically along $z$ so that each cell contains two twisted interfaces (Methods). For all methods, the electrostatic potential is obtained on the same real-space grid from the valence density and Gaussian ionic charges ($\sigma=0.4$~bohr) by the three-dimensional Poisson equation, and $\Delta V_h(x,y)=V(x,y,z_0+h)-V(x,y,z_0-h)$ is evaluated across the plane $z_0$ midway between the two layers, with $h=1.0$~\AA{}. To isolate the modulation on the moir\'e scale, the same in-plane low-pass filter is applied to all methods; it retains $|\mathbf G_\parallel|<0.764$~bohr$^{-1}$, half the length of the shortest reciprocal-lattice vector of hBN. The moir\'e-scale valence density $\rho_{\mathrm M}$ retains the in-plane Fourier components of the valence electron density with $0<|\mathbf G_\parallel|<0.764$~bohr$^{-1}$, and its part antisymmetric about the mid-plane is
\[
\rho_{\mathrm M}^{\mathrm{odd}}(\mathbf r_\parallel,z_0+\zeta)=\tfrac12\left[\rho_{\mathrm M}(\mathbf r_\parallel,z_0+\zeta)-\rho_{\mathrm M}(\mathbf r_\parallel,z_0-\zeta)\right].
\]
Fig.~5e shows $\delta V_h=\Delta V_h-\langle\Delta V_h^{\mathrm{DFT}}\rangle$, where the average of the DFT map over the cell is subtracted from every method; differences between methods, root-mean-square errors (RMSE) and peak-to-peak amplitudes are unaffected by this common shift. Supplementary Table~\ref{tab:s_twist} summarizes the three cells, and Supplementary Fig.~\ref{fig:s_twist} shows their maps.

Across the three cells, the peak-to-peak amplitude grows from 4 to 72~mV as the twist angle decreases and the regions of AA, AB and BA stacking grow. In the 28-atom cell, whose moir\'e period is only 2.6 lattice constants, the potential modulation is much weaker and its sign at the AB and BA registries is reversed relative to the larger cells throughout the range of sampling heights examined ($h=0.1$--3.4~\AA{}). INES-N reproduces this reversal, whereas the sign of the much weaker modulation of the direct prediction depends on the sampling height. For all three cells, including the 76- and 148-atom cells that exceed the size of all training structures, INES-N reduces the RMSE of $\delta V_h$ to 0.31--0.45~mV.

\begin{table}[H]
\caption{\textbf{Twisted hBN cells.} Relative error of the mid-plane valence density ($\rho$ error), peak-to-peak amplitude of $\Delta V_h$, root-mean-square error (RMSE) of $\delta V_h$ relative to DFT, and, for the 148-atom cell, times of SCF and of the Newton step.}
\label{tab:s_twist}
\small
\setlength{\tabcolsep}{6pt}
\begin{tabular}{lrrrrrrrrr}
\hline
Cell & \multicolumn{2}{c}{$\rho$ error (\%)} & \multicolumn{3}{c}{Peak to peak (mV)} & \multicolumn{2}{c}{RMSE (mV)} & \multicolumn{2}{c}{Time (s)} \\
 & INES & INES-N & DFT & INES & INES-N & INES & INES-N & SCF & Newton \\
\hline
28 atoms, 21.79$^{\circ}$ & 0.98 & 0.014 & 4.0 & 0.7 & 5.3 & 0.77 & 0.31 & & \\
76 atoms, 13.17$^{\circ}$ & 0.73 & 0.014 & 40.2 & 77.6 & 38.6 & 8.76 & 0.38 & & \\
148 atoms, 9.43$^{\circ}$ & 0.82 & 0.013 & 71.5 & 104.4 & 69.7 & 12.5 & 0.45 & 10127 & 3939 \\
\hline
\end{tabular}
\end{table}

\begin{figure}[H]
\centering
\includegraphics[width=\textwidth]{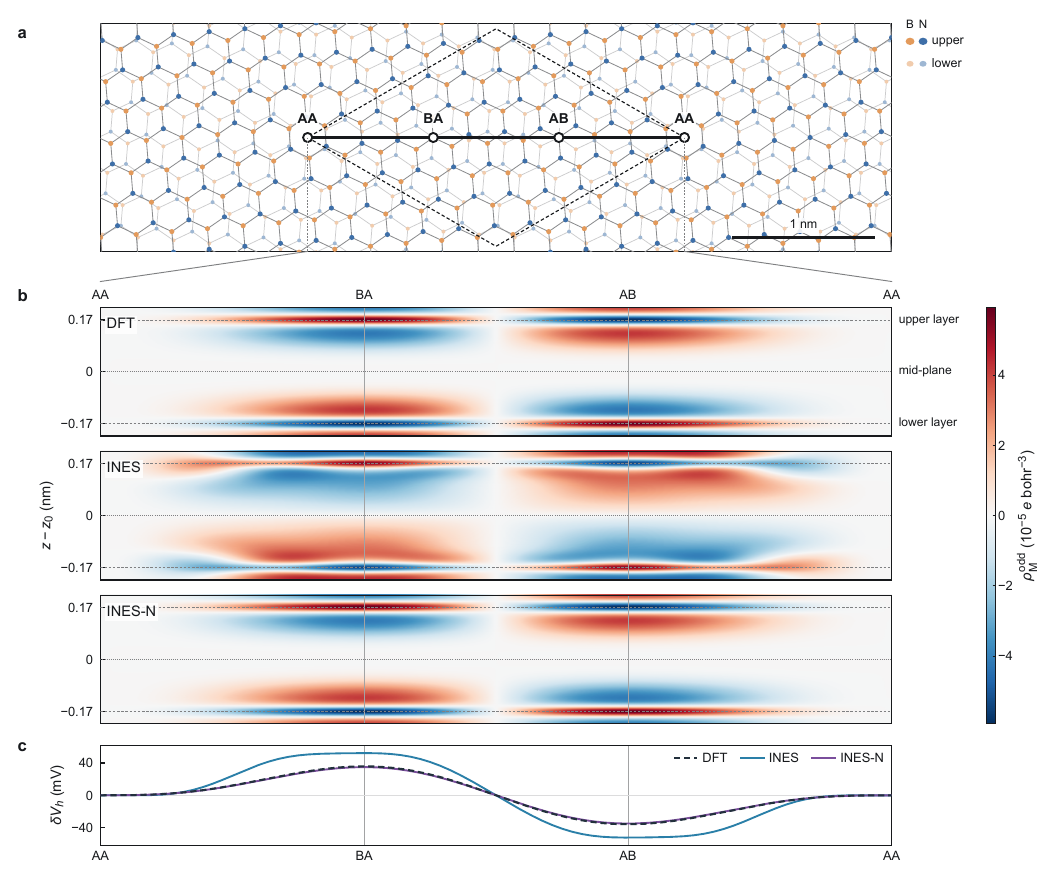}
\caption{\textbf{Electronic origin of the moir\'e electrostatic potential in twisted hBN.} \textbf{a,} Top view of the 148-atom cell with a twist angle of 9.43$^{\circ}$, showing B (orange) and N (blue) atoms of the upper (darker) and lower (lighter) layers, the computed cell (dashed) and the AA$\rightarrow$BA$\rightarrow$AB$\rightarrow$AA path. At BA, N of the upper layer lies above B of the lower layer; at AB, B lies above N. \textbf{b,} Moir\'e-scale valence density antisymmetric about the interlayer mid-plane, $\rho_{\mathrm M}^{\mathrm{odd}}$, along the path in \textbf{a} for DFT, INES and INES-N on a common color scale. Red and blue mark positive and negative values of this filtered valence electron number density. Dashed and dotted lines mark the atomic layers and the mid-plane. \textbf{c,} $\delta V_h$ at $h=1.0$~\AA{} along the same path, as in Fig.~5e.}
\label{fig:s_moire_density}
\end{figure}

To connect the learned electronic state with the moir\'e potential, we examine the long-wavelength components of the valence density that are antisymmetric about the interlayer mid-plane, $\rho_{\mathrm M}^{\mathrm{odd}}$, for the 148-atom cell (Supplementary Fig.~\ref{fig:s_moire_density}). The AB and BA registries exhibit opposite density redistributions, giving rise to electrostatic potential differences of opposite signs~\cite{zhao2021universal,kim2024electrostatic}. INES reproduces this alternating pattern, while a single Newton update restores its spatial distribution and amplitude, reducing the relative $L_2$ deviation of $\rho_{\mathrm M}^{\mathrm{odd}}$ over the section shown in Supplementary Fig.~\ref{fig:s_moire_density}b from 51\% to 2.0\%. The potential difference between planes equidistant from the mid-plane depends only on the antisymmetric component of the electrostatic potential. At the retained nonzero in-plane wavevectors, the ionic charge of the rigid layers has no Fourier components, so that $\rho_{\mathrm M}^{\mathrm{odd}}$ alone determines the moir\'e-scale modulation of $\Delta V_h$ through the Poisson equation, directly linking the refinement of the electronic ground state to the recovery of the interfacial electrostatic properties.

\clearpage
\section{Numerical discretization and transferability}
\label{si:numerics}
\subsection{Numerical settings}
\label{si:num_scope}
We examine how real-space integration and Brillouin-zone sampling affect the electronic-structure calculations and the accuracy of INES, and evaluate the trained models on denser $k$ meshes. Supplementary Table~\ref{tab:s_settings} summarizes the numerical settings of training, direct prediction, reference calculations and physical refinement; the accuracy and cost of the refinement routes are examined in Supplementary Note~\ref{si:refine}.

\begin{table}[h]
\caption{\textbf{Numerical settings.} All calculations of a comparison share the functional, pseudopotentials, basis, $k$ mesh and occupation convention (Methods); they differ in the settings listed here. The model grid has one third as many points as the full integration grid in each direction, rounded up. The potential steps of Fig.~5d and Supplementary Note~\ref{si:refine} are evaluated from densities sampled on the model grid for all methods.}
\label{tab:s_settings}
\small
\begin{tabularx}{\textwidth}{@{}>{\raggedright\arraybackslash}p{0.13\textwidth}YYY@{}}
\hline
Setting & Reference (SCF, DFPT) & Training and direct prediction & Refinement \\
\hline
Integration grid & full PySCF grid (response of the 40 small hBN cells and the equilibrium cell: model grid) & model grid; reported energy and gap errors, forces, force constants and Born charges use the full grid & INES-R and $\alpha^*$: model grid. INES-N: full grid, except model grid for Fig.~5b,c and Supplementary Fig.~\ref{fig:s_modulation} \\
Arithmetic & double precision with selected single-precision contractions in early SCF iterations and in timed DFPT solves & training: large contractions in single precision; readout: double precision, with mixed precision for the 64-atom trajectory (single-precision density and gradient contractions, $k$ averages and matrix products, with potential-matrix blocks accumulated in double precision) & double precision, except single-precision conjugate-gradient products in full-grid INES-N steps other than those for phonons, $\varepsilon_\infty$ and Born charges \\
Solver criteria & SCF, relative occupied--virtual residual $<10^{-7}$, or $<10^{-6}$ with energy changes $<10^{-10}$~Ha relative to both preceding double-precision iterates. Full-grid DFPT, relative tolerance $10^{-7}$. PySCF/GPU4PySCF ground states, energy tolerance $10^{-11}$~Ha ($10^{-10}$~Ha for the seven-cell GPU4PySCF energy comparison in Supplementary Note~\ref{si:verif_ref}). For the small hBN cells and equilibrium cell, CGLS took up to 2000 iterations per direction, with relative atomic-orbital residuals of $8.67\times10^{-5}$--$2.99\times10^{-4}$ & standard field readout: auxiliary Newton linear solve, relative tolerance $10^{-7}$. Direct hBN polarizabilities: fast readout & INES-N inner tolerance $10^{-6}$, except $10^{-7}$ for Fig.~5c, which uses the auxiliary state of the readout, $10^{-8}$ for hBN phonons, $10^{-5}$ for the force-field labels of Fig.~3e, $3\times10^{-3}$ for the hBN size scan and both $k$ meshes of Supplementary Table~\ref{tab:s_dense}, and $10^{-1}$--$10^{-6}$ in Supplementary Fig.~\ref{fig:s_tolsweep}. $\alpha^*$: relative solver tolerance $10^{-8}$. INES-R: at most twelve vectors. Field operator: standard readout, except the fast readout for INES-NR in Supplementary Fig.~\ref{fig:s_scaling} and for all routes in Supplementary Fig.~\ref{fig:s_tolsweep}a (hBN) \\
$k$ derivative of $F$ & central differences, $10^{-4}$~bohr$^{-1}$ & $10^{-4}$~bohr$^{-1}$ ($10^{-2}$~bohr$^{-1}$ for the 64-atom model trajectory) & $10^{-4}$~bohr$^{-1}$ \\
Initial state & MINAO for cold starts, predicted $P$ for the matched-start control & -- & predicted $P$ and $Z_\phi$ \\
\hline
\end{tabularx}
\end{table}
For the full-grid response references of Si and CdS, halving or doubling the finite-difference step of $10^{-4}$~bohr$^{-1}$ in $\partial F/\partial k$ changes the polarizability by at most $3\times10^{-6}$, tightening the solver tolerance from $10^{-7}$ to $10^{-8}$ changes it by at most $10^{-9}$, and the asymmetry $\lVert\alpha-\alpha^{\mathsf T}\rVert/\lVert\alpha\rVert$ remains below $10^{-8}$, all as relative Frobenius norms.

\subsection{Real-space integration}
\label{si:num_grid}
Although training uses the model grid, energy errors are evaluated on the full integration grid for both the predicted and the reference density matrices (Methods). The grid offset $E^{\mathrm{model}}[P]-E^{\mathrm{full}}[P]$ ranges from $-0.93$ to $+0.47$~mHa per atom at the reference states but depends only weakly on the density matrix. Across 292 predictions, comprising those of both models for 120 multi-material structures and those of INES for 52 hBN cells, the absolute difference between the offsets of the predicted and reference states has a median of $2.9\times10^{-4}$ and a maximum of $5.4\times10^{-3}$~mHa per atom, compared with a minimum energy error of 0.20~mHa per atom. For the hBN models trained on subsets of the training set (Supplementary Table~\ref{tab:s_scaling}), this difference remains below $1.5\times10^{-3}$~mHa per atom. Evaluation on the model grid preserves the ordering of the INES and supervised energy errors for all 120 multi-material structures. All measured energy differences on the full grid are positive.

For the multi-material structures, INES evaluates the field response on the model grid, both directly and after refinement, whereas the reference polarizabilities are computed on the full grid. To isolate the effect of the integration grid, we hold the density matrix fixed at the converged reference ground state, construct the field operator from its Kohn--Sham matrix on each grid, and solve the response equation to a residual of $10^{-8}$ with the same implementation. Changing the grid modifies the polarizability by 0.05\% for a four-atom hBN cell and by 0.14\%, 0.01\% and 0.01\% for AlN (mp-661), GaP (mp-8882) and Al$_2$CdTe$_4$ (mp-7909, t0), one test structure from each group, with changes in the induced density of at most 0.21\%. For the three multi-material structures, the polarizability changes are about an order of magnitude or more below their ground-state parts in Fig.~5a (1.46\%, 0.15\% and 1.07\%), consistent with these parts arising predominantly from the predicted ground states. The grid effects are comparable to or smaller than the remaining errors after INES-NR (0.12\%, 0.05\% and 0.21\%).

For the 40 small hBN cells and the equilibrium cell, the response was solved on the model grid at the PySCF ground state, separately for each field direction, by preconditioned conjugate-gradient least squares (CGLS). CGLS monitors the normal-equation residual; Supplementary Table~\ref{tab:s_settings} gives the attained relative residuals of the original equation. To check the consistency of these references, we recomputed the response on the full grid with our implementation for the equilibrium cell, two displaced four-atom cells and a 16-atom cell of this set, and an additional 36-atom cell whose reference was computed in the same way. For the four-atom cells, we also recomputed the ground state using our implementation. For the two larger cells, we retained the PySCF ground states, whose full-grid residuals were below $4\times10^{-8}$. The polarizabilities change by 0.16\% for the four-atom cells and by 0.043\% and 0.026\% for the 16- and 36-atom cells, $\varepsilon_\infty$ by 0.10\%, 0.03\% and 0.02\%, and the induced densities of the two larger cells by 0.07\% and 0.12\%.

\subsection{Brillouin-zone sampling of the references}
\label{si:num_k}
\begin{figure}[!htb]
\centering
\includegraphics[width=\textwidth]{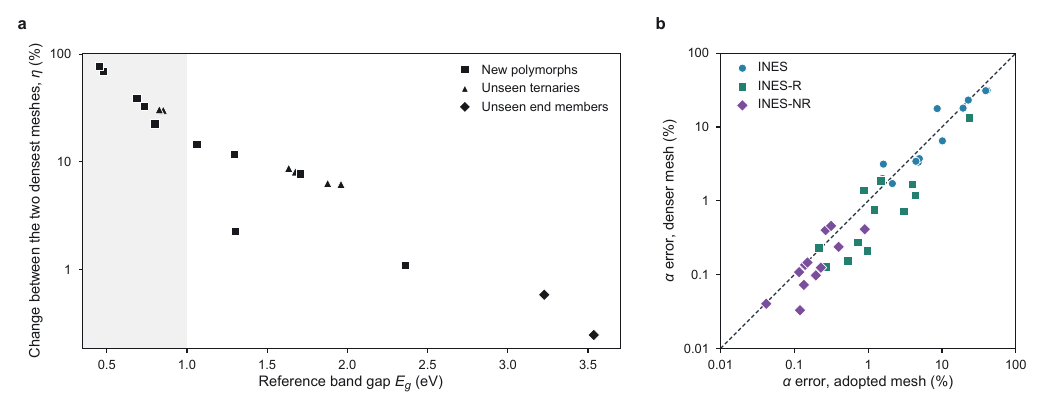}
\caption{\textbf{Reference sensitivity and electronic-state transfer across $k$ meshes.} \textbf{a,} Relative change $\eta$ in the reference polarizability between the two densest meshes as a function of the fundamental gap on the adopted mesh for 18 test structures. The shaded region indicates gaps below the main-text threshold of 1~eV. \textbf{b,} Polarizability errors of INES, INES-R and INES-NR for 12 structures on the adopted and denser meshes, evaluated using the trained model without retraining. Each error is measured relative to DFPT on the corresponding mesh. The dashed line indicates equal errors.}
\label{fig:s_dense}
\end{figure}

For 18 test structures, the reference polarizability was recomputed on two successively denser meshes, $\lceil1.5\mathbf m\rceil$ and $2\mathbf m$, for an adopted mesh $\mathbf m$. The relative change $\eta$ is defined as the Frobenius norm of the difference between the polarizabilities on these two meshes, normalized by the norm on the denser mesh. Between the two densest meshes, $\eta$ ranges from 0.25\% to 14.4\% for the 11 structures with adopted-mesh reference gaps above 1~eV and from 22.5\% to 76.7\% for the seven with smaller gaps (Supplementary Table~\ref{tab:s_kaudit} and Fig.~\ref{fig:s_dense}a). This increased sensitivity at smaller gaps is consistent with previous DFPT calculations of the electronic dielectric tensor, which found that materials with small direct gaps and large band-edge curvatures require denser $k$-point sampling~\cite{petousis2016benchmarking}.

\begin{table}[!htb]
\caption{\textbf{Sensitivity of the reference polarizability to the $k$ mesh.} For 18 test structures, the DFPT polarizability was recomputed on two successively denser meshes. $\Delta_{\mathrm{adopted}}=\lVert\alpha_{\mathrm{densest}}-\alpha_{\mathrm{adopted}}\rVert_F/\lVert\alpha_{\mathrm{densest}}\rVert_F$, and $\eta$ the relative change between the two densest meshes. Structures are ordered by decreasing reference gap.}
\label{tab:s_kaudit}
\small
\begin{tabular}{llrlllrr}
\hline
Structure & Formula & $E_g$ (eV) & Adopted mesh & \multicolumn{2}{c}{Denser meshes} & $\Delta_{\mathrm{adopted}}$ (\%) & $\eta$ (\%) \\
\hline
mp-661 & AlN & 3.54 & 5$\times$5$\times$3 & 8$\times$8$\times$5 & 10$\times$10$\times$6 & 5.2 & 0.25 \\
mp-1700 & AlN & 3.23 & 5$\times$5$\times$5 & 8$\times$8$\times$8 & 10$\times$10$\times$10 & 9.3 & 0.58 \\
mp-7140 & SiC & 2.36 & 5$\times$5$\times$3 & 8$\times$8$\times$5 & 10$\times$10$\times$6 & 12.4 & 1.10 \\
mp-3159 (t0) & Al$_{2}$CdSe$_{4}$ & 1.96 & 2$\times$2$\times$2 & 3$\times$3$\times$3 & 4$\times$4$\times$4 & 43.0 & 6.20 \\
mp-3159 (t1) & Al$_{2}$CdSe$_{4}$ & 1.88 & 2$\times$2$\times$2 & 3$\times$3$\times$3 & 4$\times$4$\times$4 & 43.7 & 6.31 \\
mp-8880 & AlP & 1.71 & 4$\times$4$\times$2 & 6$\times$6$\times$3 & 8$\times$8$\times$4 & 30.9 & 7.74 \\
mp-7909 (t1) & Al$_{2}$CdTe$_{4}$ & 1.68 & 2$\times$2$\times$2 & 3$\times$3$\times$3 & 4$\times$4$\times$4 & 48.8 & 8.10 \\
mp-7909 (t0) & Al$_{2}$CdTe$_{4}$ & 1.63 & 2$\times$2$\times$2 & 3$\times$3$\times$3 & 4$\times$4$\times$4 & 52.9 & 8.72 \\
mp-1008559 & BP & 1.30 & 5$\times$5$\times$3 & 8$\times$8$\times$5 & 10$\times$10$\times$6 & 18.6 & 2.26 \\
mp-8881 & AlAs & 1.30 & 4$\times$4$\times$2 & 6$\times$6$\times$3 & 8$\times$8$\times$4 & 47.7 & 11.78 \\
mp-672 & CdS & 1.06 & 4$\times$4$\times$2 & 6$\times$6$\times$3 & 8$\times$8$\times$4 & 80.8 & 14.43 \\
mp-21374 (t0) & CdIn$_{2}$Te$_{4}$ & 0.85 & 2$\times$2$\times$2 & 3$\times$3$\times$3 & 4$\times$4$\times$4 & 157.4 & 30.23 \\
mp-21374 (t1) & CdIn$_{2}$Te$_{4}$ & 0.83 & 2$\times$2$\times$2 & 3$\times$3$\times$3 & 4$\times$4$\times$4 & 158.6 & 30.62 \\
mp-1018100 & AlSb & 0.80 & 4$\times$4$\times$2 & 6$\times$6$\times$3 & 8$\times$8$\times$4 & 98.1 & 22.52 \\
mp-12779 & CdTe & 0.74 & 4$\times$4$\times$2 & 6$\times$6$\times$3 & 8$\times$8$\times$4 & 170.5 & 32.57 \\
mp-568032 & CdIn$_{2}$Se$_{4}$ & 0.69 & 2$\times$2$\times$2 & 3$\times$3$\times$3 & 4$\times$4$\times$4 & 210.1 & 38.86 \\
mp-1070 & CdSe & 0.48 & 4$\times$4$\times$2 & 6$\times$6$\times$3 & 8$\times$8$\times$4 & 370.3 & 69.29 \\
mp-568661 & CdIn$_{2}$Se$_{4}$ & 0.45 & 2$\times$2$\times$2 & 3$\times$3$\times$3 & 4$\times$4$\times$4 & 382.6 & 76.69 \\
\hline
\end{tabular}
\end{table}

For the hBN quantities of Figs.~2 and 3, the references were rechecked at denser out-of-plane sampling. At fixed in-plane mesh, $\alpha_{zz}$ of equilibrium hBN changes by 0.26\% between $k_z=2$ and $k_z=4$, whereas the adopted $k_z=1$ mesh overestimates it by about 8.9\% relative to $k_z=4$; INES reproduces the reference at the adopted mesh. The derivative of $\alpha$ along the high-frequency $E_{2g}$ mode, which sets the Raman intensity, changes by 0.43\% from $k_z=1$ to $k_z=2$. For three thermal configurations, the increment of $\alpha_{zz}$ relative to equilibrium keeps its sign and temperature ordering; normalized by the equilibrium $\alpha_{zz}$ on the same mesh, it changes by at most about 3\%, and its absolute value by 5--10\%.

\subsection{Transferability across $k$ meshes}
\label{si:num_transfer}
The real-space representation of INES allows the trained model to be evaluated on different $k$ meshes. The decoders predict real-space trial matrix blocks, from which the ground state and its response are constructed by Bloch summation and physical projections on the chosen mesh (Methods). To examine this transferability, we evaluated the trained models without retraining on 12 of the 18 structures considered above, including all seven with reference gaps of at most 1~eV. Doubling the number of points along each reciprocal-lattice direction increases the total number of $k$ points eightfold (Supplementary Table~\ref{tab:s_dense} and Fig.~\ref{fig:s_dense}b).

Although the direct prediction errors vary with the sampling density, INES-NR maintains sub-percent accuracy across all 12 structures. Relative to DFPT on the corresponding mesh, the median and maximum polarizability errors are 0.13\% and 0.46\% on the denser meshes, compared with 0.17\% and 0.90\% on the adopted meshes. For CdSe, the direct prediction error increases from 8.6\% to 17.7\% upon mesh refinement, whereas the INES-NR error decreases from 0.40\% to 0.24\%. For the seven structures with reference gaps of at most 1~eV, the DFPT polarizabilities on the adopted meshes differ from those on the denser meshes by 98--383\% ($\Delta_{\mathrm{adopted}}$, Supplementary Table~\ref{tab:s_kaudit}), yet INES-NR reproduces the latter to within 0.46\%. These results show that the learned electronic states provide accurate starting points for first-principles refinement at sampling densities beyond those used in training, whereas the convergence of the polarizability with respect to Brillouin-zone sampling remains a separate consideration (Supplementary Note~\ref{si:num_k}), as in conventional DFPT calculations.

\begin{table}[!htb]
\caption{\textbf{Frozen models evaluated against references on denser $k$ meshes.} For each structure, the first row uses the adopted mesh and the second a denser mesh; the models are unchanged and every error is relative to DFPT on the same mesh (\%). On both $k$ meshes the INES-NR Newton step uses the full integration grid and a relative inner tolerance of $3\times10^{-3}$ (Supplementary Table~\ref{tab:s_settings}).}
\label{tab:s_dense}
\small
\begin{tabular}{llrlrrrr}
\hline
Structure & Formula & $E_g$ (eV) & $k$ mesh & INES & INES-R & INES-NR & Supervised \\
\hline
mp-661 & AlN & 3.54 & 5$\times$5$\times$3 & 22.75 & 1.481 & 0.116 & 23.75 \\
 & &  & 10$\times$10$\times$6 & 23.13 & 1.853 & 0.108 & 25.53 \\
mp-3159 (t0) & Al$_{2}$CdSe$_{4}$ & 1.96 & 2$\times$2$\times$2 & 1.57 & 0.267 & 0.140 & 3.88 \\
 & &  & 4$\times$4$\times$4 & 2.01 & 0.127 & 0.135 & 3.48 \\
mp-3159 (t1) & Al$_{2}$CdSe$_{4}$ & 1.88 & 2$\times$2$\times$2 & 2.13 & 0.532 & 0.151 & 4.51 \\
 & &  & 4$\times$4$\times$4 & 1.71 & 0.154 & 0.146 & 3.82 \\
mp-8880 & AlP & 1.71 & 4$\times$4$\times$2 & 1.61 & 0.216 & 0.042 & 6.21 \\
 & &  & 8$\times$8$\times$4 & 3.14 & 0.231 & 0.040 & 7.18 \\
mp-672 & CdS & 1.06 & 4$\times$4$\times$2 & 4.44 & 0.728 & 0.196 & 12.02 \\
 & &  & 8$\times$8$\times$4 & 3.43 & 0.272 & 0.097 & 8.20 \\
mp-21374 (t0) & CdIn$_{2}$Te$_{4}$ & 0.85 & 2$\times$2$\times$2 & 40.97 & 0.879 & 0.266 & 40.29 \\
 & &  & 4$\times$4$\times$4 & 31.30 & 1.376 & 0.401 & 27.34 \\
mp-21374 (t1) & CdIn$_{2}$Te$_{4}$ & 0.83 & 2$\times$2$\times$2 & 39.20 & 3.062 & 0.316 & 37.90 \\
 & &  & 4$\times$4$\times$4 & 31.00 & 0.726 & 0.457 & 26.17 \\
mp-1018100 & AlSb & 0.80 & 4$\times$4$\times$2 & 10.15 & 0.975 & 0.120 & 8.30 \\
 & &  & 8$\times$8$\times$4 & 6.48 & 0.210 & 0.033 & 8.57 \\
mp-12779 & CdTe & 0.74 & 4$\times$4$\times$2 & 19.33 & 1.227 & 0.135 & 15.24 \\
 & &  & 8$\times$8$\times$4 & 17.99 & 0.756 & 0.072 & 14.92 \\
mp-568032 & CdIn$_{2}$Se$_{4}$ & 0.69 & 2$\times$2$\times$2 & 4.80 & 4.387 & 0.229 & 13.26 \\
 & &  & 4$\times$4$\times$4 & 3.34 & 1.185 & 0.124 & 6.80 \\
mp-1070 & CdSe & 0.48 & 4$\times$4$\times$2 & 8.63 & 3.975 & 0.399 & 19.89 \\
 & &  & 8$\times$8$\times$4 & 17.73 & 1.671 & 0.237 & 14.60 \\
mp-568661 & CdIn$_{2}$Se$_{4}$ & 0.45 & 2$\times$2$\times$2 & 4.95 & 23.485 & 0.899 & 12.79 \\
 & &  & 4$\times$4$\times$4 & 3.73 & 13.328 & 0.412 & 10.17 \\
\hline
\end{tabular}
\end{table}

\end{document}